\documentclass[aps,prx,twocolumn,groupedaddress]{revtex4-2}
\usepackage{amsmath}
\usepackage{amssymb} 
\usepackage[bb=boondox]{mathalfa}
\usepackage{mathtools} 
\usepackage[hidelinks]{hyperref} 
\usepackage{xcolor}
\usepackage{quantikz}
\usepackage{algorithm}
\usepackage{algpseudocode} 
\usepackage[T1]{fontenc}
\usepackage{siunitx}

\begin{document}
\title{Large-scale Simulation of Fermionic Dynamics with Or-Represented Quantum Algebra}
\author{Lukas Broers$^{1}$} 
\email{Lukas.broers@riken.jp}
\author{Seiji Yunoki$^{1,2,3,4}$} 
\affiliation{$^{1}$Computational Materials Science Research Team, RIKEN Center for Computational Science (R-CCS), Kobe, Hyogo, Japan} 
\affiliation{$^{2}$Quantum Computational Science Research Team, RIKEN Center for Quantum Computing (RQC), Wako, Saitama, Japan} 
\affiliation{$^{3}$Computational Condensed Matter Physics Laboratory, RIKEN Cluster for Pioneering Research (CPR), Wako, Saitama, Japan} 
\affiliation{$^{4}$Computational Quantum Matter Research Team, RIKEN Center for Emergent Matter Science (CEMS), Wako, Saitama, Japan} 
\date{\today}

\begin{abstract}
We present a high-performance framework for simulating fermionic dynamics generated by quadratic and quartic operators acting on arbitrary products of fermionic creation and annihilation operators. 
This method is a direct fermionic extension of the recently developed or-represented quantum algebra (ORQA) framework for large-scale simulations of spin systems. 
Analogous to Pauli-propagation approaches, the central idea is to dynamically track a restricted set of fermionic operator strings, enabling highly accurate approximations to quantum many-body dynamics that are otherwise computationally intractable. 
This strategy allows efficient simulation of Trotterized real- and imaginary-time evolution as well as quantum circuits across a broad class of fermionic systems relevant to condensed matter physics and quantum chemistry. 
As a timely application, we first demonstrate large-scale simulations of Trotterized quantum annealing in a spinless Fermi-Hubbard model on an $8\times 8$ square lattice.
Secondly, we perform large-scale simulations of local unitary cluster Jastrow (LUCJ) circuits for polycyclic aromatic hydrocarbon polymers, reaching system sizes up to decacene $\mathrm{C}_{42}\mathrm{H}_{24}$. Additionally, we introduce an early-evaluation heuristic that reduces the computational complexity of circuit simulations by several orders of magnitude without any loss of accuracy.
Overall, the framework presented here substantially expands the computational toolkit of quantum many-body physics and extends recent sparse operator-propagation methods into a new direction for fermionic systems. 
\end{abstract}

\maketitle

\section{Introduction}

The rapid development of quantum computational hardware in the current pre-fault-tolerant era continues to drive the search for impactful near-term applications. 
A particularly promising direction is offered by heterogeneous computational architectures that combine classical high-performance computing with quantum processing units in tightly integrated hybrid workflows. 
Representative demonstrations of such hybrid pipelines have been realized within quantum-centric supercomputing frameworks~\cite{Alexeev2024}, most notably through sample-based quantum diagonalization (SQD) workflows~{\cite{SQD1, SQD2, shirakawa2025, Liepuoniute25, Sahajan25, Kaliakin25, Kaliakin25b, shajan26protein, merz26proteinligand, wang26lassqd, sugimoto26sqdmrg}}. 
SQD is based on quantum-selected configuration interaction (QSCI)~\cite{QSCI}, where approximate ground states prepared on quantum hardware are sampled to identify a compact, physically relevant subspace, followed by classical diagonalization within that subspace. 
Recent SQD studies have successfully applied this approach to variational ground-state calculations of molecular electronic-structure Hamiltonians using local unitary cluster Jastrow (LUCJ) circuits~\cite{motta23, motta24, lin25}. 
LUCJ circuits constitute a locally restricted realization of the unitary cluster Jastrow ansatz~\cite{ucJ}, which provides a hardware-efficient parameterization closely related to the unitary coupled cluster singles and doubles (UCCSD) ansatz~\cite{UCCSD, Anand22, Bartlett07}.

The development of efficient numerical methods for approximately solving problems in the generally intractable regime of quantum many-body physics has not only been relevant for modern hybrid quantum-classical approaches, but has also long been central to theoretical and computational research. 
Prominent examples include tensor-network methods based on matrix-product states and operators (MPS and MPO), as well as projected entangled pair states and operators (PEPS and PEPO), which have seen widespread and sustained use in computational quantum physics~\cite{Cirac21}. 
More recently, Pauli propagation methods~{\cite{rudolph25, Angrisani25, Angrisani25b, gharibyan25, lin25b, obp, begusic24, begusic25, shrikhande26}} have attracted significant attention as powerful tools for simulating quantum circuits by tracking the evolution of Pauli strings. 
In a closely related spirit, Majorana propagation~\cite{miller2025simulationfermioniccircuitsusing} has been introduced as an approach for simulating fermionic systems through representations in the Majorana operator basis.

\begin{figure}
    \centering
    \includegraphics[width=1\linewidth]{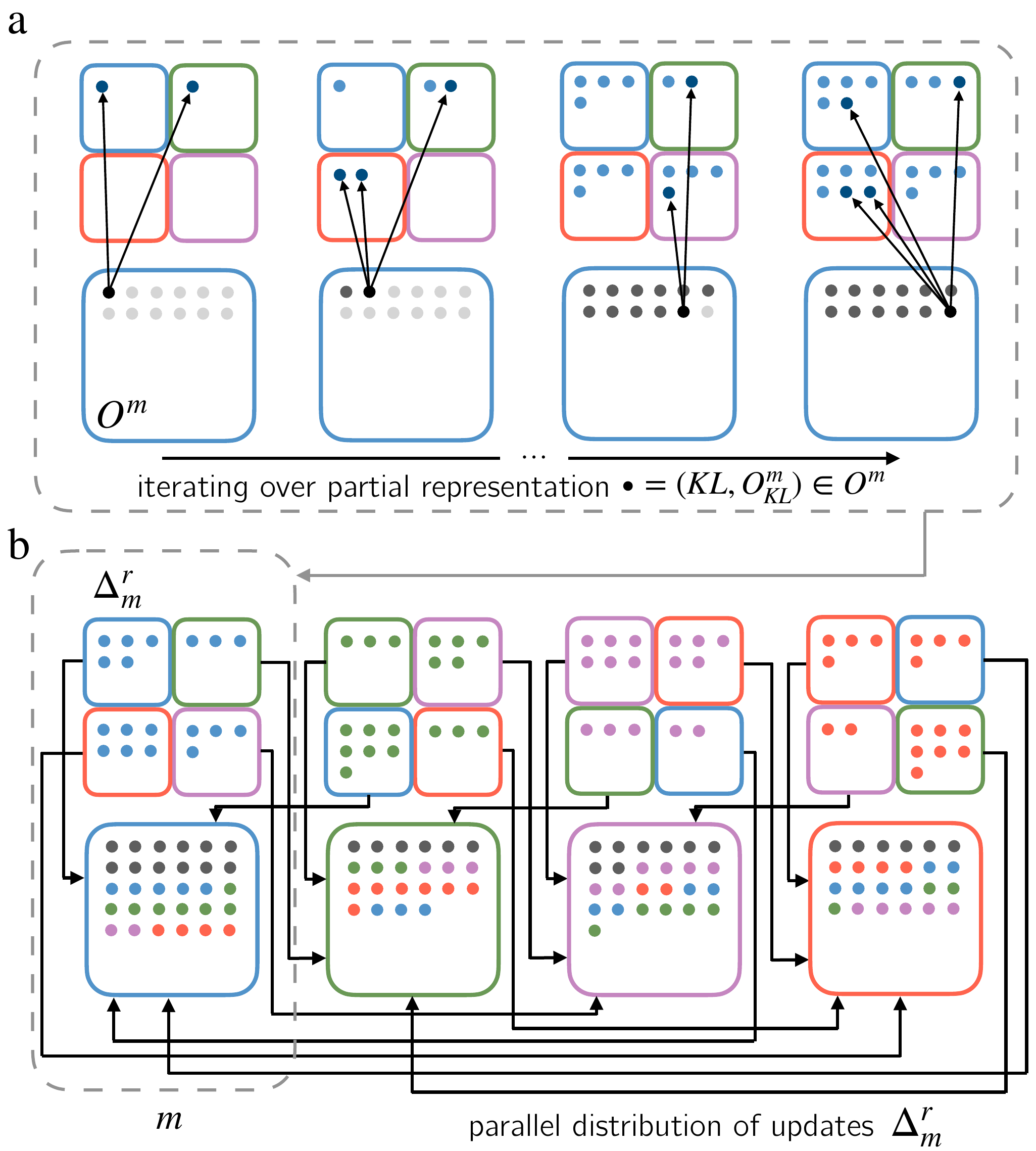}
    \caption{
    (a) The structure of computing and distributing updates in our method, following~\cite{orqa2}. 
    Each computational process $m$ independently and in parallel calculates the updates of the total representation that result from its partial representation $O^m$. 
    The elements of the partial representation are iterated over and each update to any Fermi string is stored in local buffers that we label $\Delta^r_m$, where $r$ is the process that will receive the update. 
    Each dot represents a tuple of a bit string and a complex-valued coefficient $(KL,O^m_{KL})$.
    (b) The all-to-all communication structure between the $N$ computational processes after all update buffers $\Delta^r_m$ have been calculated. In this illustration $N=4$, and the colors indicate which updates are obtained from what process. 
    }
    \label{fig:parallel}
\end{figure}

In this work, we introduce a numerical framework for simulating fermionic dynamics that originates from and extends the high-performance or-represented quantum algebra (ORQA) simulation technique \cite{orqa2, orqa1}, originally developed for spin systems, in close analogy to Pauli propagation. 
While the original ORQA framework operates in the space of Pauli strings, the present extension acts directly on strings of fermionic creation and annihilation operators. 
This formulation treats fermionic systems natively in second quantization and avoids the use of Jordan-Wigner transformations or related fermion-to-qubit mappings. 
Our approach is also distinct from Majorana propagation, as it does not require transforming any part of the system into a Majorana operator representation, relying instead exclusively on the standard second-quantized fermionic formalism. 
Analogously to the original ORQA method, the framework encodes {ordered operator products} as bit strings, such that the dynamical action of quadratic and quartic fermionic generators is captured through bitwise operations. 
This structure enables scalable simulations, which we perform on the supercomputer Fugaku. 
The resulting formalism allows efficient simulation of quantum circuits in fermionic representation as well as Trotterized real- and imaginary-time dynamics for a broad class of fermionic systems. 
Finally, owing to the close similarity between fermionic operators and hard-core bosons, the method can be extended to hard-core bosonic systems {by deriving the corresponding update rules from their commutation relations}. 
{We report that during preparation of this paper, a closely related method has been proposed under the name of Dirac propagation~\cite{naidu26dirac}.}

We demonstrate the capabilities of our method {on two timely examples of performing simulations of fermionic systems in the Heisenberg picture.
First, we simulate Trotterized quantum annealing in the spinless Fermi-Hubbard model in two-dimensions for a system of size $8\times 8$, inspired by Ref.~\cite{Nigmatullin_2025}.}
Second, we simulate LUCJ circuits~\cite{motta23} for molecular systems comprising up to $84$ spin orbitals occupied by $42$ electrons. 
We analyze both the computational complexity and the accuracy of the approach to elucidate its performance characteristics. 
Furthermore, we investigate the convergence behavior of the method and show that high accuracy can be maintained while retaining only a fraction of the fermionic operator strings present in the exact representation. 
Owing to its versatility and scalability, the simulation framework introduced here constitutes a significant addition to the toolbox of numerical quantum many-body methods and directly complements recent advances in sparse operator-propagation techniques.

The remainder of this paper is organized as follows. 
In Sec.~\ref{sec:method}, we introduce the operator representation underlying our formalism and describe how individual transformations and dynamical updates are implemented. 
{In Sec.~\ref{sec:results}, we present numerical results demonstrating the performance of our method for simulating the Trotterized quantum annealing of the spinless Fermi-Hubbard model, as well as LUCJ circuits for a range of molecular systems.}
We analyze the behavior of truncation errors and examine the trade-off between accuracy and computational complexity. 
In Sec.~\ref{sec:conclusion}, we summarize our findings and discuss potential directions for future work. 
In Appendix~\ref{app:lucjs}, we describe the construction of LUCJ circuits and the optimization of their parameters. 
Appendix~\ref{app:earlyevaluation} motivates an optimized evaluation strategy for computing expectation values. 
Appendices~\ref{app:realtime} and \ref{app:imagtime} provide detailed derivations of the fermionic real-time and imaginary-time transformations within the ORQA formalism. 
{Finally,} Appendix~\ref{app:correlation} outlines the evaluation of more general expectation values and correlation functions.

\section{Method}\label{sec:method}

To construct a sparse propagation method for fermions, we begin by denoting an arbitrary product of fermionic annihilation ($c_j$) and creation ($c^\dagger_j$) operators over $n$ modes in the particular ordering
\begin{equation}
    C_{KL} = \prod_{j=1}^{n} (c^\dagger_{n-j})^{K_{n-j}} \prod_{j=0}^{n-1} (c_j)^{L_j},
    \label{CKL}
\end{equation}
where $K$ and $L$ are $n$-bit strings that encode whether a given creation or annihilation operator is present in this operator product, respectively.
$K_j$ and $L_j$ are the binary values of the $j$th bit of $K$ and $L$, respectively.
The inside-out ordering of the operators in Eq.~(\ref{CKL}) provides the convenient property $C^\dagger_{KL}=C_{LK}$.
In analogy to the term \textit{Pauli string} that is well-established in the literature to describe concatenations of Pauli operators, we refer to $C_{KL}$ as a \textit{Fermi string}.
The canonical anti-commutation relations hold between all modes, i.e., $\{c_i,c_j^\dagger\} = \delta_{i,j}$ and $\{c_i^{(\dagger)},c_j^{(\dagger)}\} = 0$.
While this describes spinless fermions with a single index $j$, the notation can include spin degrees of freedom $\sigma\in\{0,1\}$ by linearization of the configuration space, e.g., $c_{j,\sigma} = c_{j+{(n/2)}\sigma}$, which we utilize later in this work.
Analogously, it is straight-forward to include any number of fermionic species in this description if necessary.

We introduce the notation of $C_{KL}$ for the purpose of numerically implementing efficient representations of arbitrary linear combinations of fermionic operators and their dynamics, analogously to previous work on simulating spin-systems~\cite{orqa2}.
{Normal-ordering contractions lead} to more involved calculations compared to the {Pauli-string basis}, such that we restrict our work to a set of essential transformations. 
In particular, we consider the time-evolution of fermionic operators with respect to the quadratic and quartic generators
\begin{eqnarray}
    T^a_{i,j} &=& i^a(c^\dagger_ic_j + (-1)^a c_j^\dagger c_i) \label{gen1}\\
    A^a_{i,j} &=& i^a(c^\dagger_ic^\dagger_j + (-1)^a c_j c_i)\label{gen2} \\
    V^a_{i,j,k,l} &=& i^a(c^\dagger_i c^\dagger_j c_k c_l + (-1)^a c_l^\dagger c_k^\dagger c_j c_i)\label{gen3}. 
\end{eqnarray}
Here $a\in\{0,1\}$ is introduced to denote symmetrized and anti-symmetrized {Hermitian} operators, respectively.
$T^a_{i,j}$ denotes hopping terms if $i\not = j$, and local density terms else.
$A^a_{i,j}$ denotes anomalous {quadratic} terms, that are found in effective Hamiltonians such as the Bardeen-Cooper-Schrieffer model of superconductivity or the Kitaev-Majorana chain. 
$V^a_{i,j,k,l}$ covers a wide range of possible interaction terms, and explicitly includes the density-density interaction as {$V^0_{i,j,j,i}=2n_in_j$ for $i\ne j$}.
Together, these generators cover the processes that appear in the majority of commonly encountered fermionic systems, such that we consider them to be sufficiently versatile for most use-cases.

One central aspect of our method is to efficiently perform transformations generated by these operators on arbitrary Fermi strings $C_{KL}$. 
We derive these general transformations and express them in terms of {bitwise} operations on the space of indices $KL$, as a direct variant of ORQA~\cite{orqa1,orqa2}. 
The transformations we obtain like this within the or-represented framework are the backbone of our algorithm.
We calculate them for real- and imaginary-time evolution, and present the full derivations in App.~\ref{app:realtime} and \ref{app:imagtime}, respectively.

To illustrate the general structure of these transformations, we present the example of $K_i=1$, $K_j=L_i=L_j=0$ for $T^a_{i,j}$. 
In this case, the transformation takes the simple form
\begin{align}
    e^{-i\theta T^a_{i,j}} C_{KL} e^{i\theta T^a_{i,j}} &= \cos(\theta)C_{KL}  \nonumber\\
    &{- i^{1-a}} (-1)^{K_i^j} \sin(\theta) C_{K\veebar I \veebar J\,\,L}, \label{transformation1} 
\end{align}
with $I=2^i$ and $J=2^j$.
The symbol $\veebar$ denotes the exclusive-or operation. 
{$K_i^j$ counts the occupied creation indices strictly between $j$ and $i$.}
While Eq.~(\ref{transformation1}) is very similar to analogous expressions in Pauli- and Majorana-propagation techniques~\cite{miller2025simulationfermioniccircuitsusing}, most of the transformations that we derive are much more involved, {producing up to nine output Fermi strings in real time and ten in imaginary time, including the original string and before exploiting Hermitian symmetry,} with mixed coefficients, which need to be updated in our algorithm accordingly. 
This constitutes the main difference in performing this type of simulation for fermionic systems compared to spin-systems.
Ultimately, the overall structure of every transformation consists of a set of bit string manipulations in $KL$, and the efficient calculation of the corresponding prefactors, which explicitly includes counting possible sign changes due to anti-commutation.
We emphasize that the parallel data structure and the applied communication protocol necessary for these fermionic simulations is fully compatible with the high-performance implementation put forth in Ref.~\cite{orqa2}, such that we directly integrate it with our fermionic framework.
In Fig.~\ref{fig:parallel}, we illustrate the data structure and communication protocol that we use in our algorithm.
For details, we refer to Ref.~\cite{orqa2}.

To perform simulations of dynamics in the Heisenberg picture, we write an arbitrary linear combination of Fermi strings as
\begin{align}
    O = \sum_{IJ} O_{IJ}C_{IJ} \label{lincom}
\end{align}
with $O_{IJ}\in\mathbb{C}$.
The sum in Eq.~(\ref{lincom}) implies exponentially many terms, however numerically we only keep track of dynamically sized lists of bit strings $IJ$ and their corresponding coefficients $O_{IJ}$. 
Such representations are central to this class of sparse propagation methods.
We truncate the representation of $O$ after each transformation, by removing any Fermi string $C_{IJ}$ for which the magnitude of the corresponding coefficient $O_{IJ}$ is smaller than a fraction $\epsilon_0$ of the largest coefficient in the representation, i.e., whenever it is
\begin{equation}
    |O_{IJ}| \leq \epsilon_0 \max_{AB}|O_{AB}|.
\end{equation}
Here $\epsilon_0$ is a free parameter of our method, that effectively determines the trade-off between accuracy and necessary computational resources. 
We refer to the number of Fermi strings $|O|$ as the effective complexity, since it is proportional to the computational time and required memory~\cite{orqa2}.
We note that while we treat fermionic systems here, our {derivations can be adapted to} systems of hardcore bosons by {accounting for their different commutation} relations.

\section{Results}\label{sec:results}
{
We demonstrate the fermionic ORQA method on two examples, one of condensed matter physics and one of quantum chemistry.
First, we consider simulated quantum annealing in the $t$--$V$ model inspired by recent experiments on a Quantinuum trapped ion quantum computer~\cite{Nigmatullin_2025}.
Second, we perform simulations of LUCJ circuits motivated by their recent utilization in demonstrations of quantum-centric supercomputing workflows~\cite{SQD1, SQD2, shirakawa2025, Liepuoniute25, Sahajan25, Kaliakin25, Kaliakin25b}.
In both of these demonstrations, the initial {operator} that we evolve in time is the respective Hamiltonian. 
However, our method is not restricted to this choice, and is capable of simulating correlations or any other fermionic observable. 
In App.~\ref{app:correlation}, we present details on how to obtain more involved thermal and out-of-time-order correlation functions within our method.
}

{
\subsection{Quantum Annealing in the $t$--$V$ Model}\label{sec:annealing}

\begin{figure}
\includegraphics[width=1\linewidth]{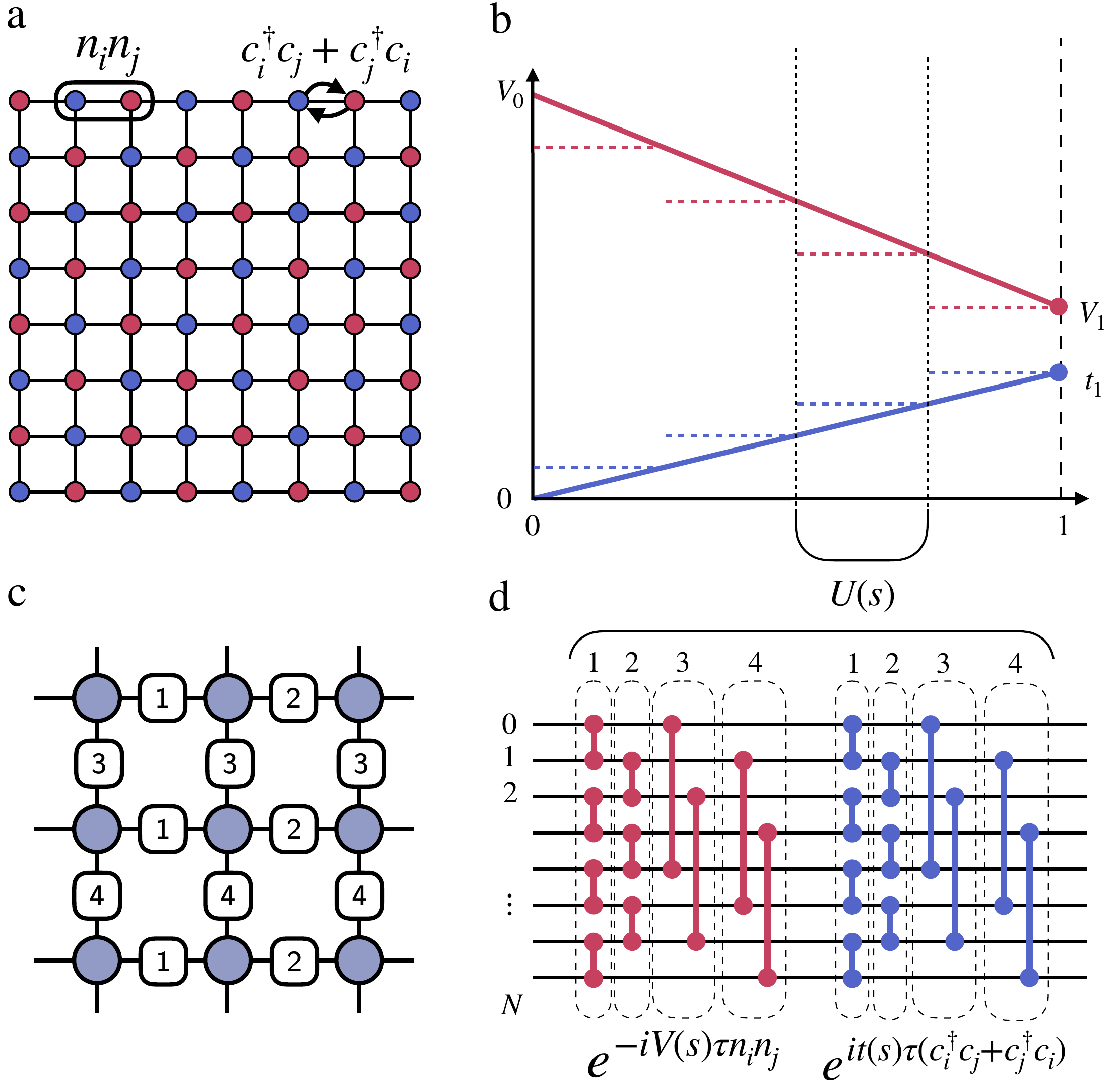}
\caption{
Illustrations of the structure of the Trotterized quantum annealing circuit for the $t$--$V$ model.
(a) Shows the square lattice of the model and its types of interaction. 
The colors indicate the checkerboard pattern of the initial state.
(b) The quantum annealing protocol and the Trotterization into steps that correspond to $U(s)$.
(c) The edges of the square lattice that are separated into four subsets and labeled $1$ through $4$ to construct the Trotterized circuits. 
(d) The Trotterized circuit structure with groups of gates labeled by the subset of edges they are applied to corresponding to (c).
}\label{fig:tvmodel}
\end{figure}

\begin{figure*}
    \centering
    \includegraphics[width=1\linewidth]{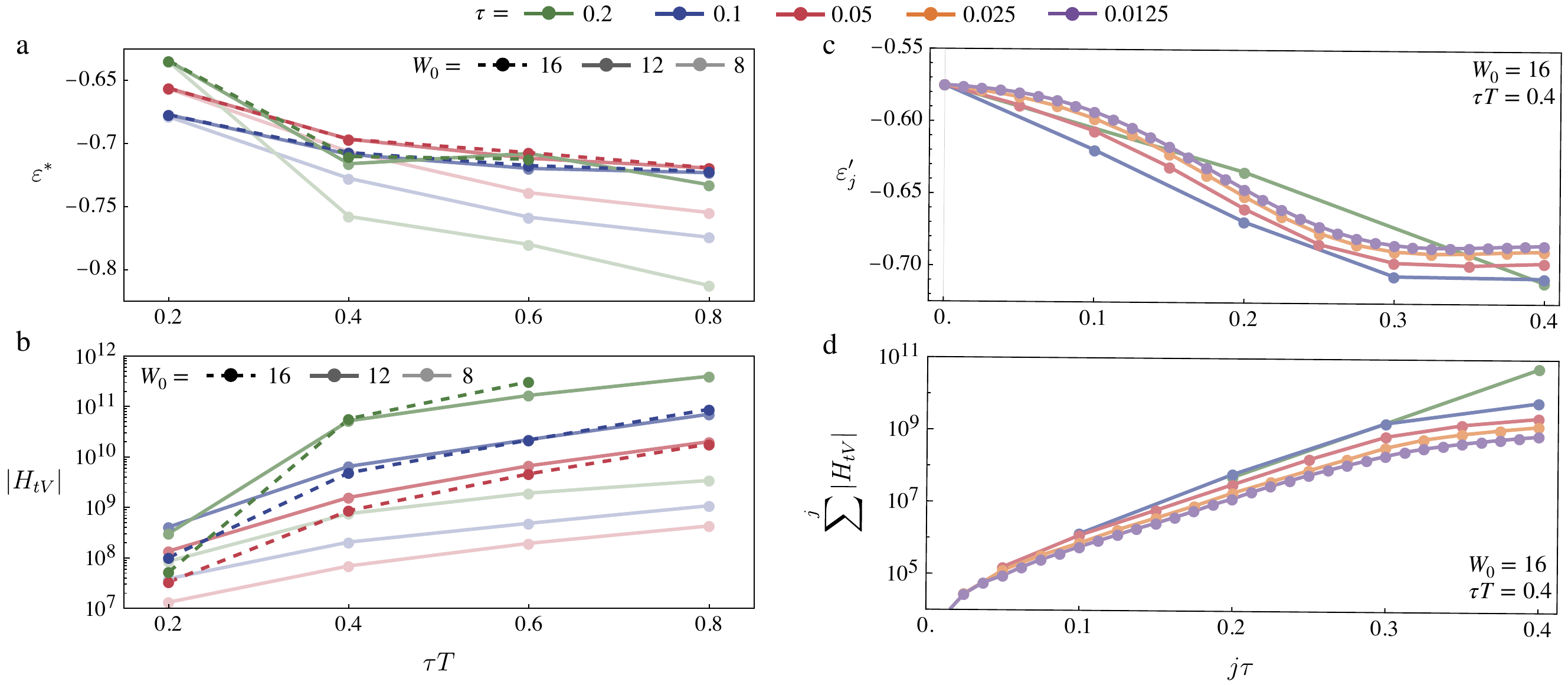}
    \caption{
    (a) The highest accuracy energy density $\varepsilon^*$ obtained within our method as a function of the {total annealing time $\tau T$} for the $8\times 8$ $t$--$V$ model with open boundaries. They correspond to $\epsilon_0=10^{-6}$ (solid lines, i.e., $W_0=8, 12$) and $\epsilon_0=10^{-5}$ (dashed lines, i.e., $W_0=16$).
    Each point corresponds to a completed quantum annealing protocol with a total time of $\tau T$ for different values of $\tau$ as indicated by color. 
    For each value of $\tau$, we show results of simulations with different $W_0$ as indicated by brightness.
    (b) The effective complexity $|H_{tV}|$ that correspond to the same simulations as in (a). 
    These data correspond to the number of Fermi strings at the end of each simulation.
    (c) The {intermediate expectation values during Heisenberg propagation} for $\tau T =0.4$ and $W_0=16$ for different values of $\tau$ with respect to $j\tau$ where $j$ {counts} the {processed} Trotter steps. Here $\epsilon_0=10^{-5}$.
    The Trotter error decreases with $\tau$, but the circuit depth increases which leads to the higher resolution in the {intermediate expectations}.
    (d) The accumulated number of Fermi strings {$\sum_{k=0}^j|H^{(k)}_{tV}|$ during} the same {trajectories} as in (c). The number of Fermi strings $|H^{(k)}_{tV}|$ corresponds to necessary memory, but with decreasing $\tau$ the circuit depth increases and with it the {number of gates}. The cumulative number of Fermi strings {provides a stand-in for} the {total computational workload} taking the increased depth into account.
    }
    \label{fig:tvenergies}
\end{figure*}

Our first example is directly inspired by recent experiments~\cite{Nigmatullin_2025} of simulating fermionic dynamics on quantum hardware. 
In particular, we consider the $t$--$V$ model in two dimensions, which is a spinless Fermi-Hubbard model with the Hamiltonian
\begin{equation}
    H_{tV} = - t(s) {\sum_{\langle i,j\rangle}( c^\dagger_ic_j+c^\dagger_jc_i)} + V(s) {\sum_{\langle i,j\rangle} (n_i n_j-\frac{1}{4})}.
\end{equation}
The sums iterate over pairs of nearest neighbours on a square lattice of size $n=l\times l$ {with open boundary conditions}, as we show in Fig.~\ref{fig:tvmodel}~(a).
We take the coefficients in this model to be parameterized by a linear quench with
\begin{align}
    t(s) &= s t_1\\
    V(s) &= V_0 - (V_0-V_1)s
\end{align}
for the purpose of simulated quantum annealing. 
We illustrate this protocol in Fig.~\ref{fig:tvmodel}~(b).
We use the parameter values $t_1=1$, $V_0=8$, and $V_1=2.3$, which are the same as in Ref.~\cite{Nigmatullin_2025}. 
For $s=0$ it is $t=0$ and $V=V_0$, for which the ground-state in the half-filling sector {has checkerboard charge-density-wave order and} is two-fold degenerate.
We write a choice of the corresponding checkerboard state as
\begin{equation}
    |\Psi\rangle = \otimes_{i,j=0}^{l-1} |i+j \mod 2\rangle
\end{equation}
and illustrate it in Fig.~\ref{fig:tvmodel}~(a).

For $s=1$ it is $t=t_1$ and $V=V_1$. 
The ground state energy with respect to these parameters is the target of the simulated quantum annealing.
We write the Trotterized time-evolution operator with respect to $s$ as
\begin{align}
   U(s) &= e^{-i V(s) \tau \sum_{\langle i,j\rangle}n_in_j} {e^{i t(s) \tau \sum_{\langle i,j\rangle}(c^\dagger_ic_j+c^\dagger_jc_i)}},
\end{align}
where $\tau$ is the Trotter step size which we take to be $\tau=0.2$ {unless stated otherwise}, as in Ref.~\cite{Nigmatullin_2025}.
{We further Trotterize the hopping exponential using the bond groups in} Fig.~\ref{fig:tvmodel}~(c) {and the gate order in} Fig.~\ref{fig:tvmodel}~(d).

We write the time-evolution throughout ramping $s$ from $0$ to $1$ in terms of discrete steps as 
\begin{align}
    U_T &= \prod_{t=0}^{T-1} U(\frac{T-t}{T}).
\end{align}
After we apply this transformation to the Hamiltonian, we obtain the energy density expectation value as 
\begin{equation}
    \varepsilon=\frac{\langle \Psi | U_T^\dagger  H_{tV} U_T |\Psi\rangle}{2l(l-1)}.\label{eq:enden}
\end{equation}
We consider a system of size $l=8$.
Note that since our simulation operates in the Heisenberg picture, the state with respect to which we take the expectation value does not contribute to the complexity of our numerics. The simulations we perform can therefore also obtain the energy densities with respect to initial states away from half-filling without noticeable numerical overhead.

In our simulations, we apply $U_T$ to the initial operator $H_{tV}$ in the Heisenberg picture. 
From this we obtain the energy density $\varepsilon$ for different values of the number of steps $T$ and the truncation threshold $\epsilon_0$.
In this example, we further utilize weight-based truncation, which is a well-established heuristic in Pauli propagation methods~\cite{rudolph25}, and directly translates to our fermionic method.
For this, we remove any Fermi string in the representation with a Hamming weight $W(KL)=\sum_{i=0}^{n-1}{(}K_i+L_i{)}$ that is larger than a freely chosen threshold $W_0$. 
The parameter $W_0$ thus determines up to which order of many-body terms we retain operators in the representation of our observable.

In Fig.~\ref{fig:tvenergies}, we show the energy densities after simulating the complete quantum annealing protocols for different numbers of steps $T$ and Trotter step sizes $\tau$ for a system size of $8\times 8$ with open boundary conditions.
In Fig.~\ref{fig:tvenergies}~(a), we show our highest accuracy energy densities which we denote as $\varepsilon^*$. We show $\varepsilon^*$ with respect to the total time $\tau T$ for values of $\tau=0.05,0.1,0.2$ and $W_0=8,12,16$. 
As expected in quantum annealing protocols, we find that the energy densities tend to decrease with the total time. In the case of $\tau=0.2$ the Trotter errors are large enough for the energy density to increase for $\tau T =0.6$.
Using the total time, we can compare the effect of different degrees of Trotterization on the complexity of our method. 
The varying values of $W_0$ reveal to which degree it is possible to obtain accurate results with restricted-order many-body terms. 
{A} small value of $W_0$ leads to significant errors in the energy density even with convergence with respect to $\epsilon_0$. 
With increasing $W_0$, the energy density converges to the correct results.

In Fig.~\ref{fig:tvenergies}~(b), we show the effective complexity $|H_{tV}|$ corresponding to the same simulations as in (a).
A larger value of $W_0$ corresponds to a larger space of accessible Fermi strings, such that the effective complexity naturally tends to grow. 
The complexity also increases with the total time $\tau T$, since it corresponds to increased circuit depth.
The number of Fermi strings also depends on the value of $\tau$, where larger values tend to lead to higher complexity. 
Note that a smaller value of $\tau$ is easier to simulate, while also having lower Trotter error. 
The downside is that the circuit depth increases, e.g., $\tau T=0.6$ corresponds to $12$ steps for $\tau=0.05$, but $3$ steps for $\tau=0.2$. 
Here, memory-constraints are more concerning than time-demands, such that this trade-off is very beneficial to our method, and high-degree Trotterization becomes favorable despite the increased circuit depths. 

\begin{figure*}[t!]
    \centering
    \includegraphics[width=1\linewidth]{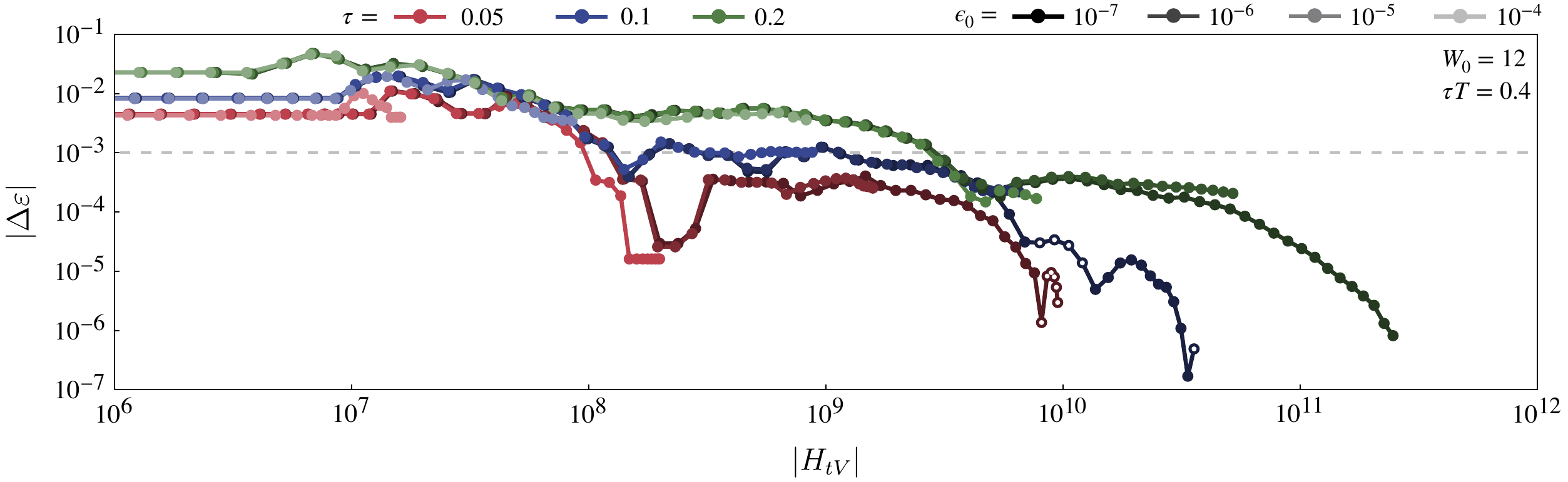}
    \caption{
    The magnitude of the energy density error $\Delta \varepsilon$ with respect to the number of Fermi strings $|H_{tV}|$, obtained through Trotterized quantum annealing in the $t$--$V$ model for $W_0=12$ and $\tau T = 0.4$, corresponding to the results in Fig.~\ref{fig:tvenergies}. The values of $\tau$ and $\epsilon_0$ are indicated by color and brightness, respectively. Each line corresponds to a single high-accuracy simulation with {an initial} $\epsilon_0$. Subsequent points are obtained through iteratively truncating the final results, as described in the main-text. The reference energy density $\varepsilon^*$ has finite accuracy, such that smaller errors have reduced confidence.
    }
    \label{fig:tverror}
\end{figure*}

In Fig.~\ref{fig:tvenergies}~(c), we show the {intermediate expectation value} $\varepsilon_j$ after $j$ {Trotter steps} for $\tau T=0.4$ and $W_0=16$ for Trotter step sizes down to $\tau=0.0125$. 
{We record these values during Heisenberg propagation, with the final value giving the energy density of the completed protocol.}
We see how the {intermediate expectation value} as a function of {Trotter steps} becomes increasingly smooth with decreasing $\tau$.
In Fig.~\ref{fig:tvenergies}~(d), we show the accumulated number of Fermi strings $\sum_{k=0}^j|H^{(k)}_{tV}|$ throughout the same simulations as in (c). We use the superscript to denote the {operator} after $k$ {Trotter steps}. We show this quantity to highlight how a higher degree of Trotterization increases the accuracy while reducing the number of Fermi {strings}. In fact the number of Fermi strings reduces by an amount that compensates the increased {circuit depth} due to the additional layers that need to be performed with decreasing $\tau$. 
We find that even when taking the cumulative complexity into account, a higher degree of Trotterization requires less memory and {has a lower cumulative string count} in our simulations. 
Naturally, this will eventually run into a point of diminishing returns at which the number of Fermi strings saturates, but the number of layers still increases.

Finally, we use the energy density in Eq.~(\ref{eq:enden}) as a metric to study the accuracy of our method.
In Fig.~\ref{fig:tverror}, we show the energy density error 
\begin{equation}
    \Delta \varepsilon = \varepsilon - \varepsilon^*\label{eq:endif}
\end{equation}
with respect to a reference energy density $\varepsilon^*$ that corresponds to the highest accuracy, {i.e.}, smallest $\epsilon_0$, with otherwise identical parameters. {These differences assess coefficient truncation at fixed $W_0$ and $\tau$.}
We show the magnitude $|\Delta \varepsilon|$ as a function of the effective complexity $|H_{tV}|$ for $W_0=12$ and $\tau T=0.4$ with different degrees of Trotterization. 
We indicate negative values in the energy density error using empty dots.
Each line corresponds to a single simulation for which we perform the following analysis.

Given some value for the truncation parameter $\epsilon_0$, we obtain an approximation of the time-evolved Hamiltonian
\begin{equation}
    O|_{\epsilon_0} \approx U_T^\dagger H_{tV}U_T
\end{equation} 
which corresponds to some value of the energy density $\varepsilon^{(0)}$. 
We then increase the truncation threshold to $\epsilon_1>\epsilon_0$ and perform the truncation again, obtaining a representation $O|_{\epsilon_1}$ which corresponds to a new value of the energy density $\varepsilon^{(1)}$. 
We repeat this step obtaining a series of {truncated} representations $O|_{\epsilon_k}$ with corresponding energy densities $\varepsilon^{(k)}$.
In particular, we choose $\epsilon_{k+1}=1.1\epsilon_{k}$. {The energy deviation need not increase monotonically, since discarded contributions can cancel.}
We repeat this procedure with different initial values of $\epsilon_0$ and show the energy density error with respect to the overall highest accuracy energy density $\varepsilon^*$. 
We find that the results are very consistent, which suggests that performing a high-accuracy simulation followed by significant truncation as means of compressing the final result, does not provide a clear advantage over the result obtained from performing the simulation with that truncation present throughout the entire simulation. In each simulation, $\varepsilon^*$ corresponds to the solution obtained using $\epsilon_0=10^{-7}$.

For a small number of Fermi strings, below $10^8$, the energy density errors are quite comparable {across} the different degrees of {Trotterization}. For larger $|H_{tV}|$, the convergence behavior depends on the choice of $\tau$, with energy density errors differing by orders of magnitude for the parameters chosen here. 
Good accuracies can still be achieved with a fraction of the number of Fermi strings that is necessary for exact solutions, which is the crucial benefit of sparse simulation methods.
However, past accuracies of $10^{-3}$, we find here that simulations with $\tau=0.2$ become expensive to simulate.
{For the cases studied here, decreasing} $\tau$ reduces the Trotter error, while improving convergence behavior as well as decreasing the {retained and accumulated numbers of Fermi strings}. 
As such the case of $\tau=0.2$ presents a pathological example, since more accurate simulations are accessible within our simulations.

We emphasize that the highest accuracy energy densities $\varepsilon^*$ {are} not obtained through exact means, and therefore {have an error themselves}. Therefore as the error $\Delta \varepsilon$ decreases, the confidence into this error estimate decreases as well.

}
\subsection{LUCJ Circuits for Polyaromatic Hydrocarbon}\label{sec:lucj}

\begin{figure}
    \centering
    \includegraphics[width=1\linewidth]{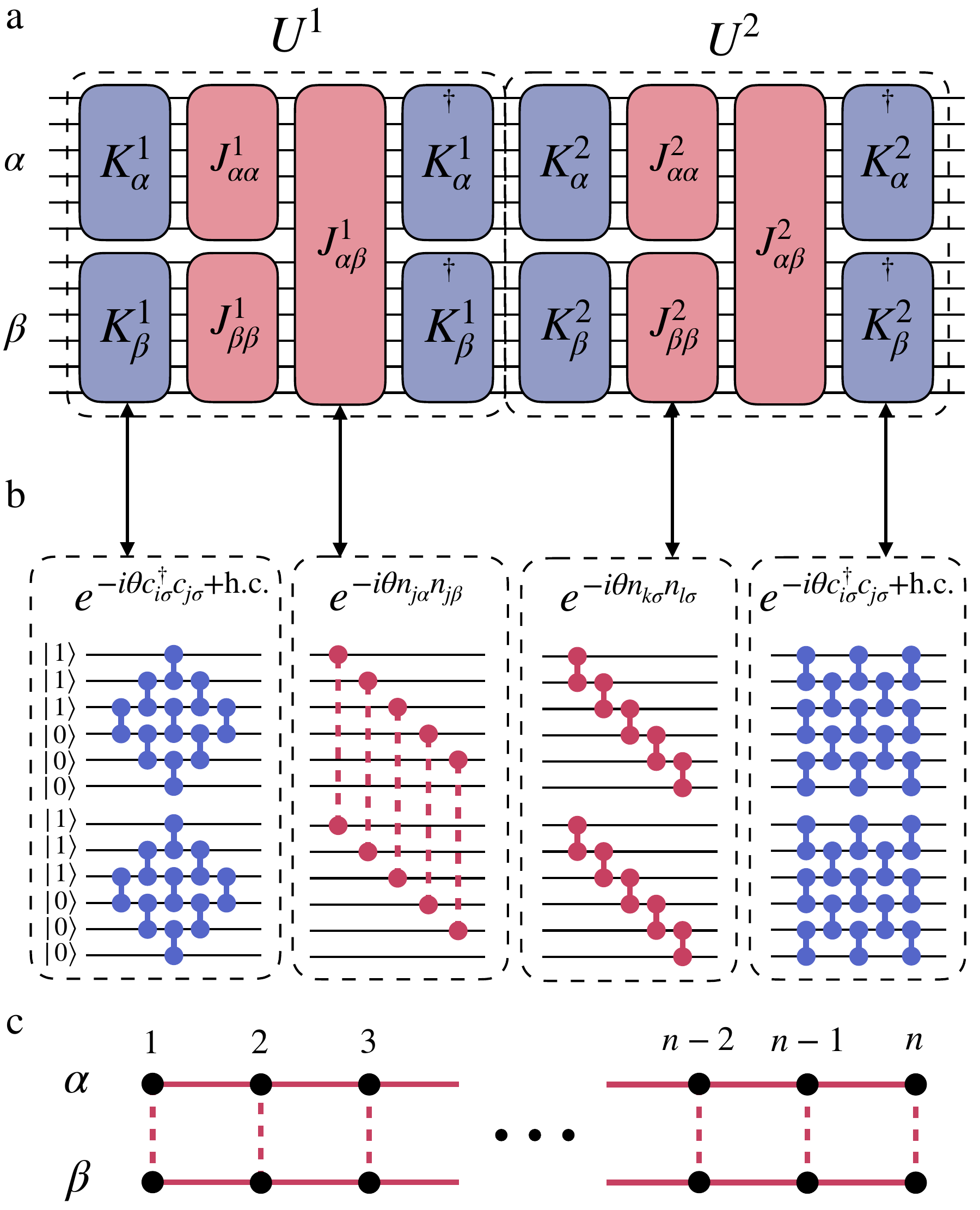}
    \caption{(a) The overall structure of LUCJ circuits shown here for $L=2$ layers. 
    Each layer is composed of orbital rotations $K_\sigma^l$ within each spin-sector, followed by density-density interaction gates $J^l_{\sigma\tau}$, and the adjoint of the initial orbital rotations.
    (b) The arrangement of individual gates in LUCJ circuits for the example of benzene ($m=1$). The connectivity of density-density gates corresponds to a geometry that is chosen \textit{a priori}. 
    (c) The $1$D geometry and the on-site inter-spin interactions that we use throughout this work. The dashed and solid lines correspond to the density-density gates in (b).
    }
    \label{fig:cartoonlucj}  
\end{figure}

LUCJ circuits are a class of problem-inspired and hardware-efficient circuits~\cite{motta23, motta24, lin25} that focuses on quantum chemistry applications, and has been employed in recent demonstrations of quantum-centric supercomputing pipelines~\cite{SQD1, SQD2, shirakawa2025, Liepuoniute25, Sahajan25, Kaliakin25, Kaliakin25b}.  
The objective of LUCJ circuits is to prepare an approximation to the ground state of electronic structure Hamiltonians of the form
\begin{equation}
    H_{e} = \sum_{ij,\sigma} t_{i,j} c^\dagger_{i\sigma} c_{j{\sigma}} + \sum_{{ijkl},\sigma\tau} v_{ijkl,\sigma\tau} c^\dagger_{i\sigma}c^\dagger_{j\tau}c_{k\tau}c_{l\sigma},
\end{equation} 
which are commonly found in quantum chemistry to describe molecules and -- due to {their} generality -- also in a range of condensed matter systems.
As such, LUCJ circuits can be understood as performing {variational} ground state preparation of {electronic structure} Hamiltonians with optimized gate parameters~\cite{motta23}. 
The LUCJ ansatz follows the structure  
\begin{equation}
    U_L|\Phi\rangle = \prod_{l=1}^L \underbrace{e^{iK^l} e^{iJ^l} e^{-iK^l}}_{{U^l}}|\Phi\rangle 
\end{equation}
with respect to a Hartree-Fock ansatz $|\Phi\rangle$, as an approximation to the UCCSD ansatz.
The generators of these transformations are
\begin{align}
K^l&=\sum_{pq,\sigma}K^l_{pq} c^\dagger_{p\sigma} c_{q\sigma} \\ J^l&=
\underbrace{\sum_{p,\sigma\tau}J^l_{p\sigma,p\tau} n_{p\sigma}n_{p\tau}}_{{\mathrm{on-site}}}  +\underbrace{\sum_{p{\ne} q,\sigma}J^l_{p\sigma,q\sigma} n_{p\sigma}n_{q\sigma}}_{\mathrm{intra-spin}} 
\end{align} 
with spatial orbital indices {$0\leq p,q<n_\mathrm{orb}$} and spin indices $\sigma,\tau\in\{0,1\}$ corresponding to $\alpha$ and $\beta$ (or $\downarrow$ and $\uparrow$). 
Here {$n_\mathrm{orb}$ is the number of spatial orbitals in} the electronic active space in which we perform the calculation, and which depends on the system that we study. {We use Hermitian generators $K^l$ and $J^l$.}
Fig.~\ref{fig:cartoonlucj}~(a) depicts the overall structure of the unitary composed of LUCJ layers ${U^l}$.
Fig.~\ref{fig:cartoonlucj}~(b) illustrates how these operators are decomposed into individual gates that give the final LUCJ circuit structure.
The connectivity of the density-density transformations is explicitly determined by the geometry that is defined prior to construction of the circuits, and which can be chosen freely as part of the local approximation of the LUCJ ansatz. 
Our numerical method has no restriction on the connectivity of any transformation and can implement any choice of interacting sites. 
However, we opt for a 1D geometry, as {a concrete choice of local connectivity}.
In particular, this means we utilize the density-density interactions $n_{p,\sigma}n_{p+1,\sigma}$ and $n_{p,\alpha}n_{p,\beta}$, which we illustrate in Fig.~\ref{fig:cartoonlucj} (c).
We explain how we obtain the coefficients of the Hamiltonians and the LUCJ circuits, as well as their parameters, in App.~\ref{app:lucjs}. For details on LUCJ circuits and the optimization of their parameters, we refer to Refs.~\cite{motta23, motta24, lin25}. 

\begin{figure*}
    \centering
    \includegraphics[width=1\linewidth]{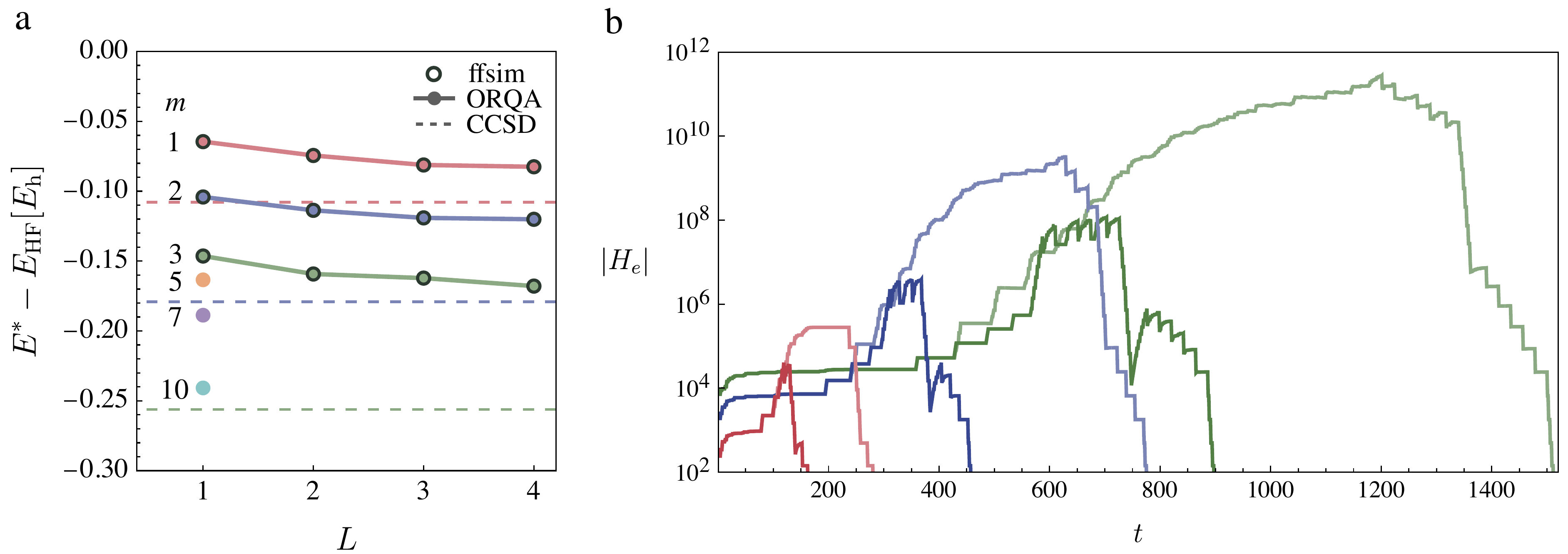}
    \caption{
    (a) The highest accuracy energies $E^*$ that we obtain from the LUCJ circuits for different polymers and numbers of layers. We show the energies relative to the Hartree-Fock energy for a given molecule.
    The solid lines correspond to the values obtained with our algorithm, {whereas} the black circles correspond to reference calculations obtained with \texttt{ffsim}~\cite{ffsim} to verify our results. 
    The reference calculations only exist up to $m=3$ due to numerical limitations.
    The dashed lines correspond to the energies obtained from the corresponding CCSD calculations.
    (b) The number of Fermi strings throughout the LUCJ circuit simulations for $L=1$ (solid colors) and $L=2$ (faint colors) for up to $m=3$. $t$ counts the individual gates. 
    Up until the first density-density gate of each simulation, the number of Fermi strings saturates within the {quadratic} and {quartic sectors}. 
    The density-density gates increase the number of Fermi strings as terms in higher subspaces are generated. 
    Due to early evaluation, the complexity for the cases of $L=1$ remains much lower as sites can be removed from the simulations before the full space of Fermi strings is explored. In comparison the $L=2$ simulations saturate to a much larger amount of {Fermi} strings before the energy can be evaluated. 
    }
    \label{fig:energies}
\end{figure*}
We use the electronic structure Hamiltonian $H_e$ of various molecules as our dynamical observable, following the representation of Eq.~(\ref{lincom}) and evolving it in the Heisenberg picture through the corresponding LUCJ circuit in order to calculate the energy expectation value
\begin{align}
    E &= \langle {\Phi} | U_L^\dagger H_{e} U_L | {\Phi} \rangle.
\end{align}
We perform these simulations for a selection of polycyclic aromatic hydrocarbon molecules. 
In particular, we consider benzene $\mathrm{C}_6\mathrm{H}_6$, and linear fusions of $m$ benzene rings, namely naphthalene, anthracene, and so forth. 
In general, we consider $\mathrm{C}_{2+4m}\mathrm{H}_{4+2m}$ with $n_\mathrm{orb}=2+4m$ spatial orbitals with two spin-states each and $n_\mathrm{elec}=2+4m$ electrons in the $\pi$-orbital active space of the carbon atoms. 
Therefore we take the energy expectation value with respect to the Hartree-Fock ansatz
\begin{equation}
|{\Phi}\rangle=|\overbrace{\underbrace{1\dots1}_{{n_\mathrm{elec}/2}}\underbrace{0\dots0}_{n_\mathrm{orb}-{n_\mathrm{elec}/2}}}^\alpha \overbrace{\underbrace{1\dots1}_{{n_\mathrm{elec}/2}}\underbrace{0\dots0}_{n_\mathrm{orb}-{n_\mathrm{elec}/2}}}^{\beta}\rangle.
\end{equation}
This set of molecules allows us to study the scaling behavior of the complexity of the simulations with respect to the electronic active space as a function of $m$ in a systematic manner.
The number of gates in these circuits scales quadratically with $m$ and linearly with $L$. 
In the case of decacene $\mathrm{C}_{42}\mathrm{H}_{24}$ and $L=1$, the LUCJ circuit consists of $8020$ quantum gates.

Furthermore in these LUCJ circuit simulations, we employ a modified evaluation strategy to reduce the numerical complexity.
For this, note that the arrangement of gates in the first layer of LUCJ circuits follows a diamond-shaped brick-wall structure following the light-cone originating from the Hartree-Fock edge {between occupied and virtual orbitals}, as we show in Fig.~\ref{fig:cartoonlucj}~(b). 
If during the simulation any site $j$ is no longer affected by any transformation throughout the remainder of the circuit, we reduce the number of Fermi strings retained in the simulation by tracing out that $j$th site and removing it from the simulation. 
{In these circuits, we remove sites from the boundaries of the remaining modes within each spin sector.}
We do this whenever possible to reduce the complexity of our simulations.
We explain this early evaluation procedure in more detail in App.~\ref{app:earlyevaluation}.

\begin{figure*}
    \centering
    \includegraphics[width=1\linewidth]{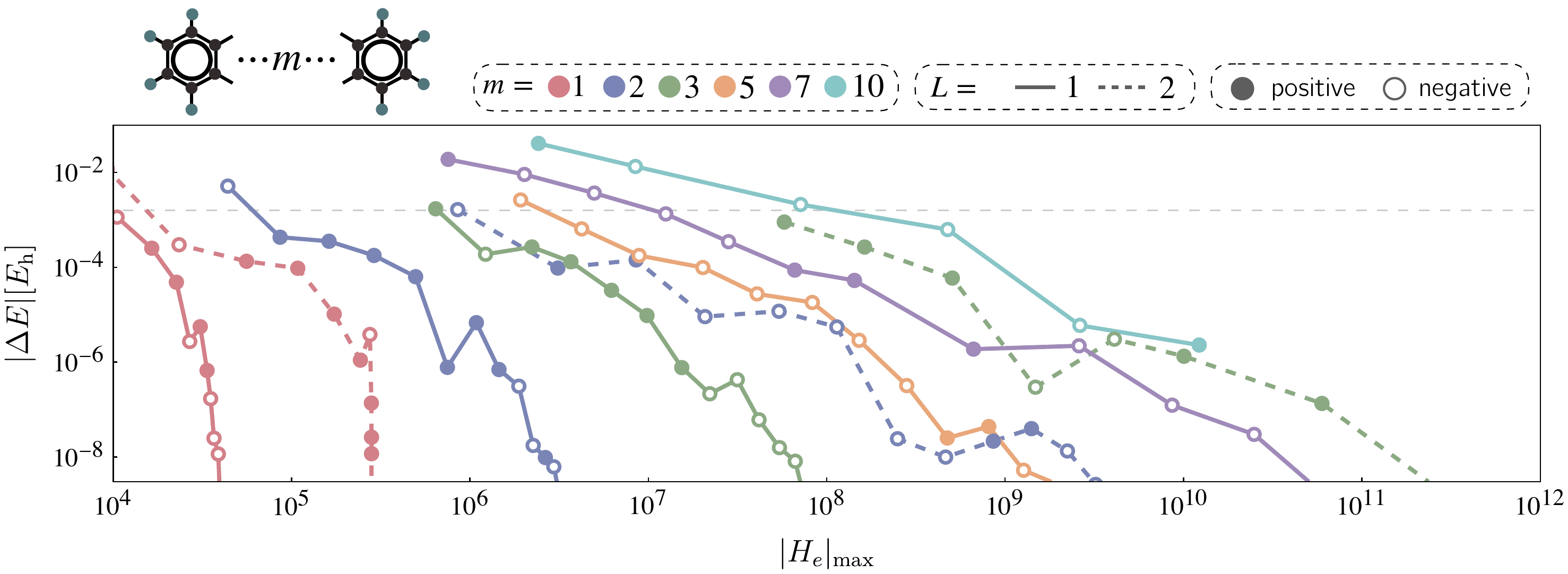}
    \caption{
    The absolute error of the LUCJ {circuit} energies with respect to the effective complexity for different molecules, numbers of LUCJ layers, and truncation thresholds. 
    Empty markers indicate negative values {of $\Delta E$}. 
    The errors are taken with respect to the corresponding energy $E^*$ of the highest accuracy simulation that we ran for a given molecule and number of layers. 
    The arrows indicate the number of Fermi strings of these highest accuracy simulations.
    The dashed horizontal line indicates the threshold of chemical accuracy ($1.59\,\mathrm{m}E_\mathrm{h}$).
    The values of $\epsilon_0$ used for these simulations range from $10^{-3}$ to $10^{-12}$, but we omit a few results obtained from large $\epsilon_0$ to avoid visual clutter.
    }
    \label{fig:relative}
\end{figure*}

In Fig.~\ref{fig:energies}~(a) we show the energies that we obtain from LUCJ circuits with varying numbers of layers $L$ and for different polymers, indicated by $m$. 
We denote the difference of these energies from the Hartree-Fock energies $E_\mathrm{HF}=\langle\Phi|H_e|\Phi\rangle$ such that the results between different polymers are easier to compare.
The dashed lines indicate the CCSD energies of the different polymers.
The energies that we show are the ones from our highest accuracy simulations, i.e., with the smallest value of $\epsilon_0$, and which we denote as $E^*$. 
As a reference solution, we show the energies that we obtain using the fermionic state-vector simulation package $\texttt{ffsim}$ as black circles. 
Due to the numerical constraints of that method, we only show these reference energies up to $m=3$.
Whenever a comparison is possible, we find that our method correctly reproduces the exact {circuit energies}.
We are not concerned with the absolute value of these energies, but rather with accurately simulating the LUCJ circuits and we are therefore indifferent to the quality of the circuits in terms of their ability to provide good approximations to the ground state.
Our goal is not to variationally optimize this energy, but to study how well our numerical method performs in simulating given circuits in the Heisenberg picture, as a demonstration of our method as a versatile fermionic simulation framework. 
The numerical values of energies from LUCJ circuits like the ones we show here depend on the details of how the circuit parameters are optimized. This constitutes a pre-processing step for which we utilize existing numerical frameworks. 
We explain the procedure of how we obtain the LUCJ circuits in App.~\ref{app:lucjs}.

In Fig.~\ref{fig:energies}~(b) we show the effective complexity $|H_e|$ throughout simulations of $L=1$ (solid lines) and $L=2$ (faint lines) for different polymers. These are the simulations that produce $E^*$, and thus are the simulations with the largest amount of Fermi strings. 
The effective complexity displays systematic behavior that determines the overall computational resources necessary to simulate this class of circuits. 
In the beginning of simulating the orbital rotations, the retained set of Fermi strings in our representation is restricted to single- and two-body terms, because the initial Hamiltonian contains only such terms and orbital rotations cannot generate higher-order terms. 
During the later part of the circuit, the density-density interactions increase the number of Fermi strings, as higher-order terms are generated.
This is followed by a sudden drop in effective complexity, as a direct consequence of the early evaluation tracing out fermionic sites as soon as the rest of the circuit will no longer act on them. In the case of $L=1$, this happens directly after the density-density interaction layer, whereas in the case of $L=2$ the early evaluation occurs deeper into the circuit, such that the number of Fermi strings saturates prior to it. 
Therefore, the difference in the maximal number of Fermi strings for $L=1$ and $L=2$ is the reduction in complexity obtained due to early evaluation and which reaches several orders of {magnitude}.
We do not show the corresponding data for $L > 2$ here, since the number of Fermi strings saturates for $L=2$ and the complexity is largely unaffected such that the benefits of early evaluation first and foremost apply to the case of $L=1$.

In order to study the convergence behavior and accuracy of our method with respect to the effective complexity, we define the energy error
\begin{equation} 
    \Delta  E = E -  E^*.
\end{equation}
The energy $E^*$ refers to the most accurate result that we obtain for a given polymer and number of LUCJ layers, and {is the value} that we show in Fig.~\ref{fig:energies}~(a). {The deviations $\Delta E$ measure numerical agreement for a fixed circuit.}
In Fig.~\ref{fig:relative} we show the magnitude of the error $\Delta E$ with respect to the maximal number of Fermi strings $|H_e|_\mathrm{max}$ in the representation of $H_e$ throughout a given simulation. 
Due to truncation, it is possible that the error becomes negative such that simulations can produce energies below the {reference circuit energy}. 
We indicate such errors with empty markers.
Every data point corresponds to a single simulation that we perform with a fixed value of the truncation threshold $\epsilon_0$.
 
For a given polymer and number of LUCJ layers, we find that the {energy} error decreases quickly as the effective complexity converges to a value that depends on $m$ and $L$.
Naturally, the smaller polymers require a smaller number of Fermi strings to achieve a given accuracy. 
In the case of $L=1$, we see that even large polymers can be simulated with very high accuracy. 
In the cases of $L>1$, larger molecules require a lot more memory and the number of {Fermi strings inferred from convergence can exceed} our memory limitation of approximately $10^{12}$ Fermi strings.
While exact simulations naturally require a very large number of Fermi strings, the threshold of chemical accuracy ($1.59\,\mathrm{m}E_\mathrm{h}$) {relative to our reference circuit energies} is consistently reached with orders of magnitude less Fermi strings within our simulations. {This threshold concerns numerical simulation of a fixed LUCJ circuit.}
This is significant, because as an approximate method with a target of chemical accuracy, we find that we can simulate LUCJ circuits with $L=1$ for polymers up to decacene $\mathrm{C}_{42}\mathrm{H}_{24}$ without approaching numerical limitations.
From the overall convergence behavior that we find for simulations of LUCJ circuits, it is reasonable to assume that we can obtain {energy deviations from the corresponding reference energies} below chemical accuracy for molecules of sizes beyond what we show here.
However, the errors of such simulations would be with respect to values of $E^*$ that are obtained with comparatively large truncation thresholds and such have non-negligible error themselves.
Results from such simulations might very well be useful for certain use-cases, but we do not present them here due to the reduced confidence in the energy error.

In the case of LUCJ simulations, the {average} angle of the density-density interaction gates of the optimized circuits {tends} to be small. Therefore the branches of the transformations associated with expanding the effective complexity by generating new higher-order Fermi strings have small coefficients as well, and are thus easier to approximate through truncated dynamics. In contrast, {the fixed-angle circuits with $\theta_0=\pi/4$ considered below are} more difficult, in the sense that resulting branches of the transformation have balanced coefficients and our truncation heuristics can not approximate them well. 
This connects to the behavior of Pauli propagation methods, which {tend} to perform well for transformations that are close to the identity or close to Clifford gates~\cite{rudolph25}.

\begin{figure}
    \centering
    \includegraphics[width=1\linewidth]{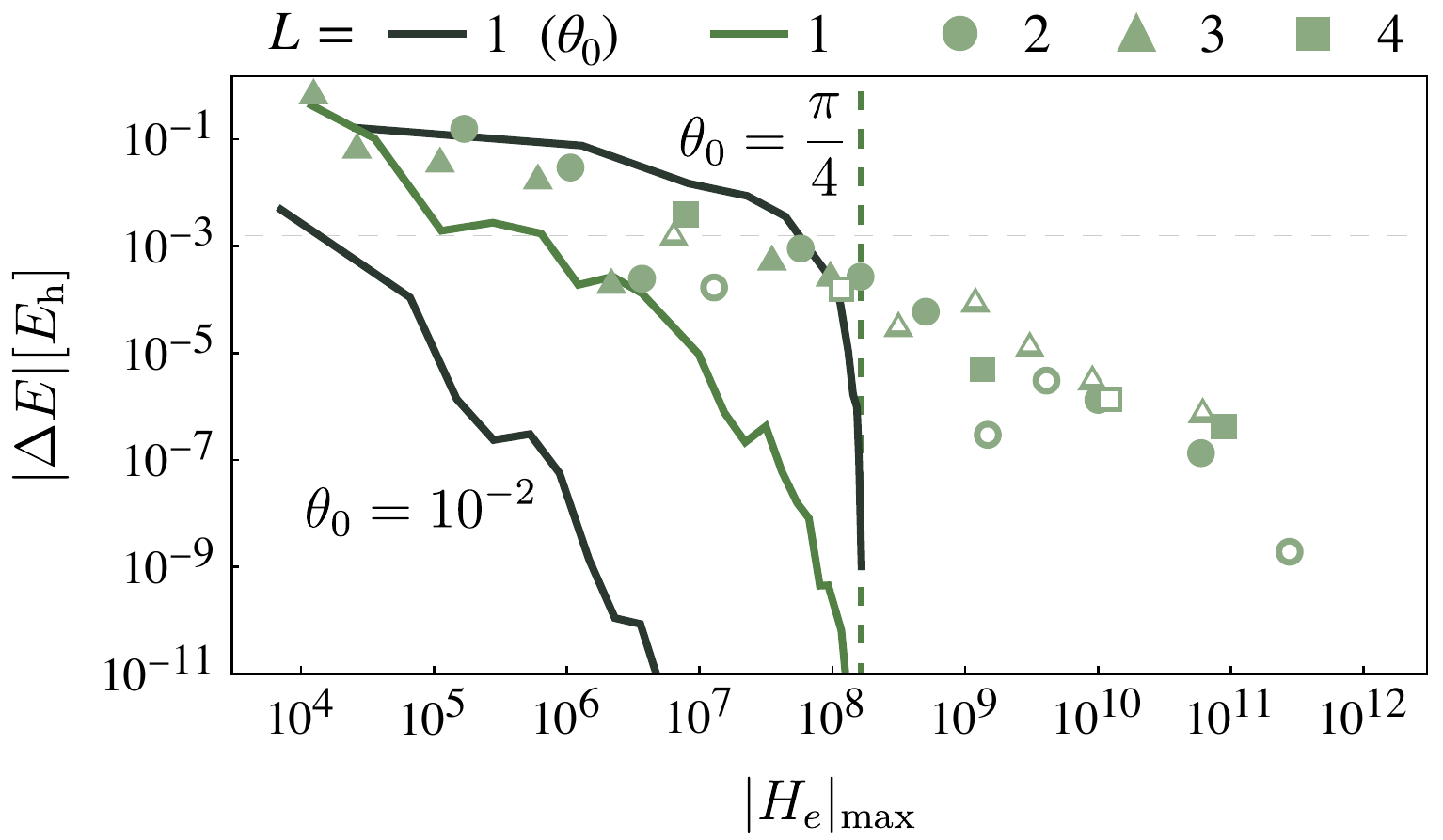}
    \caption{The magnitude of the energy error with respect to the effective complexity for anthracene ($m=3$) for $L=1$ (green line) and $L=2,3,4$ (markers), and the same circuit for $L=1$ but with all angles fixed to $\theta_0=\pi/4$ and $0.01$ (black lines). The dashed vertical line indicates the number of Fermi strings to which the simulations converge in the cases of $L=1$. Note that the energy errors of the optimized and the fixed-angle circuits are with respect to different reference energies.}
    \label{fig:random}
\end{figure}

We compare the convergence behavior of the case of $L=1$ for $m=3$, that we show in Fig.~\ref{fig:relative}, to that of simulations of the same circuit structure but with all rotational angles fixed at a value $\theta_0$. 
We show this comparison in Fig.~\ref{fig:random}, for the two cases of $\theta_0=\pi/4$ and $\theta_0=10^{-2}$, corresponding to artificially hard and easy cases, respectively.
In these cases, {the simulations approach the same saturation} number of Fermi strings $|{H_e}|_\mathrm{max}\approx 2\times 10^8$ as the optimized LUCJ circuit, but with very different convergence behavior. 
In the case of the easy circuits, the convergence behavior is more well-behaved, with high accuracy solutions requiring only a fraction of the maximal number of Fermi strings. 
The results of the same optimized circuits that we show in Fig.~\ref{fig:relative}, show convergence behavior that expectedly falls somewhere in between these two extremes.
We also show the energy error of $m=3$ for $L=2,3,4$, which approach a much larger number of Fermi strings, because the benefits of early evaluation are diminished. 
Here we see that the convergence behavior for different values of $L$ remains similar, such that the depth of the circuits seemingly does not affect the results as much as the magnitude of transformations, which for the optimized parameters is similar between different values of $L$.

\section{Conclusion}\label{sec:conclusion}

We have put forth a scalable numerical framework dedicated to simulating dynamics of fermionic systems. 
This method is an extended variant of our recently established high-performance ORQA algorithm~\cite{orqa2, orqa1}.
While our initial algorithm is reminiscent of Pauli propagation methods, our new method extends its capabilities to simulating fermionic systems directly. 
This variant is fully compatible with the parallelized computational structure in Ref.~\cite{orqa2}, such that we directly integrate the two methods into one framework. 
Consequently, this fermionic variant {uses the same parallelization strategy as} the original method.
Our method is capable of performing transformations generated by quadratic and quartic fermionic generators which span a very wide range of possible many-body systems that {become} accessible through our framework. 

We demonstrate our method on { two examples that are} motivated by recent experiments using state-of-the-art quantum computational hardware. 
{
In our first example, we simulate Trotterized quantum annealing in a spinless Fermi-Hubbard model in two dimensions, inspired by Ref.~\cite{Nigmatullin_2025}. We perform this protocol for a system of size $8\times 8$, and obtain high-accuracy results for different degrees of Trotterization. We demonstrate how the simulation benefits from a decreased Trotter step-size as the number of necessary Fermi strings reduces at a rate that outpaces the resulting increase in layer count. We further show {comparable relationships between} the error in energy density {and the number of retained Fermi strings,} regardless of whether truncation is performed throughout the simulation, or at the very end. }

In our second example, we simulate the action of LUCJ circuits on electronic structure Hamiltonians for different polyaromatic hydrocarbon molecules. 
We do this up to decacene $\mathrm{C}_{42}\mathrm{H}_{24}$ and analyze the convergence behavior and complexity of our simulations. 
We employ an optimized evaluation strategy that in practice reduces the computational complexity of single-layer LUCJ circuits by orders of magnitude. 
We analyze the relationships between accuracy and complexity, and attribute its structure to the magnitude of the transformations in the circuits. 
We demonstrate this by showing how the convergence behavior and numerical hardness of single-layer LUCJ circuits changes when we fix the circuit parameters to values of different magnitudes.

We have put forth an extension of the high-performance ORQA framework to generic fermionic systems. While we do not demonstrate it here, our method is readily available for imaginary time-evolution with the same transformations for which we have provided the derivations. Thanks to the natural similarity to fermionic systems, our method {can also be extended to} hardcore bosonic systems by {deriving the corresponding update rules from their commutation relations}. 
Our demonstration suggests that our algorithm can provide direct benefit to quantum-hybrid computational pipelines by redistributing parts of the quantum workload onto classical hardware {for molecules beyond the sizes accessible to state-vector reference calculations}. 
Recent experiments suggest that the current state of research is approaching genuine demonstrations of advantage on tasks where state-of-the-art numerical methods are outperformed by quantum hardware. 
We consider our method one such computational framework that {provides a classical baseline for assessing} current quantum hardware, and should therefore be taken into account in quantum advantage demonstrations that deal with fermionic systems.

\section*{Acknowledgments}
We are grateful to Mario Motta, Antonio Mezzacapo, Fangchun Liang, and Nonia Vaquero-Sabater for fruitful discussions about this project. We also thank Tomonori Shirakawa and Kazuma Nagao for their valuable input.
A part of the numerical simulations was performed using the HOKUSAI supercomputer at RIKEN (Project ID RB240003).
A portion of this work is based on results obtained from project JPNP20017, supported by the New Energy and Industrial Technology Development Organization (NEDO). 
This study was also supported by JSPS KAKENHI 
Grants 
No. JP21H04446 and
No. JP22K03520.
We are additionally grateful for funding from JST COI-NEXT (Grant No. JPMJPF2221) and the Program for Promoting Research on the Supercomputer Fugaku (Grant No. MXP1020230411) by MEXT, Japan.  
We also acknowledge support from the UTokyo Quantum Initiative, 
the RIKEN TRIP project (RIKEN Quantum), and
the COE research grant in computational science from Hyogo Prefecture and Kobe City through the Foundation for Computational Science.

\ExplSyntaxOn
\ProvideDocumentCommand \bibfield {mm} {#2}
\NewCommandCopy \savedbibfield \bibfield

\cs_new:Npn \firstauthor:w #1\bibinfo#2#3#4\q_stop
  { \bibinfo{#2}{#3}~\emph{et~al.},\ }

\RenewDocumentCommand \bibfield {mm}
  {
    \regex_match:nnTF
      { \A \cB\{author\cE\} ( .*? \c{bibinfo}\cB\{author\cE\} ){11} }
      { {#1}{#2} }
      { \savedbibfield{#1}{\firstauthor:w #2\q_stop} }
      { \savedbibfield{#1}{#2} }
  }
\ExplSyntaxOff
\bibliography{lit}

\appendix
\onecolumngrid
\raggedbottom
\newpage
\newpage

\section{Construction of LUCJ circuits}\label{app:lucjs}
The numerical pipeline for generating the LUCJ circuits that we use throughout this work involves several steps that make use of a set of different computational frameworks. We begin by constructing the molecular geometry in the sto-6g basis and parsing it into a restricted Hartree-Fock calculation with the \texttt{pyscf}~\cite{pyscf} package. 
For the polymers that we study in this work, we use the carbon-carbon distance $r_{\mathrm{CC}}=1.397\si{\angstrom}$ and the carbon-hydrogen distance $r_{\mathrm{CH}}=1.084\si{\angstrom}$.
In \texttt{pyscf}, we then obtain the single- and double-excitation amplitudes from CCSD calculations, and the electronic interaction integrals from complete active space configuration interaction (CASCI) calculations within the $\pi$-space of the polyaromatic hydrocarbon molecules. 
We use the excitation amplitudes and specify the 1D connectivity to generate LUCJ circuits. 
Our connectivity in particular contains the links $(p,p+1)$, {$0\leq p< n_\mathrm{orb}-1$} for interactions between equal spins, and $(p,p)$, {$0\leq p < n_\mathrm{orb}$} for interactions between opposite spins.
We optimize the circuit parameters using the methods provided by \texttt{ffsim}~\cite{ffsim}. 
We use multi-stage optimization with the L-BFGS-B method, a tolerance of $10^{-6}$, a regularization of $10^{-2}$, and $10^5$ optimization iterations. For a LUCJ circuit with $L$ layers we start the multi-stage optimization with $5+2L$ layers. For details of these methods we refer to the documentation of \texttt{ffsim}.
We then parse these circuits to \texttt{qiskit}~\cite{qiskit2024} and use the built-in methods to optimize their structure for a generic backend to reduce gate count. 
The LUCJ circuits constructed in this way in the format of \texttt{qiskit} consist of controlled phase gates, $XX+YY$ gates, and local $Z$ gates. 
We convert these gates into our ORQA format into transformations generated by density-density interactions {$V^0_{i,j,j,i}$}, orbital rotations $T^0_{i,j}$, and local density terms $T^0_{i,i}$, respectively. {The identities $V^0_{i,j,j,i}=2n_in_j$ for $i\ne j$ and $2n_i^2=T^0_{i,i}=2n_i$ fix the corresponding gate-angle factors.} The $XX+YY$ gates are surrounded by single-qubit $Z$ gates. We omit these $Z$ gates in the illustrations that we show in the main-text, for simplicity. 
We also parse the electronic integrals into our ORQA format to construct the initial Hamiltonian of our simulations. 
We finally load the resulting circuit and initial Hamiltonian into our \texttt{C++}/\texttt{MPI} ORQA framework and run our simulations on the supercomputer Fugaku. 

\section{Early Evaluation}\label{app:earlyevaluation}
\begin{figure}[t]
\includegraphics[width=0.5\linewidth]{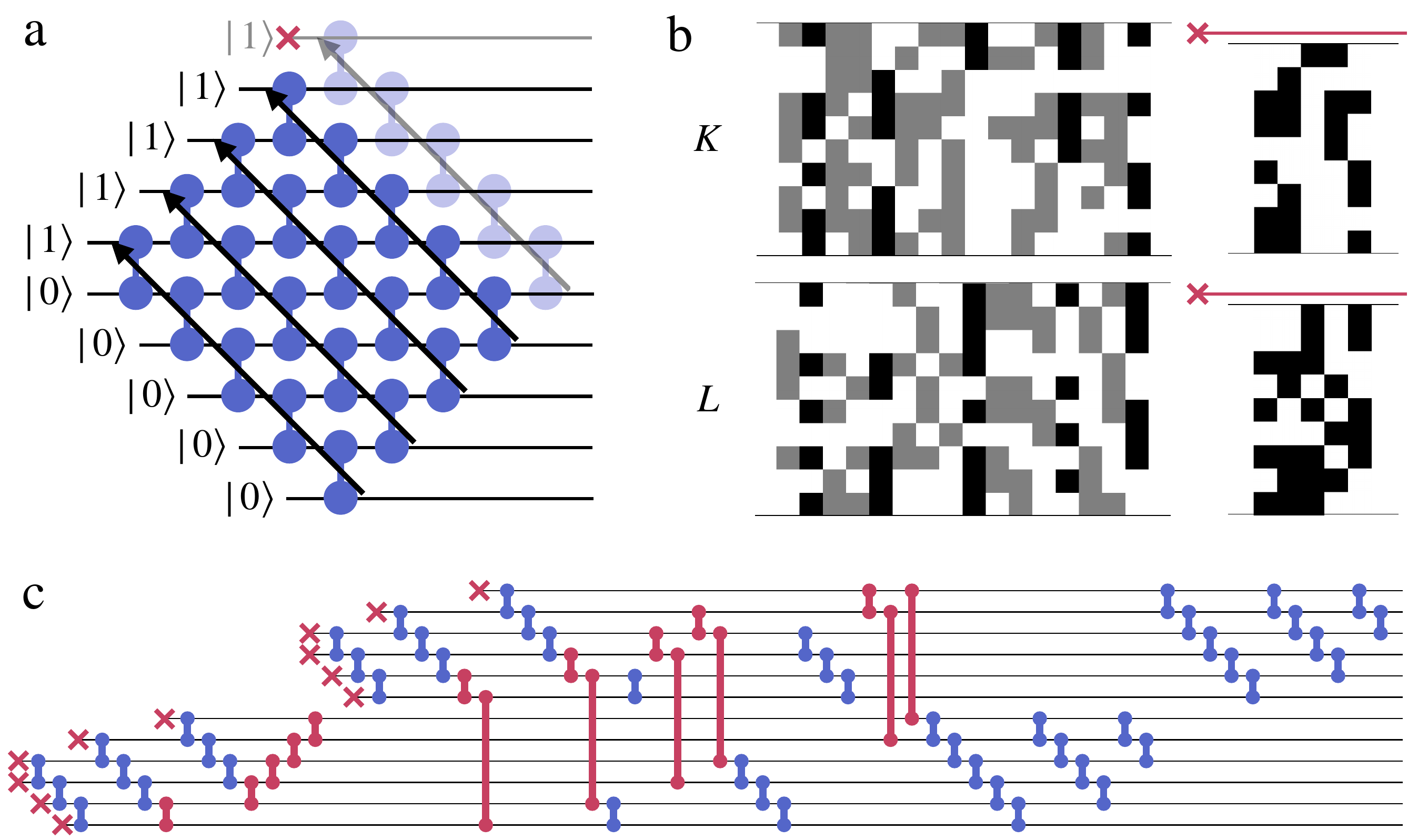}
\caption{
    (a) Illustration of the order in which gates are applied in order to perform early evaluation. Following the arrows frees qubits quickly, such that the number of Fermi strings can be reduced.
    (b) Illustrative example of how the early evaluation reduces the bit strings $KL$.
    (c) Order of gates in the LUCJ circuit for $m=1$ and $L=1$. Red crosses indicate early evaluation. Orbital rotations are displayed in blue, and density-density gates in red.
    }\label{fig:early}
\end{figure}

Consider an {even operator} $O$ spanned by Fermi strings $C_{KL}$, and a site $j$ {at either boundary of the remaining ordered modes} that we want to remove.
{LUCJ gates conserve parity in each spin sector, so we can apply this rule separately within each sector.}
There are always groups of four Fermi strings that differ only in $K_j$ and $L_j$, each of which has different coefficients $\nu_{K_j L_j}$ in a given representation $O$. 
We write 
\begin{align}
    O = \sum_{KL} O_{KL} C_{KL} = \sum_{K'L'}[\nu_{00}+\nu_{01} c_j + \nu_{10} c^\dagger_j + \nu_{11} c^\dagger_j c_j ]\otimes C_{K'L'}\label{sep_op},
\end{align}
where $K'$ and $L'$ represent the system with $j$ traced out.
We understand the tensor product in this expression to respect our canonical operator order, but write it as is for simplicity.
Tracing out the $j$th site with respect to the local state $|q\rangle_j$ gives
\begin{align}
   O'=\langle q|_j O |q\rangle_j =  \sum_{K'L'} \underbrace{[\nu_{00}+ q \nu_{11} ]}_{O'_{K'L'}}  C_{K'L'}.
\end{align}
Then $O'$ is the new representation after performing the reduction.
Since this reduction can be applied to arbitrary linear combinations of Fermi strings, it reduces the effective complexity by a factor of up to $4$. 
While this has some qualities of a truncation heuristic, it is worth pointing out that this reduction does not introduce any error despite reducing the number of Fermi strings significantly.
Fig.~\ref{fig:early} illustrates the order of evaluating gates in a given circuit structure, in order to {perform} this reduction early.

\section{Derivation of real-time transformations}\label{app:realtime}

With the definition in Eq.~(\ref{CKL}) of the main-text, we calculate the action of transformations of the type
\begin{align}
    C_{KL} \rightarrow e^{-i\theta C^a_{IJ}}C_{KL}e^{i\theta C^a_{IJ}}
\end{align}
for select classes of generators $C^a_{IJ}$, and express them using bit-wise operations on the space of indices. 
Throughout these calculations we require expressions that count the occurrences of operators in $C_{KL}$. 
For this we define {for $i\ge j$}
\begin{align}
    K_i^j &= \sum_{k={j+1}}^{{i-1}} K_k\\
    L_i^j &= \sum_{k={j+1}}^{{i-1}} L_k,
\end{align}
where $K_k$ and $L_k$ are the $k$th bits of $K$ and $L$, respectively.
{For prefixes that include mode $0$, we define $K^{\prime i}=K_{-1}^i=\sum_{r=0}^{i-1}K_r$ and $L^{\prime i}=L_{-1}^i=\sum_{r=0}^{i-1}L_r$.}

\subsection{Density-density interaction terms}
We consider the transformation generated by density-density interaction terms $C^a_{IJ}=n_pn_r$ {with $p\ne r$.
For $p=r$, the generator reduces to $n_r$ and the transformation is}
\begin{equation}
    {e^{-i\theta n_r}C_{KL}e^{i\theta n_r}=e^{i\theta(L_r-K_r)}C_{KL}}.
\end{equation}
We write 
\begin{align}
    e^{-i\theta n_pn_r}C_{KL}e^{i\theta n_pn_r} &=  (1+{(e^{-i\theta} - 1)} n_pn_r) C_{KL} (1+{(e^{i\theta} - 1)}n_pn_r)\\
    &= C_{KL} + [
        (\cos(\theta)-i\sin(\theta)-1)n_pn_r C_{KL} 
        \\ 
        &+
        (\cos(\theta)+i\sin(\theta)-1) C_{KL} n_pn_r
        +
        2(1-\cos(\theta))n_pn_r C_{KL} n_pn_r
        ]\\
        &= C_{KL} +
        [
(\cos(\theta)-1)(\{C_{KL},n_pn_r\}
-2 n_pn_r C_{KL}n_pn_r)
+
i\sin(\theta)(([C_{KL},n_pn_r] ))
]\\
&= C_{KL} +
        [
(\cos(\theta)-1)[[C_{KL},n_pn_r],n_pn_r]
+
i\sin(\theta)[C_{KL},n_pn_r] 
        ].
\end{align}
In the last step we have used the idempotency of $n_pn_r$ to rewrite the expression that gives the nested commutator.
Consider now the expression $n_rC_{KL}$, and assume that $K_r=1$.
In that case $n_r$ {commutes} up to the position of $c^\dagger_r$.
The local operators give $c_r^\dagger c_r c_r^\dagger=c_r^\dagger-0$ and therefore $K$ does not change.
Alternatively, if $K_r=0$, we move $n_r$ up to the position $r$, leave $c^\dagger_r$ and anti-commute $c_r$ up to position $r$ on the annihilation operator side of $C_{KL}$, collecting a minus for each anti-commutation.
If $L_r=1$, but $K_r=0$, the entire string vanishes, because we find $c^2_r$.
We summarize this as
\begin{equation}
    n_r C_{KL} = K_r C_{KL} + (-1)^{\sum_{i=0}^{r-1}{(}K_i+L_i{)}}C_{K\veebar 2^r\,\,L\veebar 2^r}(1-K_r)(1-L_r),
\end{equation}
where $\veebar$ denotes the logical exclusive or. 
For brevity we denote 
\begin{equation}
    S_{KL}^r =  (-1)^{\sum_{i=0}^{r-1}{(K_i}+{L_i)}} 
\end{equation}
and note that $S^r_{KL}=S^r_{LK}$.

Following the same reasoning, we continue to the two-density expressions
\begin{align}
    n_p n_r C_{KL} &= K_p K_r C_{KL} + S^p_{K \veebar 2^r\,\,L \veebar 2^r} S^r_{KL} C_{K \veebar 2^r \veebar 2^p\,\,L \veebar 2^r \veebar 2^p}(1-K_r)(1-K_p)(1-L_r)(1-L_p)\\
    &+S^r_{KL} C_{K \veebar 2^r\,\,L \veebar 2^r}K_p(1-K_r)(1-L_r)+S^p_{KL} C_{K \veebar 2^p\,\,L \veebar 2^p}K_r(1-K_p)(1-L_p).
\end{align}
The expression $S^p_{K \veebar 2^r\,\,L \veebar 2^r} S^r_{KL}$ has to be symmetric, because $n_p$ and $n_r$ commute.
Therefore we can define the symmetric expression
\begin{equation}
    S^{r,p}_{K \veebar 2^r \veebar 2^p\,\,L \veebar 2^r \veebar 2^p} = S^p_{K \veebar 2^r\,\,L \veebar 2^r}S^r_{KL}.\label{eq:two-density-sign}
\end{equation}
The other order of operators analogously yields
\begin{align}
    C_{KL}n_p n_r  &= L_p L_r C_{KL} + S^p_{K \veebar 2^r\,\,L \veebar 2^r} S^r_{KL} C_{K \veebar 2^r \veebar 2^p\,\,L \veebar 2^r \veebar 2^p}(1-K_r)(1-K_p)(1-L_r)(1-L_p)\\
    &+S^r_{KL} C_{K \veebar 2^r\,\,L \veebar 2^r}L_p(1-K_r)(1-L_r)+S^p_{KL} C_{K \veebar 2^p\,\,L \veebar 2^p}L_r(1-K_p)(1-L_p)
\end{align}
With this the commutator simplifies to
\begin{align}
    [C_{KL}, n_pn_r] &= (L_pL_r-K_pK_r)C_{KL} + (L_p-K_p)(1-K_r)(1-L_r)S^r_{KL} C_{K \veebar 2^r\,\,L \veebar 2^r} \\
    &+ ({L_r-K_r})(1-K_p)(1-L_p)S^p_{KL} C_{K \veebar 2^p\,\,L \veebar 2^p}.
\end{align}
Note that there appear three mutually exclusive expressions
\begin{align}
    a_0 &= L_p L_r-K_pK_r\\
    a_r &= (L_p-K_p)(1-K_r)(1-L_r)\\
    a_p &= (L_r-K_r)(1-K_p)(1-L_p).
\end{align}
In the case that all of them vanish, the commutator vanishes, and the overall transformation acts trivially.
We now consider what happens in the three cases where one term survives.

\subsubsection{Case $|a_0|=1$:}
The commutator simplifies to 
\begin{align}
    [C_{KL},n_pn_r] &= a_0C_{KL}
\end{align}
and the transformation becomes
\begin{align}
e^{-i\theta n_pn_r}C_{KL}e^{i\theta n_pn_r} 
&= C_{KL} +
        [
(\cos(\theta)-1)[[C_{KL},n_pn_r],n_pn_r]
+
i\sin(\theta)[C_{KL},n_pn_r] 
]\\ 
&=C_{KL} +
[
(\cos(\theta)-1)[a_0C_{KL},n_pn_r]
+
i\sin(\theta)(a_0 C_{KL})
]\\
&=C_{KL} +
[
(\cos(\theta)-1)C_{KL} 
+
i a_0 \sin(\theta)C_{KL}
]\\
&=
e^{a_0 i \theta}C_{KL}.
\end{align}

\subsubsection{Case $|a_r|=1$:}
The commutator simplifies to
\begin{align}
    [C_{KL},n_pn_r] &= a_rC_{K \veebar 2^r\,\,L \veebar 2^r} S^r_{KL}.
\end{align}
The second commutator needs to be evaluated with some care.
We know that $(K \veebar 2^r)_r=(L \veebar 2^r)_r=1$, because $|a_r|=1$ implies $K_r=L_r=0$.
Therefore, $a'_r=0$ and $a'_p=0$ for the second commutator, where the prime denotes that this is with regards to the second commutator.
It is $a'_r=0$, because $(1-(L \veebar 2^r)_r)=0$, and it is $a'_p=0$, because $((L \veebar 2^r)_r-(K \veebar 2^r)_r)=0$.
We are therefore left with $a'_0=L_p-K_p$ which gives
\begin{align}
    [[C_{KL},n_pn_r],n_pn_r] &= a_r(L_p-K_p)C_{K \veebar 2^r\,\,L \veebar 2^r}S^r_{KL}\\
    &=  C_{K \veebar 2^r\,\,L \veebar 2^r}S^r_{KL}.
\end{align}
Here we used that we already know $L_p-K_p=a_r$, because we started with $|a_r|=1$ for the first commutator, and also that $a_r^2=1$.
This gives 
\begin{align}
    e^{-i\theta n_pn_r}C_{KL}e^{i\theta n_pn_r} 
    &= C_{KL} +
            [
    (\cos(\theta)-1)C_{K \veebar 2^r\,\,L \veebar 2^r}S^r_{KL}
    +
    i a_r \sin(\theta)C_{K \veebar 2^r\,\,L \veebar 2^r} S^r_{KL}
    ]\\
    &= C_{KL} +
    S^r_{KL}[
    (\cos(\theta)-1)
    +
    i a_r\sin(\theta)
    ]C_{K \veebar 2^r\,\,L \veebar 2^r}\\
    &= C_{KL} +
    S^r_{KL}
    (e^{a_r i \theta}-1)
    C_{K \veebar 2^r\,\,L \veebar 2^r}.
\end{align}

\subsubsection{Case $|a_p|=1$:}
Analogously to the previous case it is 
\begin{align}
    e^{-i\theta n_pn_r}C_{KL}e^{i\theta n_pn_r} 
    &= C_{KL} +
    S^p_{KL}
    (e^{a_pi\theta}-1)
    C_{K \veebar 2^p\,\,L \veebar 2^p}. 
\end{align}

We collect these three cases into the general expression
\begin{equation}
    e^{-i\theta n_pn_r}C_{KL}e^{i\theta n_pn_r}
    =C_{KL}
    + S^j_{KL}(e^{a_ji\theta}-1)C_{K \veebar I_j\,\,L \veebar I_j}
\end{equation}
with $j\in\{0,r,p\}$ such that $|a_j|=1$.
It is $S^0_{KL}=1$ and we have defined
\begin{equation}
    I_j=\begin{cases}
        0, &|a_0|=1\\
        2^r, &|a_r|=1\\
        2^p, &|a_p|=1\\
    \end{cases}.
\end{equation}

\newpage 
\subsection{Even quadratic terms}

We consider single-body processes $C^a_{IJ}=i^a(c^\dagger_ic_j+(-1)^a c^\dagger_j c_i)$ with {$i>j$}.
This operator commutes with $c^{(\dagger)}_k$ if $k\not = i$ and $k\not = j$.
So naturally the interesting cases are $k=i$ or $k=j$.
It is 
\begin{align}
    [c^\dagger_ic_j+(-1)^ac^\dagger_jc_i,c_i^\dagger] &= (-1)^a c^\dagger_j \\
    [c^\dagger_ic_j+(-1)^ac^\dagger_jc_i,c_i] &=  -c_j \\
    [c^\dagger_ic_j+(-1)^ac^\dagger_jc_i,c_j^\dagger] &=  c^\dagger_i \\
    [c^\dagger_ic_j+(-1)^ac^\dagger_jc_i,c_j] &= -(-1)^a c_i
\end{align}
such that  corresponding transformation acts on single operators as given by the Baker-Campbell-Hausdorff relation
\begin{align}
    c_i^\dagger &\rightarrow c_i^\dagger \cos(\theta) - i^{1-a} c^\dagger_j\sin(\theta) \\ 
    c_i &\rightarrow c_i \cos(\theta) + i^{1+a} c_j\sin(\theta) \\ 
    c_j^\dagger &\rightarrow c_j^\dagger \cos(\theta) - i^{1+a} c^\dagger_i\sin(\theta) \\ 
    c_j &\rightarrow c_j \cos(\theta) + i^{1-a} c_i \sin(\theta). 
\end{align}

We can now consider different cases.
$K_i=K_j=0$ is trivial.
$K_i=K_j=1$ produces 
\begin{align}
    &(c_i^\dagger \cos(\theta) - i^{{1-a}}  c^\dagger_j\sin(\theta))(c_j^\dagger \cos(\theta) - i^{{1+a}}   c^\dagger_i\sin(\theta)) =c_i^\dagger c_j^\dagger( \cos^2(\theta) + \sin^2(\theta)) = c_i^\dagger c_j^\dagger.
\end{align}
The rotations cancel each other. Only if $K_i\not = K_j$ do we get a non-trivial case, which will then be given by the equations above.

We can now look at the action of such a transformation on an arbitrary Fermi string $C_{KL}$. 
We know that at most two local transformations as above can appear. 
One due to $K$ and one due to $L$.
For $K_i=1$ and $K_j=0$ and $L_j=L_i$, only a rotation due to $K$ emerges and we write
\begin{align}
    C_{KL} &\rightarrow C_{KL} \cos(\theta) - i^{1-a} (-1)^{K_i^j} C_{K\veebar 2^i\veebar 2^j\,\,L}\sin(\theta)
\end{align}
The sign $(-1)^{K_i^j}$ emerges, because if $c^\dagger_i$ is transformed to $c^\dagger_j$ for instance, then it has to be reordered into its correct position, collecting a set of sign-flips due to anti-commutation. 

For $K_i=0$ and $K_j=1$ it is
\begin{align}
    C_{KL} &\rightarrow C_{KL} \cos(\theta) - i^{1+a} (-1)^{K_i^j} C_{K\veebar 2^i\veebar 2^j\,\,L}\sin(\theta).
\end{align}

For $L_i=1$ and $L_j=0$ it is
\begin{align}
    C_{KL} &\rightarrow C_{KL} \cos(\theta) + i^{1+a} (-1)^{L_i^j} C_{K\,\,L\veebar 2^i\veebar 2^j}\sin(\theta).
\end{align}

For $L_i=0$ and $L_j=1$ it is
\begin{align}
    C_{KL} &\rightarrow C_{KL} \cos(\theta) + i^{1-a} (-1)^{L_i^j} C_{K\,\,L\veebar 2^i\veebar 2^j}\sin(\theta).
\end{align}

Further, there are four cases with $K_i\not = K_j$ and $L_i\not = L_j$, in each of which we have two rotations that occur at the same time.
For $K_i=L_i=1$ it is
\begin{align}
    C_{KL}\rightarrow 
    & C_{KL} \cos^2(\theta)-C_{K\veebar 2^i\veebar 2^j\,\, L}  i^{1-a} (-1)^{K_i^j} \sin(\theta)\cos(\theta) \\
    &+ C_{K\,\, L\veebar 2^i \veebar 2^j} i^{1+a} (-1)^{L_i^j} \sin(\theta) \cos(\theta) + C_{K\veebar 2^i \veebar 2^j\,\, L \veebar 2^i \veebar 2^j} (-1)^{K_i^j+L_i^j} \sin^2(\theta).
\end{align}

Repeating this for the other three cases, we find the general expression 
\begin{align}
    C_{KL}
    \rightarrow 
    & \cos^2(\theta) C_{KL}
    + (-1)^{a(L_iK_j+L_jK_i)}  (-1)^{K_i^j+L_i^j} \sin^2(\theta)
        C_{K\veebar 2^i\veebar 2^j\,\, L\veebar 2^i\veebar 2^j}\\
    &-  i^{1+a(K_j-K_i)}(-1)^{K_i^j} \sin(\theta)\cos(\theta) 
        C_{K\veebar 2^i\veebar  2^j\,\, L}
    +   i^{1+a(L_i-L_j)}(-1)^{L_i^j} \sin(\theta) \cos(\theta)
    C_{K\,\, L\veebar 2^i\veebar 2^j}.
\end{align}

\subsection{Anomalous quadratic terms}

In order to cover all possible quadratic terms, we also need to solve the transformations generated by anomalous terms $i^a (c^\dagger_i c^\dagger_j + (-1)^a c_j c_i)$.
{We take $i>j$.
In each case below, the bits not specified among $K_i$, $K_j$, $L_i$, and $L_j$ are zero for one- and two-operator terms, and one for three- and four-operator terms.
The} procedure to calculating these is analogous to the previous section. 
We present the results for transforming a Fermi string $C_{KL}$.

For single operator terms it is 
\begin{align}
    L_i=1: C_{KL} \rightarrow \cos(\theta) C_{KL} + i^{1+a} \sin(\theta) (-1)^{{K^{\prime j}} + {L^{\prime i}}} C_{K\veebar2^j\,L\veebar2^i}\\
    L_j=1: C_{KL} \rightarrow \cos(\theta) C_{KL} - i^{1+a} \sin(\theta) (-1)^{{K^{\prime i}} + {L^{\prime j}}} C_{K\veebar2^i\,L\veebar2^j}
\end{align}
and hermitian conjugates for $K_i=1$ and $K_j=1$.

For two-body terms there is 
\begin{align}
    L_i=L_j=1: C_{KL} &\rightarrow \cos(\theta)^2 C_{KL} + (-1)^a \sin(\theta)^2 (-1)^{K_i^j + L_i^j} C_{K\veebar2^i\veebar2^j\,L\veebar2^i\veebar2^j}\\ 
    &+ i^{1+a} \cos(\theta)\sin(\theta)((-1)^{L_i^j}C_{K\,L\veebar2^i\veebar2^j}{+}(-1)^{{K^{\prime j}}+{L^{\prime i}}}C_{K\veebar2^j\,L\veebar2^i}-(-1)^{{K^{\prime i}}+{L^{\prime j}}}C_{K\veebar2^i\,L\veebar2^j})
\end{align}
and its hermitian conjugate for $K_i=K_j=1$.
There are also the density terms 
\begin{align}
    K_i=L_i=1: C_{KL} &\rightarrow \cos(\theta)^2 C_{KL} + \sin(\theta)^2 ((-1)^{{K^{\prime i}}+{L^{\prime i}}} C_{K\veebar2^i \, L\veebar2^i} - (-1)^{K_i^j+L_i^j} C_{K\veebar2^j\veebar2^i \, L\veebar2^j\veebar2^i})\\
    &+ i \sin(\theta)\cos(\theta) (i^a (-1)^{{K^{\prime j}}+{L^{\prime i}}} C_{K\veebar2^j\,L\veebar2^i} - i^{-a} (-1)^{{K^{\prime i}}+{L^{\prime j}}}C_{K\veebar2^i\,L\veebar2^j})\\
    K_j=L_j=1: C_{KL} &\rightarrow \cos(\theta)^2 C_{KL} + \sin(\theta)^2 ((-1)^{{K^{\prime j}}+{L^{\prime j}}} C_{K\veebar2^j \, L\veebar2^j} - (-1)^{K_i^j+L_i^j} C_{K\veebar2^j\veebar2^i \, L\veebar2^j\veebar2^i})\\
    &{-} i \sin(\theta)\cos(\theta) (i^a (-1)^{{K^{\prime i}}+{L^{\prime j}}}C_{K\veebar2^i\,L\veebar2^j} - i^{-a} (-1)^{{K^{\prime j}}+{L^{\prime i}}} C_{K\veebar2^j\,L\veebar2^i}).
\end{align}
Note that the remaining two-body terms $L_i=K_j=1$ and $L_j=K_i=1$ transform trivially.

For three-body terms there are four cases.
\begin{align}
    L_j=0: C_{KL}&\rightarrow C_{KL}\cos(\theta) {+} i^{1-a} \sin(\theta) ((-1)^{{K^{\prime i}}+{K^{\prime j}}} C_{K\veebar2^i\veebar2^j\,L} - (-1)^{{K^{\prime i}} + {L^{\prime j}}} C_{K\veebar2^i\,L\veebar2^j})\\
    L_i=0: C_{KL}&\rightarrow C_{KL}\cos(\theta) {+} i^{1-a} \sin(\theta) ((-1)^{{K^{\prime i}}+{K^{\prime j}}} C_{K\veebar2^i\veebar2^j\,L} + (-1)^{{K^{\prime j}} + {L^{\prime i}}} C_{K\veebar2^j\,L\veebar2^i})
\end{align}
and their hermitian conjugates for $K_i=0$ and $K_j=0$.

Finally there is one four-body term. 
\begin{align}
    C_{KL}&\rightarrow C_{KL} + i\sin(\theta)\cos(\theta) ( i^{a} (-1)^{L_i^j}C_{K\,L\veebar2^i\veebar2^j} - i^{-a} (-1)^{K_i^j}C_{K\veebar2^i\veebar2^j\,L} )\\
    &+\sin(\theta)^2((-1)^{K_i^j+L_i^j}C_{K\veebar2^i\veebar2^j\,L\veebar2^i\veebar2^j}-(-1)^{{K^{\prime i}} + {L^{\prime i}}} C_{K\veebar2^i\,L\veebar2^i}-(-1)^{{K^{\prime j}} + {L^{\prime j}}} C_{K\veebar2^j\,L\veebar2^j}).
\end{align}

\subsection{General Quartic Terms}
For quartic generators that can describe a large class of two-body interactions with unique $i$, $j$, $k$, and $l$, we are interested in calculating the transformation 
\begin{equation}
    C_{KL}\rightarrow e^{-i\theta i^a(c_i^\dagger c_j^\dagger c_k c_l + (-1)^a c_l^\dagger c_k^\dagger c_j c_i)} C_{KL} e^{i\theta i^a(c_i^\dagger c_j^\dagger c_k c_l + (-1)^a c_l^\dagger c_k^\dagger c_j c_i)}.
\end{equation}
{Cases with three distinct indices, such as $V^a_{i,j,j,l}=n_jT^a_{i,l}$, can be treated exactly by combining quadratic orbital rotations with density-density transformations.}
We start by evaluating the commutators 
\begin{align}
    i^a[c^\dagger_ic^\dagger_jc_kc_l+(-1)^ac^\dagger_lc^\dagger_kc_jc_i,c_i^\dagger] &= i^a(-1)^a (c_l^\dagger c_k^\dagger c_j c_i c_i^\dagger - c_i^\dagger c_l^\dagger c_k^\dagger c_j c_i )\\
    &= i^a(-1)^a (c_l^\dagger c_k^\dagger c_j - c_l^\dagger c_k^\dagger c_j c_i^\dagger c_i  - c_i^\dagger c_l^\dagger c_k^\dagger c_j c_i )\\
    &=i^a(-1)^a c_l^\dagger c_k^\dagger c_j .
\end{align}
It follows for the next-order nested commutator that
\begin{align}
    i^a&[c^\dagger_ic^\dagger_jc_kc_l+(-1)^ac^\dagger_lc^\dagger_kc_jc_i, i^a(-1)^a c_l^\dagger c_k^\dagger c_j ] = c^\dagger_ic^\dagger_jc_kc_l c_l^\dagger c_k^\dagger c_j - c_l^\dagger c_k^\dagger c_j c^\dagger_ic^\dagger_jc_kc_l \\
    &=c^\dagger_ic^\dagger_jc_k  c_k^\dagger c_j - c^\dagger_ic^\dagger_jc_k c_l^\dagger c_lc_k^\dagger c_j + c_l^\dagger c_k^\dagger c^\dagger_i c_j c^\dagger_jc_kc_l\\
    &=c^\dagger_ic^\dagger_j c_j-c^\dagger_ic^\dagger_jc_jc_k^\dagger c_k   - c^\dagger_ic^\dagger_j c_j c_l^\dagger c_l  + c^\dagger_ic^\dagger_j c_j c_l^\dagger c_l c_k^\dagger c_k   + c_l^\dagger c_k^\dagger c^\dagger_i c_j c^\dagger_jc_kc_l\\
    &=c^\dagger_i n_j -c^\dagger_i n_j n_k   - c^\dagger_i n_j n_l  + c^\dagger_ic^\dagger_j c_j c_l^\dagger c_l c_k^\dagger c_k   + c_l^\dagger c_k^\dagger c^\dagger_ic_kc_l-c_l^\dagger c_k^\dagger c^\dagger_i c^\dagger_jc_j c_kc_l\\
    &=c^\dagger_i n_j -c^\dagger_i n_j n_k   - c^\dagger_i n_j n_l   + c_i^\dagger n_k n_l = c_i^\dagger (n_j - n_k)(n_j-n_l).
\end{align}
We then use the relation $[A,BC]=B[A,C] + [A,B]C$. 
We already know the commutator with $c_i^\dagger$, such that we get 
\begin{align}
    i^a[c^\dagger_ic^\dagger_jc_kc_l+(-1)^ac^\dagger_lc^\dagger_kc_jc_i, c_i^\dagger](n_j-n_k)(n_j-n_l) &= i^a(-1)^a c_l^\dagger c_k^\dagger c_j (n_j-n_k)(n_j-n_l)\\
    &=i^a(-1)^a c_l^\dagger c_k^\dagger c_j n_j\\
    &=i^a(-1)^a c_l^\dagger c_k^\dagger c_j,
\end{align}
which is identical to the initial commutator.
{In the second term, the remaining commutator vanishes,} 
\begin{align}
    [c^\dagger_ic^\dagger_jc_kc_l+(-1)^ac^\dagger_lc^\dagger_kc_jc_i, (n_j-n_k)(n_j-n_l)] &= [c^\dagger_ic^\dagger_jc_kc_l+(-1)^ac^\dagger_lc^\dagger_kc_jc_i, n_j+n_kn_l] \\
    &= [
        (-1)^a c_l^\dagger c_k^\dagger c_jc_in_j - n_j c_i^\dagger c_j^\dagger c_k c_l \\
        &+ c_i^\dagger c_j^\dagger c_k c_l n_kn_l - (-1)^a n_kn_lc_l^\dagger c_k^\dagger c_j c_i
    ]\\
    &= [
         -  c_i^\dagger c_j^\dagger c_k c_l + c_i^\dagger c_j^\dagger c_k c_l 
    ]=0.
\end{align}
With this we find the following relations 
\begin{align}
    [i^a{(}c^\dagger_ic^\dagger_jc_kc_l+(-1)^ac^\dagger_lc^\dagger_kc_jc_i{)} , c_i^\dagger ]_0 &= c_i^\dagger \\
    [i^a{(}c^\dagger_ic^\dagger_jc_kc_l+(-1)^ac^\dagger_lc^\dagger_kc_jc_i{)} , c_i^\dagger ]_{{2m}+1} &= (i^a (-1)^{a}) c_l^\dagger c_k^\dagger c_j \\
    [i^a{(}c^\dagger_ic^\dagger_jc_kc_l+(-1)^ac^\dagger_lc^\dagger_kc_jc_i{)} , c_i^\dagger ]_{{2m}>0} &= c_i^\dagger(n_j-n_k)(n_j-n_l),
\end{align}
where we use the definition of the order-{$m$} nested operator 
\begin{align}
    [A,B{]_m} &= [A,[A,B]_{{m-1}}]\\
    [A,B]_0 &= B.
\end{align}
Finally, we invoke the Baker-Campbell-Hausdorff relation and solve the transformation as
\begin{align}
    & e^{-i\theta i^a(c_i^\dagger c_j^\dagger c_k c_l + (-1)^a c_l^\dagger c_k^\dagger c_j c_i)} c_i^\dagger e^{i\theta i^a(c_i^\dagger c_j^\dagger c_k c_l + (-1)^a c_l^\dagger c_k^\dagger c_j c_i)}\\
    &= \sum_{{m}=0}^\infty \frac{1}{{m}!} ({-}i\theta)^{{m}} [{i^a(}c^\dagger_ic^\dagger_jc_kc_l+(-1)^ac^\dagger_lc^\dagger_kc_jc_i{)}, c_i^\dagger ]_{{m}}\\
    &= c_i^\dagger + \sum_{{m}=0}^\infty \frac{1}{(2{m}+1)!} ({-}i\theta)^{2{m}+1} i^a (-1)^a c_l^\dagger c_k^\dagger c_j + \sum_{{m}=1}^\infty \frac{1}{(2{m})!} (i\theta)^{2{m}} c_i^\dagger (n_j-n_k)(n_j-n_l)\\
    &= c_i^\dagger - i^{{1-a}}  \sin(\theta) c_l^\dagger c_k^\dagger c_j + (\cos(\theta)-1) c_i^\dagger (n_j-n_k)(n_j-n_l). \label{quartictransformation}
\end{align}
Analogous expressions exist for transforming the other choices of single operators.
We consider the possibilities of products of creation operators at $i$ and $j$, as well as $k$ and $l$. It is
\begin{align}
    c_i^\dagger c_j^\dagger \rightarrow &(c_i^\dagger - i^{{1-a}}  \sin(\theta) c_l^\dagger c_k^\dagger c_j + (\cos(\theta)-1) c_i^\dagger (n_j-n_k)(n_j-n_l))\nonumber\\
    &{\quad {}\times}(c_j^\dagger + i^{{1-a}}  \sin(\theta) c_l^\dagger c_k^\dagger c_i + (\cos(\theta)-1) c_j^\dagger (n_i-n_k)(n_i-n_l))\\
    &= c_i^\dagger c_j^\dagger {- i^{1-a}}  \sin(\theta) c_l^\dagger c_k^\dagger ({1-n_i-n_j}) + (\cos(\theta)-1) c_i^\dagger  c_j^\dagger(1-n_k-n_l+2n_kn_l) 
\end{align}
and analogously
\begin{align} 
    c_l^\dagger c_k^\dagger \rightarrow c_l^\dagger c_k^\dagger {- i^{1+a}}  \sin(\theta)  c_i^\dagger c_j^\dagger ({1-n_l-n_k}) + (\cos(\theta)-1) c_l^\dagger  c_k^\dagger(1-n_j-n_i+2n_jn_i).
\end{align}

We are left with six significant operators $c^\dagger_i$, $c^\dagger_j$, $c^\dagger_i c^\dagger_j$, $c^\dagger_k$, $c^\dagger_l$, and $c^\dagger_l c^\dagger_k$.
All other products of creation operators transform trivially. The same is true for annihilation operators.
This gives potentially $6\times 6 = 36$ cases of products of two or more operators in total that may or may not transform non-trivially.
Of these, four transform trivially, those are $c^\dagger_i c_j$, $c^\dagger_j c_i$, $c^\dagger_l c_k$, and $c^\dagger_k c_l$.
We are therefore left with the following {$32$} cases.
$c^\dagger_i c_i$, $c^\dagger_j c_j$, $c^\dagger_l c_l$, and $c^\dagger_k c_k$ (4).
$c^\dagger_i c_ic^\dagger_j c_j$ and $c^\dagger_l c_lc^\dagger_k c_k$ (2).
$c^\dagger_i c_l$, $c^\dagger_i c_k$, $c^\dagger_j c_l$, $c^\dagger_j c_k$, and their adjoints (8).
$c^\dagger_ic_jc_i$, $c^\dagger_jc_jc_i$, $c^\dagger_lc_kc_l$, $c^\dagger_kc_kc_l$, and their adjoints (8).
$c^\dagger_ic_kc_l$, $c^\dagger_jc_kc_l$, $c^\dagger_lc_ic_j$, $c^\dagger_kc_ic_j$, and their adjoints (8).
$c^\dagger_ic^\dagger_jc_kc_l$, and its adjoint (2).
Then there are also combinations of operators, that in total transform non-trivially, but can be separated into a trivial and a non-trivial part, e.g. $c^\dagger_ic^\dagger_kc_k$, where $c^\dagger_ic^\dagger_k$ transforms trivially, but $c_k$ does not. We can infer the result just from the transformation of $c_k$.
With this we can deduce the total number of non-trivial transformations.

With two non-trivial two-body terms and four trivial three-body terms per side, we get $16$ non-trivial five-body terms.
There are also four non-trivial one-body terms and one non-trivial four-body term per side, but these all end up transforming trivially when put together.
With two non-trivial two-body terms and one trivial four-body term per side, we get four non-trivial six-body terms.
In total this gives $104$ non-trivial cases, that we separate into $44$ unique cases and $60$ separable cases due to trivially transforming operators being present.
There is another subtlety in these transformations.
We can assume in our generator $i^a c^\dagger_ic^\dagger_j c_k c_l + \mathrm{h.c.}$, that it is always $i > j$ and $l > k$.
We can further assume that $i>l$. {We absorb any overall sign from relabeling the generator into $\theta$.} This leaves three cases to be considered.
First, $j>l$. In this case the order is 'separated' as $i>j>l>k$.
Second, $l > j > k$. In this case the pairs of operators are 'interlaced' as $i>l>j>k$.
Third, $k>j$. In this case the second pair of operators is 'sandwiched', as $i>l>k>j$.
Depending, on which case we have, there will be additional minus signs.
The previous derivation of all the transformations assumes the separated ordering, such that we have to consider that occurrences such as $c^\dagger_j c^\dagger_l$ will collect a minus in both interlaced and sandwiched ordering,
while $c^\dagger_jc^\dagger_k$ will collect a minus sign only in the sandwiched ordering.
We introduce the symbols 
\begin{align}
    s_{jl} &= \begin{cases}
        1,& \mathrm{separated}\\
        -1,& \mathrm{interlaced}\\
        -1, & \mathrm{sandwiched}
    \end{cases}\\
    s_{jk} &= \begin{cases}
        1,& \mathrm{separated}\\
        1,& \mathrm{interlaced}\\
        -1, & \mathrm{sandwiched}
    \end{cases}.
\end{align}
Note that we refrain from writing $c^\dagger_i c_i$ as $n_i$, because it is important to keep the ordering of the operators consistent with the definition of $C_{KL}$, as well as $s_{jl}$ and $s_{jk}$. We present all 104 transformations in the following.

\subsubsection{One-body terms (8)}
There are $8$ one-body operators,
\begin{eqnarray*}
    c^\dagger_i &\rightarrow& c^\dagger_i - i^{1-a} \sin(\theta) c^\dagger_l c^\dagger_k c_j + (\cos(\theta)-1)(c^\dagger_ic^\dagger_jc_j-c^\dagger_ic^\dagger_jc^\dagger_lc_lc_j-c^\dagger_ic^\dagger_jc^\dagger_k c_kc_j +c^\dagger_ic^\dagger_lc^\dagger_kc_kc_l)\\
    c^\dagger_j &\rightarrow& c^\dagger_j + i^{1-a} \sin(\theta) c^\dagger_l c^\dagger_k c_i + (\cos(\theta)-1)(-c^\dagger_ic^\dagger_jc_i+s_{jl}c^\dagger_ic^\dagger_jc^\dagger_lc_lc_i+s_{jk}c^\dagger_ic^\dagger_jc^\dagger_k c_kc_i + s_{jl}s_{jk}c^\dagger_jc^\dagger_lc^\dagger_kc_kc_l)\\
    c^\dagger_k &\rightarrow& c^\dagger_k + i^{1+a} \sin(\theta) c^\dagger_i c^\dagger_j c_l + (\cos(\theta)-1)(-c^\dagger_lc^\dagger_kc_l-c^\dagger_ic^\dagger_lc^\dagger_kc_lc_i-s_{jk}c^\dagger_jc^\dagger_lc^\dagger_kc_lc_j+s_{jk}c^\dagger_ic^\dagger_j c^\dagger_k c_jc_i)\\
    c^\dagger_l &\rightarrow& c^\dagger_l - i^{1+a} \sin(\theta) c^\dagger_i c^\dagger_j c_k + (\cos(\theta)-1)(c^\dagger_lc^\dagger_kc_k+c^\dagger_ic^\dagger_lc^\dagger_kc_kc_i+s_{jl}c^\dagger_jc^\dagger_lc^\dagger_kc_kc_j+s_{jl}c^\dagger_ic^\dagger_jc^\dagger_lc_jc_i)
\end{eqnarray*}
and their hermitian conjugates.
\subsubsection{Two-body terms (16)}
There are $16$ non-trivial two-body terms,
\begin{eqnarray*}
    c^\dagger_ic_i &\rightarrow& c^\dagger_ic_i + \sin(\theta)^2 (c^\dagger_ic^\dagger_jc^\dagger_kc_kc_jc_i+c^\dagger_ic^\dagger_jc^\dagger_lc_lc_jc_i\\*
    &&{\quad {}}-c^\dagger_ic^\dagger_jc_jc_i-c^\dagger_jc^\dagger_lc^\dagger_kc_kc_lc_j-c^\dagger_ic^\dagger_lc^\dagger_kc_kc_lc_i+c^\dagger_lc^\dagger_kc_kc_l)\\*
    &&+ i^{1+a} \sin(\theta)\cos(\theta) (c^\dagger_ic^\dagger_jc_kc_l-(-1)^a c^\dagger_lc^\dagger_kc_jc_i)\\
    c^\dagger_jc_j &\rightarrow& c^\dagger_jc_j + \sin(\theta)^2 (c^\dagger_ic^\dagger_jc^\dagger_kc_kc_jc_i+c^\dagger_ic^\dagger_jc^\dagger_lc_lc_jc_i\\*
    &&{\quad {}}-c^\dagger_ic^\dagger_jc_jc_i-c^\dagger_jc^\dagger_lc^\dagger_kc_kc_lc_j-c^\dagger_ic^\dagger_lc^\dagger_kc_kc_lc_i+c^\dagger_lc^\dagger_kc_kc_l)\\*
    &&+ i^{1+a} \sin(\theta)\cos(\theta) (c^\dagger_ic^\dagger_jc_kc_l-(-1)^a c^\dagger_lc^\dagger_kc_jc_i)\\
    c^\dagger_kc_k &\rightarrow& c^\dagger_kc_k - \sin(\theta)^2 (c^\dagger_ic^\dagger_jc^\dagger_kc_kc_jc_i+c^\dagger_ic^\dagger_jc^\dagger_lc_lc_jc_i\\*
    &&{\quad {}}-c^\dagger_ic^\dagger_jc_jc_i-c^\dagger_jc^\dagger_lc^\dagger_kc_kc_lc_j-c^\dagger_ic^\dagger_lc^\dagger_kc_kc_lc_i+c^\dagger_lc^\dagger_kc_kc_l)\\*
    &&- i^{1+a} \sin(\theta)\cos(\theta) (c^\dagger_ic^\dagger_jc_kc_l-(-1)^a c^\dagger_lc^\dagger_kc_jc_i)\\
    c^\dagger_lc_l &\rightarrow& c^\dagger_lc_l - \sin(\theta)^2 (c^\dagger_ic^\dagger_jc^\dagger_kc_kc_jc_i+c^\dagger_ic^\dagger_jc^\dagger_lc_lc_jc_i\\*
    &&{\quad {}}-c^\dagger_ic^\dagger_jc_jc_i-c^\dagger_jc^\dagger_lc^\dagger_kc_kc_lc_j-c^\dagger_ic^\dagger_lc^\dagger_kc_kc_lc_i+c^\dagger_lc^\dagger_kc_kc_l)\\*
    &&- i^{1+a} \sin(\theta)\cos(\theta) (c^\dagger_ic^\dagger_jc_kc_l-(-1)^a c^\dagger_lc^\dagger_kc_jc_i)
\end{eqnarray*}
and 
\begin{eqnarray*}
    c^\dagger_ic^\dagger_j &\rightarrow& c^\dagger_ic^\dagger_j - i^{1-a} \sin(\theta) (c^\dagger_l c^\dagger_k-c^\dagger_ic^\dagger_l c^\dagger_kc_i-s_{jl}s_{jk}c^\dagger_jc^\dagger_l c^\dagger_kc_j)\\*
    &&{\quad {}}+ (\cos(\theta)-1) (c^\dagger_ic^\dagger_j-s_{jk}c^\dagger_ic^\dagger_jc^\dagger_kc_k-s_{jl}c^\dagger_ic^\dagger_jc^\dagger_lc_l+2s_{jl}s_{jk}c^\dagger_ic^\dagger_jc^\dagger_lc^\dagger_kc_kc_l)\\
    c^\dagger_lc^\dagger_k &\rightarrow& c^\dagger_lc^\dagger_k - i^{1+a} \sin(\theta) (c^\dagger_i c^\dagger_j-s_{jl}c^\dagger_ic^\dagger_j c^\dagger_lc_l-s_{jk}c^\dagger_ic^\dagger_j c^\dagger_kc_k)\\*
    &&{\quad {}}+ (\cos(\theta)-1) (c^\dagger_lc^\dagger_k-c^\dagger_ic^\dagger_lc^\dagger_kc_i-s_{jl}s_{jk}c^\dagger_jc^\dagger_lc^\dagger_kc_j+2s_{jl}s_{jk}c^\dagger_ic^\dagger_jc^\dagger_lc^\dagger_kc_jc_i)\\
    c^\dagger_ic_l &\rightarrow& c^\dagger_ic_l + (\cos(\theta)-1) (-s_{jl}c^\dagger_ic^\dagger_j c_lc_j+c^\dagger_ic^\dagger_kc_kc_l +s_{jl}2c^\dagger_ic^\dagger_jc^\dagger_kc_kc_lc_j)+i^{1-a}\sin(\theta) (c^\dagger_ic^\dagger_k c_j c_i+s_{jl}c^\dagger_lc^\dagger_k c_l c_j  )\\
    c^\dagger_ic_k &\rightarrow& c^\dagger_ic_k + (\cos(\theta)-1) (-s_{jk}c^\dagger_ic^\dagger_j c_kc_j-c^\dagger_ic^\dagger_lc_kc_l -s_{jk}2c^\dagger_ic^\dagger_jc^\dagger_lc_kc_lc_j)-i^{1-a}\sin(\theta) (c^\dagger_ic^\dagger_l c_j c_i-s_{jk}c^\dagger_lc^\dagger_k c_k c_j  )\\
    c^\dagger_jc_l &\rightarrow& c^\dagger_jc_l + (\cos(\theta)-1) (c^\dagger_ic^\dagger_j c_lc_i+s_{jk}c^\dagger_jc^\dagger_kc_kc_l -s_{jk}2c^\dagger_ic^\dagger_jc^\dagger_kc_kc_lc_i)-i^{1-a}\sin(\theta) (-s_{jk}c^\dagger_jc^\dagger_k c_j c_i+c^\dagger_lc^\dagger_k c_l c_i  )\\
    c^\dagger_jc_k &\rightarrow& c^\dagger_jc_k + (\cos(\theta)-1) (c^\dagger_ic^\dagger_j c_kc_i-s_{jl}c^\dagger_jc^\dagger_lc_kc_l +s_{jl}2c^\dagger_ic^\dagger_jc^\dagger_lc_kc_lc_i)+i^{1-a}\sin(\theta) (-s_{jl}c^\dagger_jc^\dagger_l c_j c_i-c^\dagger_lc^\dagger_k c_k c_i  )
\end{eqnarray*}
and their hermitian conjugates.
\subsubsection{Three-body terms (32)}
There are $16$ non-trivial three-operator terms,
\begin{eqnarray*}
    c^\dagger_i c_j c_i &\rightarrow& c^\dagger_i c_j c_i + i^{1+a} \sin(\theta) (c^\dagger_i c_k c_l-s_{jk}s_{jl}c^\dagger_i c^\dagger_j c_k c_l c_j)  \\* &&+(\cos(\theta)-1) (c^\dagger_i c_j  c_i-s_{jl}c^\dagger_i c^\dagger_l c_l c_j  c_i  - s_{jk}c^\dagger_i c^\dagger_k c_k  c_j  c_i  + s_{jl}s_{jk}c^\dagger_i c^\dagger_l c^\dagger_k c_k c_l  c_j  c_i)\\
    c^\dagger_j c_j c_i &\rightarrow& c^\dagger_j c_j c_i + i^{1+a} \sin(\theta) (c^\dagger_j c_k c_l+c^\dagger_i c^\dagger_j c_k c_l c_i)\\*
    &&{\quad {}+} (\cos(\theta)-1)(c^\dagger_j c_j  c_i -c^\dagger_j c^\dagger_l c_l c_j c_i  -  c^\dagger_j  c^\dagger_k c_k c_j c_i +  c^\dagger_j  c^\dagger_l c^\dagger_k c_kc_l c_j c_i)\\
    c^\dagger_l c_k c_l &\rightarrow& c^\dagger_l c_k c_l + i^{1-a} \sin(\theta) (c^\dagger_l  c_j c_i- s_{jk} c^\dagger_l c^\dagger_k c_k c_j c_i )\\*
    &&{\quad {}}+ (\cos(\theta)-1) (c^\dagger_l c_k  c_l + c^\dagger_i  c^\dagger_l c_k c_l c_i + s_{jk}c^\dagger_j c^\dagger_l c_k  c_l c_j + s_{jk}c^\dagger_i c^\dagger_j c^\dagger_l c_k  c_l c_j c_i )\\
    c^\dagger_k c_k c_l &\rightarrow& c^\dagger_k c_k c_l + i^{1-a} \sin(\theta) (c^\dagger_k c_j c_i+s_{jl}c^\dagger_l c^\dagger_k c_l c_j c_i )\\*
    &&{\quad {}}+ (\cos(\theta)-1)(c^\dagger_k c_k c_l  + c^\dagger_i c^\dagger_k c_k c_l  c_i + s_{jl}c^\dagger_j c^\dagger_kc_k  c_l  c_j + s_{jl}c^\dagger_i c^\dagger_j  c^\dagger_k c_k c_l c_j c_i)\\
    c^\dagger_l c_j c_i &\rightarrow& \cos(\theta) c^\dagger_l {c_j c_i} - i^{1+a} \sin(\theta) (s_{jk}c^\dagger_i c^\dagger_j c_k c_j c_i  - c^\dagger_l c_k c_l - c^\dagger_i c^\dagger_lc_k c_lc_i-s_{jk}c^\dagger_jc^\dagger_lc_k  c_lc_j)\\
    c^\dagger_k c_j c_i &\rightarrow& \cos(\theta) c^\dagger_k {c_j c_i} + i^{1+a} \sin(\theta) (s_{jl}c^\dagger_i c^\dagger_j c_l c_j c_i  + c^\dagger_k  c_k c_l + c^\dagger_i c^\dagger_k c_k c_l c_i +s_{jl}c^\dagger_jc^\dagger_k c_k c_l c_j)\\
    c^\dagger_i c_k c_l &\rightarrow& \cos(\theta) c^\dagger_i c_k c_l - i^{1-a} \sin(\theta) (s_{jl}s_{jk}c^\dagger_l c^\dagger_k c_k c_l c_j  - c^\dagger_i c_j c_i + s_{jl}c^\dagger_i c^\dagger_l c_l c_j c_i + s_{jk}c^\dagger_i c^\dagger_k c_k c_j  c_i)\\
    c^\dagger_j c_k c_l &\rightarrow& \cos(\theta) c^\dagger_j c_k c_l + i^{1-a} \sin(\theta) (c^\dagger_l c^\dagger_k c_k c_l c_i  + c^\dagger_j c_j c_i  - c^\dagger_j c^\dagger_l c_l c_j c_i - c^\dagger_j c^\dagger_k c_k c_j  c_i)
\end{eqnarray*}
and their hermitian conjugates.
There are also $16$ separable cases 
\begin{eqnarray*}
    c^\dagger_i c_k c_i &\rightarrow& c^\dagger_ic_kc_i + i^{1-a} \sin(\theta) s_{jk} c^\dagger_l c^\dagger_k c_k c_j c_i - (\cos(\theta)-1) (s_{jk}c^\dagger_i c^\dagger_j c_k c_j c_i + s_{jk} c^\dagger_i c^\dagger_j c^\dagger_l c_k c_l c_j c_i  )\\
    c^\dagger_k c_k c_i &\rightarrow& c^\dagger_kc_kc_i - i^{1+a} \sin(\theta) c^\dagger_i c^\dagger_j c_k c_l c_i + (\cos(\theta)-1) ( c^\dagger_l c^\dagger_k c_k  c_l c_i - c^\dagger_j c^\dagger_l c^\dagger_k c_k  c_l  c_j c_i )\\
    c^\dagger_i c_l c_i &\rightarrow& c^\dagger_ic_lc_i + i^{1-a} \sin(\theta) {s_{jl}} c^\dagger_l c^\dagger_k c_l c_j c_i - (\cos(\theta)-1)( s_{jl}c^\dagger_ic^\dagger_j c_l c_jc_i - s_{jl} c^\dagger_ic^\dagger_jc^\dagger_k c_kc_l c_jc_i )\\
    c^\dagger_l c_l c_i &\rightarrow& c^\dagger_lc_lc_i - i^{1+a} \sin(\theta) c^\dagger_i c^\dagger_j c_k c_l c_i + (\cos(\theta)-1)( c^\dagger_lc^\dagger_k c_k c_lc_i-c^\dagger_jc^\dagger_l c^\dagger_kc_kc_lc_jc_i )
\end{eqnarray*}
\begin{eqnarray*}
    c^\dagger_j c_k c_j &\rightarrow& c^\dagger_jc_kc_j + i^{1-a} \sin(\theta) c^\dagger_l c^\dagger_k c_k c_j c_i - (\cos(\theta)-1)( c^\dagger_i c^\dagger_j c_k  c_j  c_i + c^\dagger_i c^\dagger_j c^\dagger_l c_k  c_l c_j  c_i  )\\
    c^\dagger_k c_k c_j &\rightarrow& c^\dagger_kc_kc_j - i^{1+a} \sin(\theta) s_{jl}c^\dagger_i c^\dagger_j c_k c_l c_j + (\cos(\theta)-1) s_{jl} (c^\dagger_l c^\dagger_k c_k c_l c_j + c^\dagger_i c^\dagger_l c^\dagger_k   c_k  c_l c_j c_i) \\
    c^\dagger_j c_l c_j &\rightarrow& c^\dagger_jc_lc_j + i^{1-a} \sin(\theta) c^\dagger_l c^\dagger_k c_l c_j c_i    - (\cos(\theta)-1)(c^\dagger_i  c^\dagger_j c_l  c_j c_i - c^\dagger_i c^\dagger_j c^\dagger_k  c_k c_l c_j c_i)  \\
    c^\dagger_l c_l c_j &\rightarrow& c^\dagger_lc_lc_j - i^{1+a} \sin(\theta) s_{jk} c^\dagger_i c^\dagger_j c_k c_l c_j + (\cos(\theta)-1)s_{jk}( c^\dagger_l c^\dagger_k c_k c_l c_j  + c^\dagger_i c^\dagger_l c^\dagger_k    c_k c_l  c_j c_i )
\end{eqnarray*}
and their hermitian conjugates.

\subsubsection{Four-body terms (28)}
There are four non-trivial four-body cases,
\begin{eqnarray*}
    c^\dagger_ic^\dagger_jc_jc_i &\rightarrow& c^\dagger_ic^\dagger_jc_jc_i + (\cos(\theta)^2-1)(c^\dagger_ic^\dagger_jc_jc_i-c^\dagger_ic^\dagger_jc^\dagger_kc_kc_jc_i-c^\dagger_ic^\dagger_jc^\dagger_lc_lc_jc_i+c^\dagger_ic^\dagger_jc^\dagger_lc^\dagger_kc_kc_lc_jc_i)\\*
    && + \sin(\theta)^2 (c^\dagger_lc^\dagger_kc_kc_l-c^\dagger_ic^\dagger_lc^\dagger_kc_kc_lc_i-c^\dagger_jc^\dagger_lc^\dagger_kc_kc_lc_j+c^\dagger_ic^\dagger_jc^\dagger_lc^\dagger_kc_kc_lc_jc_i)\\*
    &&{\quad {}}+i^{1+a}\sin(\theta)\cos(\theta)(c^\dagger_ic^\dagger_jc_kc_l-(-1)^a c^\dagger_l c^\dagger_k c_j c_i)\\
    c^\dagger_lc^\dagger_kc_k c_l &\rightarrow& c^\dagger_lc^\dagger_kc_k c_l+(\cos(\theta)^2-1)(c^\dagger_lc^\dagger_kc_kc_l-c^\dagger_ic^\dagger_lc^\dagger_kc_kc_lc_i-c^\dagger_jc^\dagger_lc^\dagger_kc_kc_lc_j+c^\dagger_ic^\dagger_jc^\dagger_lc^\dagger_kc_kc_lc_jc_i) \\*
    && + \sin(\theta)^2  (c^\dagger_ic^\dagger_jc_jc_i-c^\dagger_ic^\dagger_jc^\dagger_kc_kc_jc_i-c^\dagger_ic^\dagger_jc^\dagger_lc_lc_jc_i+c^\dagger_ic^\dagger_jc^\dagger_lc^\dagger_kc_kc_lc_jc_i)\\*
    &&{\quad {}}-i^{1+a}\sin(\theta)\cos(\theta)(c^\dagger_ic^\dagger_jc_kc_l-(-1)^a c^\dagger_l c^\dagger_k c_j c_i)
\end{eqnarray*}
and 
\begin{eqnarray*}
    c^\dagger_ic^\dagger_jc_kc_l &\rightarrow& \cos(\theta)^2 c^\dagger_ic^\dagger_j c_k c_l + (-1)^a \sin(\theta)^2 c^\dagger_lc^\dagger_k c_j c_i \\*
    && - i^{1-a}\sin(\theta)\cos(\theta) (c^\dagger_lc^\dagger_kc_kc_l-c^\dagger_ic^\dagger_lc^\dagger_kc_kc_lc_i-c^\dagger_jc^\dagger_lc^\dagger_kc_kc_lc_j\\*
    &&{\quad {}}-c^\dagger_ic^\dagger_jc_jc_i+c^\dagger_ic^\dagger_jc^\dagger_kc_kc_jc_i+c^\dagger_ic^\dagger_jc^\dagger_lc_lc_jc_i)
\end{eqnarray*}
and its hermitian conjugate.
Then there are $16$ separable cases 
\begin{eqnarray*}
    c^\dagger_i c^\dagger_j c_k c_i &\rightarrow & c^\dagger_ic^\dagger_jc_k c_i - i^{1-a} \sin(\theta) (c^\dagger_l c^\dagger_k c_k c_i + s_{jl}c^\dagger_j c^\dagger_l c^\dagger_k c_k c_j c_i ) + (\cos(\theta)-1)  (c^\dagger_i c^\dagger_j c_k c_i + s_{jl}c^\dagger_i c^\dagger_j c^\dagger_l c_k c_l c_i)\\
    c^\dagger_l c^\dagger_k c_k c_i &\rightarrow & c^\dagger_lc^\dagger_kc_k c_i - i^{1+a} \sin(\theta) (c^\dagger_i c^\dagger_j c_k c_i + s_{jl}c^\dagger_i c^\dagger_j c^\dagger_l c_k c_l c_i) + (\cos(\theta)-1)  (c^\dagger_l c^\dagger_k c_k c_i + s_{jl}c^\dagger_j c^\dagger_l c^\dagger_k c_k c_j c_i )\\
    c^\dagger_i c^\dagger_j c_l c_i &\rightarrow & c^\dagger_ic^\dagger_jc_l c_i - i^{1-a} \sin(\theta) (c^\dagger_l c^\dagger_k c_l c_i + s_{jk}c^\dagger_j c^\dagger_l c^\dagger_k c_l c_j c_i ) + (\cos(\theta)-1) (c^\dagger_i c^\dagger_j c_l c_i - s_{jk}c^\dagger_i c^\dagger_j c^\dagger_k c_k c_l c_i )\\
    c^\dagger_l c^\dagger_k c_l c_i &\rightarrow & c^\dagger_lc^\dagger_kc_l c_i - i^{1+a} \sin(\theta) (c^\dagger_i c^\dagger_j c_l c_i - s_{jk}c^\dagger_i c^\dagger_j c^\dagger_k c_k c_l c_i) + (\cos(\theta)-1)  (c^\dagger_l c^\dagger_k c_l c_i + s_{jk}c^\dagger_j c^\dagger_l c^\dagger_k c_l c_j c_i)\\
    c^\dagger_i c^\dagger_j c_k c_j &\rightarrow & c^\dagger_ic^\dagger_jc_k c_j - i^{1-a} \sin(\theta) (c^\dagger_l c^\dagger_k c_k c_j - c^\dagger_i c^\dagger_l c^\dagger_k c_k c_j c_i) + (\cos(\theta)-1) (c^\dagger_i c^\dagger_j c_k c_j + c^\dagger_i c^\dagger_j c^\dagger_l c_k c_l c_j)\\
    c^\dagger_l c^\dagger_k c_k c_j &\rightarrow & c^\dagger_lc^\dagger_kc_k c_j - i^{1+a} \sin(\theta) (c^\dagger_i c^\dagger_j c_k c_j + c^\dagger_i c^\dagger_j c^\dagger_l c_k c_l c_j) + (\cos(\theta)-1) (c^\dagger_l c^\dagger_k c_k c_j - c^\dagger_i c^\dagger_l c^\dagger_k c_k c_j c_i)\\
    c^\dagger_i c^\dagger_j c_l c_j &\rightarrow & c^\dagger_ic^\dagger_jc_l c_j - i^{1-a} \sin(\theta) (c^\dagger_l c^\dagger_k c_l c_j - c^\dagger_i c^\dagger_l c^\dagger_k c_l c_j c_i) + (\cos(\theta)-1) (c^\dagger_i c^\dagger_j c_l c_j - c^\dagger_i c^\dagger_j c^\dagger_k c_k c_l c_j)\\
    c^\dagger_l c^\dagger_k c_l c_j &\rightarrow & c^\dagger_lc^\dagger_kc_l c_j - i^{1+a} \sin(\theta) (c^\dagger_i c^\dagger_j c_l c_j - c^\dagger_i c^\dagger_j c^\dagger_k c_k c_l c_j) + (\cos(\theta)-1) (c^\dagger_l c^\dagger_k c_l c_j - c^\dagger_i c^\dagger_l c^\dagger_k c_l c_j c_i) 
\end{eqnarray*}
and their hermitian conjugates.
There is another group of $8$ separable cases
\begin{eqnarray*}
    c^\dagger_k c_k c_j c_i &\rightarrow & c^\dagger_kc_k c_j c_i - i^{1+a} \sin(\theta) s_{jl}c^\dagger_i c^\dagger_j c_k c_l c_j c_i + (\cos(\theta)-1) s_{jl}c^\dagger_l c^\dagger_k c_k c_l c_j c_i \\
    c^\dagger_l c_l c_j c_i &\rightarrow & c^\dagger_lc_l c_j c_i - i^{1+a} \sin(\theta) s_{jk}c^\dagger_i c^\dagger_j c_k c_l c_j c_i + (\cos(\theta)-1) s_{jk}c^\dagger_l c^\dagger_k c_k c_l c_j c_i \\
    c^\dagger_i c_k c_l c_i &\rightarrow & c^\dagger_ic_k c_l c_i - i^{1-a} \sin(\theta) s_{jk}s_{jl}c^\dagger_l c^\dagger_k c_k c_l c_j c_i  + (\cos(\theta)-1) s_{jk}s_{jl}c^\dagger_i c^\dagger_j c_k c_l c_j c_i\\
    c^\dagger_j c_k c_l c_j &\rightarrow & c^\dagger_jc_k c_l c_j - i^{1-a} \sin(\theta)  c^\dagger_l c^\dagger_k c_k c_l c_j c_i  + (\cos(\theta)-1) c^\dagger_i c^\dagger_j  c_k c_l c_j  c_i
\end{eqnarray*}
and their hermitian conjugates.
\subsubsection{Five-body terms (16)}
There are $16$ five-body terms that are all separable. They are 
\begin{eqnarray*}
    c^\dagger_i c^\dagger_j c_k c_j c_i &\rightarrow & c^\dagger_ic^\dagger_jc_k c_j c_i - i^{1-a} \sin(\theta) c^\dagger_l c^\dagger_k c_k c_j c_i   + (\cos(\theta)-1) (c^\dagger_i c^\dagger_j c_k  c_j  c_i + c^\dagger_i c^\dagger_j  c^\dagger_l c_k  c_l  c_j  c_i)\\
    c^\dagger_l c^\dagger_k c_k c_j c_i &\rightarrow & c^\dagger_lc^\dagger_kc_k c_j c_i - i^{1+a} \sin(\theta) (c^\dagger_ic^\dagger_jc_kc_jc_i + c^\dagger_ic^\dagger_jc^\dagger_lc_kc_lc_jc_i) + (\cos(\theta)-1) c^\dagger_lc^\dagger_kc_kc_jc_i\\
    c^\dagger_i c^\dagger_j c_l c_j c_i &\rightarrow & c^\dagger_ic^\dagger_jc_l c_j c_i - i^{1-a} \sin(\theta) c^\dagger_l c^\dagger_k c_l c_j c_i  + (\cos(\theta)-1) (c^\dagger_ic^\dagger_jc_lc_jc_i-c^\dagger_ic^\dagger_jc^\dagger_kc_kc_lc_jc_i) \\
    c^\dagger_l c^\dagger_k c_l c_j c_i &\rightarrow & c^\dagger_lc^\dagger_kc_l c_j c_i - i^{1+a} \sin(\theta)  (c^\dagger_ic^\dagger_jc_lc_j c_i-c^\dagger_ic^\dagger_jc^\dagger_kc_kc_lc_j c_i)  + (\cos(\theta)-1) c^\dagger_l c^\dagger_k  c_l c_j c_i\\
    c^\dagger_i c^\dagger_j c_k c_l c_i &\rightarrow & c^\dagger_ic^\dagger_jc_k c_l c_i - i^{1-a} \sin(\theta)  (c^\dagger_lc^\dagger_kc_k c_lc_i - c^\dagger_jc^\dagger_lc^\dagger_kc_k c_lc_jc_i ) + (\cos(\theta)-1)c^\dagger_i  c^\dagger_j c_k c_l c_i\\
    c^\dagger_l c^\dagger_k c_k c_l c_i &\rightarrow & c^\dagger_lc^\dagger_kc_k c_l c_i - i^{1+a} \sin(\theta)  {c^\dagger_i c^\dagger_j} c_k c_lc_i + (\cos(\theta)-1)  (c^\dagger_lc^\dagger_kc_k c_l{c_i}-c^\dagger_jc^\dagger_lc^\dagger_kc_k c_lc_jc_i)  \\
    c^\dagger_i c^\dagger_j c_k c_l c_j &\rightarrow & c^\dagger_ic^\dagger_jc_k c_l c_j - i^{1-a} \sin(\theta) (c^\dagger_lc^\dagger_kc_k c_lc_j+c^\dagger_ic^\dagger_lc^\dagger_kc_k c_lc_jc_i)  + (\cos(\theta)-1) c^\dagger_i c^\dagger_j c_k c_l c_j\\
    c^\dagger_l c^\dagger_k c_k c_l c_j &\rightarrow & c^\dagger_lc^\dagger_kc_k c_l c_j - i^{1+a} \sin(\theta) c^\dagger_i c^\dagger_j c_k c_l c_j + (\cos(\theta)-1)   (c^\dagger_lc^\dagger_kc_k c_lc_j+c^\dagger_ic^\dagger_lc^\dagger_kc_k c_lc_jc_i)
\end{eqnarray*}
and their hermitian conjugates. 

\subsubsection{Six-body terms (4)}
There are $4$ six-body terms that are all separable. They are 
\begin{eqnarray*}
    c^\dagger_i c^\dagger_j c_k c_l c_j c_i &\rightarrow & \cos(\theta) c^\dagger_ic^\dagger_jc_k c_l c_j c_i - i^{1-a} \sin(\theta)  c^\dagger_l c^\dagger_k c_k c_l c_j c_i \\
    c^\dagger_l c^\dagger_k c_k c_l c_j c_i &\rightarrow & \cos(\theta) c^\dagger_lc^\dagger_kc_k c_l c_j c_i - i^{1+a} \sin(\theta)  c^\dagger_i c^\dagger_j c_k c_l c_j c_i 
\end{eqnarray*}
and their hermitian conjugates.

With this we have identified all transformations, taking into account the potential orderings of $i$, $j$, $k$, and $l$ via $s_{jl}$ and $s_{jk}$.
We do not rewrite all $104$ of the transformations here into the ORQA representation. 
Instead we give the straight-forward procedure to obtain the expressions for general Fermi strings.

Given $C_{KL}$, the values of $K_i$, $K_j$, $K_l$, $K_k$, $L_i$, $L_j$, $L_l$, and $L_k$ determine the details of the transformation that takes place, as outlined above. 
From a more general perspective, each transformation is of the form
\begin{equation}
    C_{KL}\rightarrow \sum_p \Theta_p (-1)^{P_p} C_{K\veebar A_p\,\, L\veebar B_p},
\end{equation}
where one Fermi string results in some superposition of new Fermi strings, which we indicate by the sum over $p$.
$P_p$ is the parity of the number of anti-commutations involved in obtaining a given term, and $A_p$ and $B_p$ are corresponding changes to the bit strings $K$ and $L$, respectively. $\Theta_p$ is the coefficient of the term, which is usually given as a product of monomials as seen in previous sections.
Every occurrence of a creation or annihilation operator in the definition of a transformation like this affects which changes {$A_p$ and $B_p$} occur, and how $P_p$ and {$\Theta_p$} look like.
In order to find $P_p$, we define $\tilde{K}$ and $\tilde{L}$ as $K$ and $L$ with the $i$th, $j$th, $k$th, and $l$th bits set to zero, respectively, which we will use to properly count the anti-commutation steps in a generalized manner.
The expression $P_p$ can usually be simplified, but a general construction is very useful.
Each occurrence of an operator in the transformed Fermi string provides one term in $P_p$ that counts the anti-commutations up to that term.
Consider the example of the transformation 
\begin{equation}
    c^\dagger_j \rightarrow c^\dagger_i c_k.
\end{equation}
This becomes 
\begin{equation}
    C_{KL} \rightarrow (-1)^{{\tilde{K}^{\prime j}} + {\tilde{K}^{\prime i}} + {\tilde{L}^{\prime k}}}C_{K\veebar2^j\veebar2^i\,\,L\veebar2^k}.
\end{equation}
Here there is only one term, such that $p=0$. 
It is $P_0={\tilde{K}^{\prime j}} + {\tilde{K}^{\prime i}} + {\tilde{L}^{\prime k}}$ and $\Theta_0=1$. 
To understand this example, we look at $A_0$, $B_0$, and $P_0$.
$A_0=2^j\veebar2^i$, because we remove $c^\dagger_j$ from, and insert $c^\dagger_i$ into, $C_{KL}$.
$B_0=2^k$, because we insert $c_k$ into $C_{KL}$.
$P_0$ comes about as follows. 
We consider every creation operator in $C_{KL}$ at a site $r<j$, i.e. to the right hand side of $c^\dagger_j$, to be anti-commuted and 'moved' towards the very left of the expression. 
For annihilation operators we anti-commute them all the way to the right hand side instead.
In general, we move every operator that does not act on $i$, $j$, $k$, or $l$, to the very ends of the string of operators in order to apply the transformation only to the subspace of $i$, $j$, $k$, and $l$. 
In this example, this gives the term ${\tilde{K}^{\prime j}}$ in $P_0$, because any operator in $C_{KL}$ at position $r<j$ needs to be anti-commuted past $c^\dagger_j$, which is exactly ${\tilde{K}^{\prime j}}$-many instances of collecting a $-1$ from the anti-commutation relation.
After the transformation, we reintroduce all the operators to their correct position. From this second step we get ${\tilde{K}^{\prime i}}$ and ${\tilde{L}^{\prime k}}$, because every creation operator at a site $r<i$ needs to be moved to its proper position again, and therefore anti-commutes with $c^\dagger_i$. In the same manner, every annihilation operator at site $r<k$ needs to anti-commute with $c_k$.
This procedure is the reason we define $\tilde K$ and $\tilde L$ in the first place, because by construction they do not count the operators in the active space of the transformation, which are also the ones that are not affected by this reordering procedure.
We apply this procedure to every expression in the 104 equations above in order to implement the transformation generated by general quartic generators.
This concludes the evaluation of
\begin{equation}
    C_{KL}\rightarrow e^{-i\theta i^a(c_i^\dagger c_j^\dagger c_k c_l + (-1)^a c_l^\dagger c_k^\dagger c_j c_i)} C_{KL} e^{i\theta i^a(c_i^\dagger c_j^\dagger c_k c_l + (-1)^a c_l^\dagger c_k^\dagger c_j c_i)}
\end{equation}  
for any $C_{KL}$.

\newpage

\section{Derivation of imaginary-time transformations}\label{app:imagtime}

We are now concerned with a very similar problem as discussed above, albeit for imaginary-time rather than real-time.
This means we are now interested in the general transformation 
\begin{equation}
    C_{KL}\rightarrow e^{-\beta C^a_{IJ}}C_{KL}e^{-\beta C^a_{IJ}}.
\end{equation}
As per the same logic as previously, we can use this type of expression in order to calculate Trotterized time evolution in imaginary-time in order to compute thermal properties of fermionic systems.
We again consider cases of specific classes of generators, rather than treating the fully general expression. 
Overall this section mirrors the previous one.

In order to properly capture thermal physics within imaginary-time evolution, we need to take care of the partition function that {normalizes} the thermal state. This requires an additional simulation that can be performed by the same procedure. 
We also note that it is more common to write this transformation with $\frac{\beta}{2}$, since then for $C_{KL}=\mathrm{id}$ the expression corresponds to the proper thermal state. 
We omit this factor of $2$ in the derivation that we present in this section to keep the notation cleaner.

\subsection{Density-density interaction terms}
We perform the calculation analogous to the real-time case with $C^a_{IJ}=n_pn_r$ {and $p\ne r$.
For $p=r$, the generator is $n_r$ and we obtain}
\begin{align}
    {e^{-\beta n_r}C_{KL}e^{-\beta n_r}}
    &{=e^{-\beta(K_r+L_r)}C_{KL}
    +(e^{-2\beta}-1)(1-K_r)(1-L_r)S^r_{KL}C_{K\veebar2^r\,L\veebar2^r}}.
\end{align}
{For distinct sites,} it is 
\begin{equation}
    e^{-\beta n_pn_r}C_{KL}e^{-\beta n_pn_r} = C_{KL} + (e^{-\beta}-1)\{C_{KL},n_pn_r\}+(e^{-\beta}-1)^2 n_pn_rC_{KL}n_pn_r.
\end{equation}
We can quickly calculate the anti-commutator using our previous results 
\begin{align}
    \{C_{KL}, n_pn_r\} &= C_{KL} n_p n_r + n_p n_r C_{KL}\\
    &= (L_pL_r+K_pK_r)C_{KL} + 2 S^{r,p}_{K \veebar 2^r \veebar 2^p\,\,L \veebar 2^r \veebar 2^p} C_{K \veebar 2^r \veebar 2^p\,\,L \veebar 2^r \veebar 2^p}(1-K_r)(1-K_p)(1-L_r)(1-L_p)\\
    &+ S^r_{KL} C_{K \veebar 2^r\,\,L \veebar 2^r} (L_p+K_p)(1-K_r)(1-L_r)+ S^p_{KL} C_{K \veebar 2^p\,\,L \veebar 2^p} (L_r+K_r)(1-K_p)(1-L_p).
\end{align}

Similarly to the real-time transformation, we can identify a set of conditions. 
\begin{align}
    d_0 &= L_pL_r+K_pK_r \\
    d_r &= (L_p+K_p)(1-K_r)(1-L_r) \\
    d_p &= (L_r+K_r)(1-K_p)(1-L_p) \\
    d_{rp} &=2(1-K_r)(1-K_p)(1-L_r)(1-L_p) 
\end{align}
Note that a fourth condition $d_{rp}$ emerges, because in the anti-commutator case, the term proportional to $C_{K \veebar 2^r \veebar 2^p\,\,L \veebar 2^r \veebar 2^p}$ does not vanish.
We include the factor two in the definition of $d_{rp}$ for later convenience.
We again find these conditions to be mutually exclusive, in the sense that only one is non-zero at a time. 
To see this we note the following.
If $d_0\not = 0$, then $L_p=L_r=1$ or $K_p=K_r=1$ (or both), either way all three other cases vanish. 
If $d_r\not = 0$, it has to be $K_r=0$ and $L_r=0$, but $L_p=1$ or $K_p=1$, which means all other three cases vanish.
The same holds for $d_p\not = 0$.
If $d_{rp}\not = 0$, all other cases vanish because $L_r=L_p=K_r=K_p=0$.

Note that the term $n_pn_rC_{KL}n_pn_r$ vanishes unless {$K_p=L_p$ and $K_r=L_r$}. 
If they all have value $1$ it is $d_0=2$, and $\{C_{KL}, n_pn_r\}=2 C_{KL}$, but also $n_pn_rC_{KL}n_pn_r=C_{KL}$.
The transformation becomes 
\begin{equation}
    e^{-\beta n_pn_r}C_{KL}e^{-\beta n_pn_r} = C_{KL} (1 + {2}(e^{-\beta}-1)+(e^{-\beta}-1)^2) = e^{-2\beta}C_{KL}.
\end{equation}

In the opposite case that $K_p=K_r=L_p=L_r=0$ it is $d_{rp}=2$, and $n_pn_rC_{KL}n_pn_r = S^{r,p}_{K \veebar 2^r \veebar 2^p\,\,L \veebar 2^r \veebar 2^p}C_{K \veebar 2^r \veebar 2^p\,\,L \veebar 2^r \veebar 2^p}$.
Further, in that case it is $\{C_{KL}, n_pn_r\}=2 S^{r,p}_{K \veebar 2^r \veebar 2^p\,\,L \veebar 2^r \veebar 2^p} C_{K \veebar 2^r \veebar 2^p\,\,L \veebar 2^r \veebar 2^p}$ and the full transformation becomes 
\begin{align}
    e^{-\beta n_pn_r}C_{KL}e^{-\beta n_pn_r} &= C_{KL} + (2e^{-\beta}-2 + (e^{-\beta}-1)^2)S^{r,p}_{K \veebar 2^r \veebar 2^p\,\,L \veebar 2^r \veebar 2^p} C_{K \veebar 2^r \veebar 2^p\,\,L \veebar 2^r \veebar 2^p}\\
    &=C_{KL} + (e^{-2\beta}-1)S^{r,p}_{K \veebar 2^r \veebar 2^p\,\,L \veebar 2^r \veebar 2^p} C_{K \veebar 2^r \veebar 2^p\,\,L \veebar 2^r \veebar 2^p}.
\end{align}

We gather the different cases by analogous analysis and find the general expression
\begin{equation}
    e^{-\beta n_pn_r}C_{KL}e^{-\beta n_pn_r} = C_{KL} + S^j_{K \veebar I_j\,\,L \veebar I_j} (e^{-d_j\beta}-1) C_{K \veebar I_j\,\,L \veebar I_j} 
\end{equation}
with $j\in\{0,r,p,rp\}$ such that $d_j>0${, with $S^0_{KL}=1$ and $S^{rp}_{KL}=S^{r,p}_{KL}$ as defined in Eq.~(\ref{eq:two-density-sign}). If all four coefficients vanish, $C_{KL}$ is unchanged. The masks are}
\begin{equation}
    I_j=\begin{cases}
        0, & d_0>0\\
        2^r, & d_r>0\\
        2^p, & d_p>0\\
        2^r \veebar 2^p, & d_{rp}>0
    \end{cases}.
\end{equation}
Note that we can conveniently write the factor $d_j$ in the exponent, because we had included the factor two in the definition of $d_{rp}$.

\subsection{General quadratic terms}

We want to consider the imaginary-time evolution generated by general quadratic terms $i^a (c^\dagger_i c_j + (-1)^a c^\dagger_j c_i)$ with {$i>j$}.
{These are hopping terms, for which we write}
\begin{align}
    &e^{-\beta i^a (c^\dagger_i c_j + (-1)^a c^\dagger_j c_i)} C_{KL} e^{-\beta i^a (c^\dagger_i c_j + (-1)^a c^\dagger_j c_i)}\\
    &=(1+(\cosh(\beta)-1)(n_i+n_j-2n_in_j) - \sinh(\beta) i^a(c^\dagger_i c_j + (-1)^a c^\dagger_j c_i) )C_{KL}(\dots)\\
    &=C_{KL} + (\cosh(\beta)-1)\{n_i+n_j-2n_in_j, C_{KL}\} - i^a \sinh(\beta) \{c^\dagger_ic_j + (-1)^a c^\dagger_j c_i, C_{KL}\}\\
    &+(\cosh(\beta)-1)^2 (n_i+n_j-2n_in_j)C_{KL}(n_i+n_j-2n_in_j)\label{imag-quadratic-overview1}\\
    &+(-1)^a \sinh(\beta)^2 (c^\dagger_i c_j + (-1)^a c^\dagger_j c_i)C_{KL}(c^\dagger_i c_j + (-1)^a c^\dagger_j c_i)\label{imag-quadratic-overview2}\\
    &-i^a (\cosh(\beta)-1)\sinh(\beta) [(n_i+n_j-2n_in_j)C_{KL}(c^\dagger_i c_j + (-1)^a c^\dagger_j c_i)+(c^\dagger_i c_j + (-1)^a c^\dagger_j c_i)C_{KL}(n_i+n_j-2n_in_j)].\label{imag-quadratic-overview3}    
\end{align}
This expression is a bit more {involved}, but we can easily separate the possible cases of $K_i$, $K_j$, $L_i$, and $L_j$.
First, note that with $A=n_i+n_j-2n_in_j$ and $B=i^a(c^\dagger_i c_j + (-1)^a c^\dagger_j c_i)$, we can express these operators in terms of each other.
It is {$A^m=A$ and $B^{2m}=A$ for integers $m\geq1$, and $B^{2m+1}=B$ for integers $m\geq0$}. 
That means it is sufficient to identify the cases for which $A{C_{KL}}A$ vanishes, and then the entire last three lines of the expression above will vanish.
In fact, the only cases where this does not happen are the case $K_i=K_j=L_i=L_j=0$, and the four cases that contain exactly one creation and one annihilation operator in the subspace of $i$ and $j$.
In the former case, it is 
\begin{align}
    &e^{-\beta i^a (c^\dagger_i c_j + (-1)^a c^\dagger_j c_i)} C_{KL} e^{-\beta i^a (c^\dagger_i c_j + (-1)^a c^\dagger_j c_i)}\\
    &=C_{KL} + (\cosh(\beta)-1)2(n_i+n_j-2n_in_j)C_{KL} - i^a \sinh(\beta)2( c^\dagger_ic_j + (-1)^a c^\dagger_j c_i )C_{KL}\\
    &+(\cosh(\beta)-1)^2 (n_i+n_j-2n_in_j)C_{KL}+\sinh(\beta)^2  (n_i+n_j-2n_in_j)C_{KL}\\
    &-2(\cosh(\beta)-1)\sinh(\beta) i^a(c^\dagger_i c_j + (-1)^a c^\dagger_j c_i)C_{KL}\\
    &=C_{KL}+2\sinh(\beta)^2  (n_i+n_j-2n_in_j)C_{KL}-2\cosh(\beta)\sinh(\beta) i^a(c^\dagger_i c_j + (-1)^a c^\dagger_j c_i)C_{KL}\\
    &=C_{KL}+(\cosh(2\beta)-1)  (n_i+n_j-2n_in_j)C_{KL} - i^a \sinh(2\beta) (c^\dagger_i c_j + (-1)^a c^\dagger_j c_i)C_{KL}
\end{align}
This result could be more easily obtained by noticing that this case treats a local identity such that we end up with $\exp\{-2\beta i^a (c^\dagger_i c_j + (-1)^a {c^\dagger_j c_i})\}$.
Either way, {we} write 
\begin{equation}
    \mathrm{id}\rightarrow \mathrm{id}+(\cosh(2\beta)-1)  (n_i+n_j-2n_in_j) - i^a \sinh(2\beta) (c^\dagger_i c_j + (-1)^a c^\dagger_j c_i).
\end{equation}
We want to impose this transformation on an operator $C_{KL}$, so we need to consider anti-commutation with operators at other sites than $i$ and $j$.
The first term is unaffected.
The second and third terms however will obtain sign flips from anti-commutation for introducing the new operators at different sites $i$ and $j$.
It is 
\begin{align}
    C_{KL} &\rightarrow C_{KL} +(\cosh(2\beta)-1)  ((-1)^{{K^{\prime i}}+{L^{\prime i}}} C_{K\veebar 2^i\,\,L\veebar 2^i}+(-1)^{{K^{\prime j}}+{L^{\prime j}}}C_{K\veebar 2^j\,\,L\veebar 2^j}-2(-1)^{K_i^j+{L_i^j}}C_{K\veebar 2^i\veebar 2^j\,\,L\veebar 2^i\veebar 2^j})\\
    & - i^a \sinh(2\beta) ((-1)^{{K^{\prime i}}+{L^{\prime j}}} C_{K\veebar 2^i\,\,L\veebar 2^j} + (-1)^{{K^{\prime j}}+{L^{\prime i}}}(-1)^a C_{K\veebar 2^j\,\,L\veebar 2^i}),
\end{align}
where expressions of the type $K_i^j$ and $L_i^j$ have been defined in the previous section.

Next, we consider how the transformation acts on $c^\dagger_i c_j$ and $c_j^\dagger c_i$.
In these cases the first {anticommutator} simply gives a factor two and the second {anticommutator} is proportional to $n_i+n_j-2n_in_j$.
We find
\begin{align}
    &e^{-\beta i^a (c^\dagger_i c_j + (-1)^a c^\dagger_j c_i)} c_i^\dagger c_j e^{-\beta i^a (c^\dagger_i c_j + (-1)^a c^\dagger_j c_i)}\\
    &=c_i^\dagger c_j + (\cosh(\beta)-1)2c_i^\dagger c_j - (-i)^a\sinh(\beta) (n_i+n_j-2n_in_j)\\
    &+(\cosh(\beta)-1)^2 c_i^\dagger c_j + (-1)^a\sinh(\beta)^2 c_j^\dagger c_i\\
    &-(-i)^a(\cosh(\beta)-1)\sinh(\beta) (n_i+n_j-2n_in_j)\\
    &=\cosh(\beta)^2 c_i^\dagger c_j +  (-1)^a\sinh(\beta)^2 c_j^\dagger c_i - (-i)^a\cosh(\beta)\sinh(\beta) (n_i+n_j-2n_in_j).
\end{align}
and analogously 
\begin{align}
    &e^{-\beta i^a (c^\dagger_i c_j + (-1)^a c^\dagger_j c_i)} c_j^\dagger c_i e^{-\beta i^a (c^\dagger_i c_j + (-1)^a c^\dagger_j c_i)}\\
    &=\cosh(\beta)^2 c_j^\dagger c_i +  (-1)^a\sinh(\beta)^2 c_i^\dagger c_j - i^a\cosh(\beta)\sinh(\beta) (n_i+n_j-2n_in_j).
\end{align}
We collect these two cases in the general expressions 
\begin{align}
    C_{KL} &\rightarrow \cosh(\beta)^2C_{KL} + (-1)^a (-1)^{K_i^j+L_i^j} \sinh(\beta)^2 C_{K\veebar 2^i \veebar 2^j\,\,L\veebar 2^i\veebar 2^j} \\
    &- (-i)^a\cosh(\beta)\sinh(\beta) ((-1)^{L_i^j}C_{K\,\,L\veebar 2^i\veebar 2^j}+(-1)^{{K_i^j}}C_{K\veebar 2^j \veebar 2^i\,\,L}{+}2(-1)^{{K^{\prime j}} + {L^{\prime i}}}C_{K \veebar 2^j\,\,L \veebar 2^i})\\
    C_{KL} &\rightarrow \cosh(\beta)^2C_{KL} + (-1)^a (-1)^{K_i^j+L_i^j} \sinh(\beta)^2 C_{K\veebar 2^i \veebar 2^j\,\,L\veebar 2^i\veebar 2^j} \\
    &- i^a\cosh(\beta)\sinh(\beta) ((-1)^{K_i^j}C_{K \veebar 2^i \veebar 2^j\,\,L}+(-1)^{L_i^j}C_{K\,\,L \veebar 2^i \veebar 2^j}{+}2(-1)^{{K^{\prime i}} + {L^{\prime j}}}C_{K\veebar 2^i\,\,L \veebar 2^j}).
\end{align}

The other two cases cover single density terms. 
It is $\{i^a (c^\dagger_ic_j+(-1)^a c^\dagger_j c_i),n_i\} = i^a (c^\dagger_ic_j+(-1)^a c^\dagger_j c_i)$, such that from a similar calculation to above we find
\begin{align}
    &e^{-\beta i^a (c^\dagger_i c_j + (-1)^a c^\dagger_j c_i)} c_i^\dagger c_i e^{-\beta i^a (c^\dagger_i c_j + (-1)^a c^\dagger_j c_i)}\\
    &=c_i^\dagger c_i + (\cosh(\beta)-1)2(c_i^\dagger c_i-c_i^\dagger c_ic_j^\dagger c_j)  - \sinh(\beta) i^a (c^\dagger_i c_j + (-1)^a c^\dagger_j c_i)\\
    &+(\cosh(\beta)-1)^2 (c_i^\dagger c_i-c_i^\dagger c_ic_j^\dagger c_j) + \sinh(\beta)^2 (c_j^\dagger c_j-c_i^\dagger c_ic_j^\dagger c_j)\\
    &-(\cosh(\beta)-1)\sinh(\beta) i^a (c^\dagger_i c_j + (-1)^a c^\dagger_j c_i)\\
    &=\cosh(\beta)^2 c_i^\dagger c_i  + \sinh(\beta)^2 c_j^\dagger c_j - (\cosh(2\beta)-1)c_i^\dagger c^\dagger_j c_jc_i  - \cosh(\beta)\sinh(\beta) i^a (c^\dagger_i c_j + (-1)^a c^\dagger_j c_i),
\end{align}
which we  can collect into the general expressions for $n_i$ and $n_j$
\begin{align}
    C_{KL} &\rightarrow \cosh(\beta)^2 C_{KL} + \sinh(\beta)^2 (-1)^{K_i^j+L_i^j}C_{K\veebar 2^i\veebar2^j\,\,L\veebar 2^i\veebar2^j} -(\cosh(2\beta)-1) (-1)^{{K^{\prime j}}+{L^{\prime j}}} C_{K  \veebar 2^j\,\,L \veebar  2^j} \\
    &-\cosh(\beta)\sinh(\beta) i^a ((-1)^{L_i^j} C_{K\,\,L \veebar 2^i \veebar 2^j} + (-1)^a (-1)^{K_i^j}  C_{K \veebar 2^i \veebar 2^j\,\,L}) \\
    C_{KL} &\rightarrow \cosh(\beta)^2 C_{KL} + \sinh(\beta)^2 (-1)^{K_i^j+L_i^j}C_{K\veebar 2^i\veebar2^j\,\,L\veebar 2^i\veebar2^j} -(\cosh(2\beta)-1) (-1)^{{K^{\prime i}}+{L^{\prime i}}} C_{K  \veebar  2^i \,\,L \veebar  2^i} \\
    &-\cosh(\beta)\sinh(\beta) i^a ((-1)^{K_i^j}  C_{K \veebar 2^i \veebar 2^j\,\,L} + (-1)^a (-1)^{L_i^j} C_{K\,\,L \veebar 2^i \veebar 2^j} )
\end{align} 

This covers the cases in which the last three lines \ref{imag-quadratic-overview1}-\ref{imag-quadratic-overview3} do not vanish.
We now turn to the remaining cases in which these three lines do vanish.
For the remaining two two-body cases, the anticommutators vanish as well and the transformation becomes trivial, such that 
\begin{align}
    c_i c_j &\rightarrow c_i c_j\\
    c^\dagger_i c^\dagger_j &\rightarrow c^\dagger_i c^\dagger_j.
\end{align}

Next we consider the four cases where there is only a single operator.
The calculations are straight-forward and yield
\begin{align}
    c^\dagger_i &\rightarrow \cosh(\beta)c^\dagger_i - (-1)^a i^a\sinh(\beta)(c^\dagger_j + 2 c^\dagger_i c^\dagger_j  c_i)\\
    c^\dagger_j &\rightarrow \cosh(\beta)c^\dagger_j - i^a\sinh(\beta)(c^\dagger_i - 2 c^\dagger_i c^\dagger_jc_j)\\
    c_i &\rightarrow \cosh(\beta)c_i - i^a\sinh(\beta)(c_j + 2  c^\dagger_i c_j c_i)\\
    c_j &\rightarrow \cosh(\beta)c_j - (-1)^a i^a\sinh(\beta)(c_i - 2 c^\dagger_jc_j c_i).
\end{align}
We collect them into the general expressions
\begin{align}
    K_i=1:&& C_{KL} & \rightarrow \cosh(\beta) C_{KL} - (-1)^a i^a \sinh(\beta)( (-1)^{K_i^j}C_{K\veebar 2^i\veebar 2^j\,\,L} + 2(-1)^{{K^{\prime j}}+{L^{\prime i}}}C_{K\veebar 2^j\,\,L\veebar 2^i})\\
    K_j=1:&& C_{KL} & \rightarrow \cosh(\beta) C_{KL} -  i^a \sinh(\beta) ((-1)^{K_i^j}C_{K\veebar 2^i\veebar 2^j\,\,L} + 2(-1)^{{K^{\prime i}}+{L^{\prime j}}}C_{K\veebar 2^i\,\,L\veebar 2^j})\\
    L_i=1:&& C_{KL} & \rightarrow \cosh(\beta) C_{KL} -  i^a \sinh(\beta) ((-1)^{L_i^j}C_{K\,\,L\veebar 2^i\veebar 2^j} + 2(-1)^{{K^{\prime i}}+{L^{\prime j}}}C_{K\veebar 2^i\,\,L\veebar 2^j})\\
    L_j=1:&& C_{KL} & \rightarrow \cosh(\beta) C_{KL} - (-1)^a i^a \sinh(\beta) ((-1)^{L_i^j}C_{K\,\,L\veebar 2^i\veebar 2^j} + 2(-1)^{{L^{\prime i}}+{K^{\prime j}}}C_{K\veebar 2^j\,\,L\veebar 2^i}).
\end{align}
Pay attention to the signs in front of the respectively last terms, which come from restoring normal ordering and taking care of the order of $j$ and $i$ and the resulting anti-commutation.

The four cases that contain three operators in the subspace of sites $i$ and $j$ give
\begin{align}
    c^\dagger_ic^\dagger_jc_j & \rightarrow \cosh(\beta)c^\dagger_ic^\dagger_jc_j - (-1)^a i^a\sinh(\beta)c^\dagger_ic^\dagger_jc_i\\
    c^\dagger_jc_jc_i & \rightarrow \cosh(\beta)c^\dagger_jc_jc_i -  i^a\sinh(\beta)c^\dagger_ic_jc_i\\
    c^\dagger_ic^\dagger_jc_i & \rightarrow \cosh(\beta)c^\dagger_ic^\dagger_jc_i -  i^a\sinh(\beta)c^\dagger_ic^\dagger_jc_j\\
    c^\dagger_ic_jc_i & \rightarrow \cosh(\beta)c^\dagger_ic_jc_i -  (-1)^a i^a\sinh(\beta)c^\dagger_j c_j c_i,
\end{align}
which we again collect into the general expressions 
\begin{align}
    L_i=0:&& C_{KL} &\rightarrow \cosh(\beta)C_{KL}  - (-1)^a i^a \sinh(\beta) (-1)^{L_i^j} C_{K\,\,L\veebar2^i\veebar2^j}\\
    K_i=0:&& C_{KL} &\rightarrow \cosh(\beta)C_{KL}  - i^a \sinh(\beta) (-1)^{K_i^j} C_{K\veebar2^i\veebar2^j\,\,L}\\
    L_j=0:&& C_{KL} &\rightarrow \cosh(\beta)C_{KL}  - i^a \sinh(\beta) (-1)^{L_i^j} C_{K\,\,L\veebar2^i\veebar2^j}\\
    K_j=0:&& C_{KL} &\rightarrow \cosh(\beta)C_{KL}  - (-1)^a i^a \sinh(\beta) (-1)^{K_i^j} C_{K\veebar2^i\veebar2^j\,\,L}.
\end{align}
Again, pay attention to the alternating sign in front of the respectively last terms, which come from restoring normal ordering.

The final remaining case $K_i=K_j=L_i=L_j=1$ acts trivially as 
\begin{equation}
    c^\dagger_ic_ic^\dagger_jc_j\rightarrow c^\dagger_ic_ic^\dagger_jc_j.
\end{equation}
This covers all sixteen possible combinations of values for $K_i$, $K_j$, $L_i$, and $L_j$. 
All these expressions follow a similar structure, but we do not write them as one fully general expression.

\subsection{Anomalous quadratic terms}

We again consider the transformation of arbitrary Fermi strings $C_{KL}$ generated by anomalous quadratic terms $i^a (c^\dagger_i c^\dagger_j + (-1)^a c_j c_i)$.
{We use $i>j$ and the same case conventions as in the real-time derivation.}
In imaginary-time evolution we have the unique case of the local identity, i.e. $L_j=L_i=K_i=K_j=0$, in which case it is 
\begin{align}
    C_{KL} &\rightarrow \cosh(2\beta) C_{KL} - \sinh(2\beta) (i^a (-1)^{K_i^j} C_{K\veebar2^i\veebar2^j\,L} + i^{-a} (-1)^{L_i^j} C_{K\,L\veebar2^i\veebar2^j})\\
    &+ (\cosh(2\beta)-1)(2 (-1)^{K_i^j+L_i^j} C_{K\veebar2^i\veebar2^j\,L\veebar2^i\veebar2^j} - (-1)^{{K^{\prime i}}+{L^{\prime i}}}C_{K\veebar2^i\,L\veebar2^i} - (-1)^{{K^{\prime j}}+{L^{\prime j}}}C_{K\veebar2^j\,L\veebar2^j}).
\end{align}

For single operator terms it is 
\begin{align}
    L_i=1: C_{KL} \rightarrow \cosh(\beta) C_{KL} - i^{a} \sinh(\beta) ((-1)^{{K^{\prime j}} + {L^{\prime i}}} C_{K\veebar2^j\,L\veebar2^i}+2 (-1)^{K_i^j} C_{K\veebar2^i\veebar2^j\,L})\\
    L_j=1: C_{KL} \rightarrow \cosh(\beta) C_{KL} + i^{a} \sinh(\beta) ((-1)^{{K^{\prime i}} + {L^{\prime j}}} C_{K\veebar2^i\,L\veebar2^j}-2 (-1)^{K_i^j} C_{K\veebar2^i\veebar2^j\,L})
\end{align}
and hermitian conjugates for $K_i=1$ and $K_j=1$. 

For two-body terms there is 
\begin{align}
    L_i=L_j=1: C_{KL} &\rightarrow \cosh(\beta)^2 C_{KL} + (-1)^a \sinh(\beta)^2 (-1)^{K_i^j + L_i^j} C_{K\veebar2^i\veebar2^j\,L\veebar2^i\veebar2^j}\\ 
    &- i^{a} \cosh(\beta)\sinh(\beta)[(-1)^{L_i^j}C_{K\,L\veebar2^i\veebar2^j}{+}(-1)^{{K^{\prime j}}+{L^{\prime i}}}C_{K\veebar2^j\,L\veebar2^i}-(-1)^{{K^{\prime i}}+{L^{\prime j}}}C_{K\veebar2^i\,L\veebar2^j}\\
    &+ 2 (-1)^{K_i^j} C_{K\veebar2^i\veebar2^j\,L}]
\end{align}
and its hermitian conjugate for $K_i=K_j=1$.
There are also the density terms 
\begin{align}
    K_i=L_i=1: C_{KL} &\rightarrow (1-\sinh(\beta)^2) C_{KL} {-} \sinh(\beta)\cosh(\beta) (i^{-a} (-1)^{{K^{\prime i}}+{L^{\prime j}}}C_{K\veebar2^i\,L\veebar2^j}+i^a (-1)^{{K^{\prime j}}+{L^{\prime i}}} C_{K\veebar2^j\,L\veebar2^i})\\
    & + \sinh(\beta)^2 ((-1)^{{K^{\prime i}}+{L^{\prime i}}} C_{K\veebar2^i \, L\veebar2^i} - (-1)^{K_i^j+L_i^j} C_{K\veebar2^j\veebar2^i \, L\veebar2^j\veebar2^i} + 2 (-1)^{{K^{\prime j}}+{L^{\prime j}}} C_{K\veebar2^j\,L\veebar2^j})\\
    K_j=L_j=1: C_{KL} &\rightarrow (1-\sinh(\beta)^2) C_{KL} + \sinh(\beta)\cosh(\beta) ({i^a} (-1)^{{K^{\prime i}}+{L^{\prime j}}}C_{K\veebar2^i\,L\veebar2^j}+{i^{-a}} (-1)^{{K^{\prime j}}+{L^{\prime i}}} C_{K\veebar2^j\,L\veebar2^i})\\
    & + \sinh(\beta)^2 ((-1)^{{K^{\prime j}}+{L^{\prime j}}} C_{K\veebar2^j \, L\veebar2^j} - (-1)^{K_i^j+L_i^j} C_{K\veebar2^j\veebar2^i \, L\veebar2^j\veebar2^i} + 2 (-1)^{{K^{\prime i}}+{L^{\prime i}}} C_{K\veebar{2^i}\,L\veebar{2^i}}).
\end{align}
Note that the remaining two-body terms $L_i=K_j=1$ and $L_j=K_i=1$ transform trivially.

For three-body terms there are four cases.
\begin{align}
    L_j=0: C_{KL}&\rightarrow C_{KL}\cosh(\beta) {+} i^{-a} \sinh(\beta) ((-1)^{{K^{\prime i}}+{K^{\prime j}}} C_{K\veebar2^i\veebar2^j\,L} - (-1)^{{K^{\prime i}} + {L^{\prime j}}} C_{K\veebar2^i\,L\veebar2^j})\\
    L_i=0: C_{KL}&\rightarrow C_{KL}\cosh(\beta) {+} i^{-a} \sinh(\beta) ((-1)^{{K^{\prime i}}+{K^{\prime j}}} C_{K\veebar2^i\veebar2^j\,L} + (-1)^{{K^{\prime j}} + {L^{\prime i}}} C_{K\veebar2^j\,L\veebar2^i})
\end{align}
and their hermitian conjugates for $K_i=0$ and $K_j=0$.

Finally there is one four-body term. 
\begin{align}
    C_{KL}&\rightarrow \cosh(2\beta) C_{KL} - \sinh(\beta)\cosh(\beta) ( i^{-a} (-1)^{K_i^j}C_{K\veebar2^i\veebar2^j\,L} + i^{a} (-1)^{L_i^j}C_{K\,L\veebar2^i\veebar2^j} )\\
    &+\sinh(\beta)^2((-1)^{K_i^j+L_i^j}C_{K\veebar2^i\veebar2^j\,L\veebar2^i\veebar2^j}-(-1)^{{K^{\prime i}} + {L^{\prime i}}} C_{K\veebar2^i\,L\veebar2^i}-(-1)^{{K^{\prime j}} + {L^{\prime j}}} C_{K\veebar2^j\,L\veebar2^j}).
\end{align}

\subsection{General quartic terms}
We repeat the calculation as in the real-time case and find the equations that capture all cases for the transformation 
\begin{equation}
    C_{KL}\rightarrow e^{-\beta i^a (c^\dagger_i c^\dagger_j c_k c_l + (-1)^a c^\dagger_l c^\dagger_k c_j c_i)}C_{KL}e^{-\beta i^a (c^\dagger_i c^\dagger_j c_k c_l + (-1)^a c^\dagger_l c^\dagger_k c_j c_i)}.
\end{equation}
Note that in the {imaginary-time} evolution the local identity case of $K_i=K_j=K_k=K_l=L_i=L_j=L_k=L_l=0$ does not transform trivially. 
Therefore we have 105 cases instead of 104.
Following the procedures of the previous section, we list all of these transformations in the following.

\subsubsection{Zero-body terms (1)}
It is
\begin{eqnarray*}
    \mathrm{id} &\rightarrow& \mathrm{id} -i^a \sinh(2\beta) (c^\dagger_ic^\dagger_j c_k c_l + (-1)^a c^\dagger_lc^\dagger_k c_j c_i)\\*
    && + (\cosh(2\beta)-1)(c^\dagger_ic^\dagger_jc_jc_i + c^\dagger_lc^\dagger_k c_k c_l - c^\dagger_ic^\dagger_jc^\dagger_lc_l c_j c_i - c^\dagger_ic^\dagger_jc^\dagger_k c_k  c_j c_i\\*
    &&{\quad {}}- c^\dagger_ic^\dagger_lc^\dagger_k c_k c_l c_i - c^\dagger_jc^\dagger_lc^\dagger_k c_k c_l c_j  +2 c^\dagger_ic^\dagger_jc^\dagger_lc^\dagger_k c_k c_l c_j c_i).
\end{eqnarray*} 

\subsubsection{One-body terms (8)}
It is
\begin{eqnarray*}
    c^\dagger_i &\rightarrow& c^\dagger_i - i^{-a} \sinh(\beta) (c^\dagger_l c^\dagger_k c_j + 2c^\dagger_i c^\dagger_l c^\dagger_k c_j  c_i)\\*
    &&{\quad {}}+ (\cosh(\beta)-1)(c^\dagger_ic^\dagger_jc_j-c^\dagger_ic^\dagger_jc^\dagger_lc_lc_j-c^\dagger_ic^\dagger_jc^\dagger_k c_kc_j +c^\dagger_ic^\dagger_lc^\dagger_kc_kc_l)\\
    c^\dagger_j &\rightarrow& c^\dagger_j + i^{-a} \sinh(\beta) (c^\dagger_l c^\dagger_k c_i - 2s_{jl}s_{jk}c^\dagger_j  c^\dagger_l c^\dagger_k c_i c_j)\\*
    &&{\quad {}}+ (\cosh(\beta)-1)(-c^\dagger_ic^\dagger_jc_i+s_{jl}c^\dagger_ic^\dagger_jc^\dagger_lc_lc_i+s_{jk}c^\dagger_ic^\dagger_jc^\dagger_k c_kc_i + s_{jl}s_{jk}c^\dagger_jc^\dagger_lc^\dagger_kc_kc_l)\\
    c^\dagger_k &\rightarrow& c^\dagger_k + i^{a} \sinh(\beta) (c^\dagger_i c^\dagger_j c_l - 2s_{jk}c^\dagger_i c^\dagger_j c^\dagger_k  c_k c_l )\\*
    &&{\quad {}}+ (\cosh(\beta)-1)(-c^\dagger_lc^\dagger_kc_l-c^\dagger_ic^\dagger_lc^\dagger_kc_lc_i-s_{jk}c^\dagger_jc^\dagger_lc^\dagger_kc_lc_j+s_{jk}c^\dagger_ic^\dagger_j c^\dagger_k c_jc_i)\\
    c^\dagger_l &\rightarrow& c^\dagger_l - i^{a} \sinh(\beta) (c^\dagger_i c^\dagger_j c_k +  2s_{jl}c^\dagger_i c^\dagger_j c^\dagger_l c_k  c_l)\\*
    &&{\quad {}}+ (\cosh(\beta)-1)(c^\dagger_lc^\dagger_kc_k+c^\dagger_ic^\dagger_lc^\dagger_kc_kc_i+s_{jl}c^\dagger_jc^\dagger_lc^\dagger_kc_kc_j+s_{jl}c^\dagger_ic^\dagger_jc^\dagger_lc_jc_i)
\end{eqnarray*}
and their hermitian conjugates.
\subsubsection{Two-body terms (16)}
It is 
\begin{eqnarray*}
    c^\dagger_ic_i &\rightarrow& c^\dagger_ic_i + \sinh(\beta)^2 (c^\dagger_ic^\dagger_jc_jc_i + c^\dagger_lc^\dagger_k c_k c_l - c^\dagger_ic^\dagger_jc^\dagger_lc_l c_j c_i - c^\dagger_ic^\dagger_jc^\dagger_k c_k  c_j c_i\\*
    &&{\quad {}}- c^\dagger_ic^\dagger_lc^\dagger_k c_k c_l c_i - c^\dagger_jc^\dagger_lc^\dagger_k c_k c_l c_j  +2 c^\dagger_ic^\dagger_jc^\dagger_lc^\dagger_k c_k c_l c_j c_i)\\*
    &&- i^{a} \sinh(\beta)\cosh(\beta) (c^\dagger_ic^\dagger_jc_kc_l+(-1)^a c^\dagger_lc^\dagger_kc_jc_i)\\
    c^\dagger_jc_j &\rightarrow& c^\dagger_jc_j + \sinh(\beta)^2 (c^\dagger_ic^\dagger_jc_jc_i + c^\dagger_lc^\dagger_k c_k c_l - c^\dagger_ic^\dagger_jc^\dagger_lc_l c_j c_i - c^\dagger_ic^\dagger_jc^\dagger_k c_k  c_j c_i\\*
    &&{\quad {}}- c^\dagger_ic^\dagger_lc^\dagger_k c_k c_l c_i - c^\dagger_jc^\dagger_lc^\dagger_k c_k c_l c_j  +2 c^\dagger_ic^\dagger_jc^\dagger_lc^\dagger_k c_k c_l c_j c_i)\\*
    &&- i^{a} \sinh(\beta)\cosh(\beta) (c^\dagger_ic^\dagger_jc_kc_l+(-1)^a c^\dagger_lc^\dagger_kc_jc_i)\\
    c^\dagger_kc_k &\rightarrow& c^\dagger_kc_k + \sinh(\beta)^2 (c^\dagger_ic^\dagger_jc_jc_i + c^\dagger_lc^\dagger_k c_k c_l - c^\dagger_ic^\dagger_jc^\dagger_lc_l c_j c_i - c^\dagger_ic^\dagger_jc^\dagger_k c_k  c_j c_i\\*
    &&{\quad {}}- c^\dagger_ic^\dagger_lc^\dagger_k c_k c_l c_i - c^\dagger_jc^\dagger_lc^\dagger_k c_k c_l c_j  +2 c^\dagger_ic^\dagger_jc^\dagger_lc^\dagger_k c_k c_l c_j c_i)\\*
    &&- i^{a} \sinh(\beta)\cosh(\beta) (c^\dagger_ic^\dagger_jc_kc_l+(-1)^a c^\dagger_lc^\dagger_kc_jc_i)\\
    c^\dagger_lc_l &\rightarrow& c^\dagger_lc_l + \sinh(\beta)^2 (c^\dagger_ic^\dagger_jc_jc_i + c^\dagger_lc^\dagger_k c_k c_l - c^\dagger_ic^\dagger_jc^\dagger_lc_l c_j c_i - c^\dagger_ic^\dagger_jc^\dagger_k c_k  c_j c_i\\*
    &&{\quad {}}- c^\dagger_ic^\dagger_lc^\dagger_k c_k c_l c_i - c^\dagger_jc^\dagger_lc^\dagger_k c_k c_l c_j  +2 c^\dagger_ic^\dagger_jc^\dagger_lc^\dagger_k c_k c_l c_j c_i)\\*
    &&- i^{a} \sinh(\beta)\cosh(\beta) (c^\dagger_ic^\dagger_jc_kc_l+(-1)^a c^\dagger_lc^\dagger_kc_jc_i)
\end{eqnarray*}
and 
\begin{eqnarray*}
    c^\dagger_ic^\dagger_j &\rightarrow& c^\dagger_ic^\dagger_j - i^{-a} \sinh(\beta) (c^\dagger_l c^\dagger_k-c^\dagger_ic^\dagger_l c^\dagger_kc_i-s_{jl}s_{jk}c^\dagger_jc^\dagger_l c^\dagger_kc_j+2s_{jl}s_{jk}c^\dagger_i c^\dagger_jc^\dagger_l c^\dagger_k c_j c_i) \\*
    && + (\cosh(\beta)-1) (c^\dagger_ic^\dagger_j-s_{jk}c^\dagger_ic^\dagger_jc^\dagger_kc_k-s_{jl}c^\dagger_ic^\dagger_jc^\dagger_lc_l+2s_{jl}s_{jk}c^\dagger_ic^\dagger_jc^\dagger_lc^\dagger_kc_kc_l)\\
    c^\dagger_lc^\dagger_k &\rightarrow& c^\dagger_lc^\dagger_k - i^{a} \sinh(\beta) (c^\dagger_i c^\dagger_j-s_{jl}c^\dagger_ic^\dagger_j c^\dagger_lc_l-s_{jk}c^\dagger_ic^\dagger_j c^\dagger_kc_k + 2s_{jl}s_{jk}c^\dagger_ic^\dagger_jc^\dagger_lc^\dagger_kc_kc_l) \\*
    &&+ (\cosh(\beta)-1) (c^\dagger_lc^\dagger_k-c^\dagger_ic^\dagger_lc^\dagger_kc_i-s_{jl}s_{jk}c^\dagger_jc^\dagger_lc^\dagger_kc_j+2s_{jl}s_{jk}c^\dagger_ic^\dagger_jc^\dagger_lc^\dagger_kc_jc_i)\\
    c^\dagger_ic_l &\rightarrow& c^\dagger_ic_l + (\cosh(\beta)-1) (-s_{jl}c^\dagger_ic^\dagger_j c_lc_j+c^\dagger_ic^\dagger_kc_kc_l +s_{jl}2c^\dagger_ic^\dagger_jc^\dagger_kc_kc_lc_j)\\*
    &&{\quad {}}+i^{-a}\sinh(\beta) (s_{jl}c^\dagger_lc^\dagger_k c_l c_j -c^\dagger_ic^\dagger_k c_j c_i - 2s_{jl} c^\dagger_ic^\dagger_lc^\dagger_k c_l c_jc_i )\\
    c^\dagger_ic_k &\rightarrow& c^\dagger_ic_k + (\cosh(\beta)-1) (-s_{jk}c^\dagger_ic^\dagger_j c_kc_j-c^\dagger_ic^\dagger_lc_kc_l -s_{jk}2c^\dagger_ic^\dagger_jc^\dagger_lc_kc_lc_j)\\* &&-i^{-a}\sinh(\beta) (-c^\dagger_ic^\dagger_l c_j c_i-s_{jk}c^\dagger_lc^\dagger_k c_k c_j + 2s_{jk}c^\dagger_ic^\dagger_lc^\dagger_k c_k c_j c_i )\\
    c^\dagger_jc_l &\rightarrow& c^\dagger_jc_l + (\cosh(\beta)-1) (c^\dagger_ic^\dagger_j c_lc_i+s_{jk}c^\dagger_jc^\dagger_kc_kc_l -s_{jk}2c^\dagger_ic^\dagger_jc^\dagger_kc_kc_lc_i)\\*
    &&{\quad {}}-i^{-a}\sinh(\beta) (s_{jk}c^\dagger_jc^\dagger_k c_j c_i+c^\dagger_lc^\dagger_k c_l c_i + 2s_{jk}c^\dagger_j c^\dagger_lc^\dagger_k c_l c_j c_i )\\
    c^\dagger_jc_k &\rightarrow& c^\dagger_jc_k + (\cosh(\beta)-1) (c^\dagger_ic^\dagger_j c_kc_i-s_{jl}c^\dagger_jc^\dagger_lc_kc_l +s_{jl}2c^\dagger_ic^\dagger_jc^\dagger_lc_kc_lc_i)\\*
    &&{\quad {}}+i^{-a}\sinh(\beta) (s_{jl}c^\dagger_jc^\dagger_l c_j c_i-c^\dagger_lc^\dagger_k c_k c_i  - 2s_{jl}c^\dagger_j c^\dagger_lc^\dagger_k c_k c_j c_i)
\end{eqnarray*}
and their hermitian conjugates.
\subsubsection{Three-body terms (32)}
It is
\begin{eqnarray*} 
    c^\dagger_i c_j c_i &\rightarrow& c^\dagger_i c_j c_i - i^{a} \sinh(\beta) (c^\dagger_i c_k c_l-s_{jk}s_{jl}c^\dagger_i c^\dagger_j c_k c_l c_j)  \\* &&+(\cosh(\beta)-1) (c^\dagger_i c_j  c_i-s_{jl}c^\dagger_i c^\dagger_l c_l c_j  c_i  - s_{jk}c^\dagger_i c^\dagger_k c_k  c_j  c_i  + s_{jl}s_{jk}c^\dagger_i c^\dagger_l c^\dagger_k c_k c_l  c_j  c_i)\\
    c^\dagger_j c_j c_i &\rightarrow& c^\dagger_j c_j c_i - i^{a} \sinh(\beta) (c^\dagger_j c_k c_l+c^\dagger_i c^\dagger_j c_k c_l c_i)\\*
    &&{\quad {}+} (\cosh(\beta)-1)(c^\dagger_j c_j  c_i -c^\dagger_j c^\dagger_l c_l c_j c_i  -  c^\dagger_j  c^\dagger_k c_k c_j c_i +  c^\dagger_j  c^\dagger_l c^\dagger_k c_kc_l c_j c_i)\\
    c^\dagger_l c_k c_l &\rightarrow& c^\dagger_l c_k c_l - i^{-a} \sinh(\beta) (c^\dagger_l  c_j c_i- s_{jk} c^\dagger_l c^\dagger_k c_k c_j c_i )\\*
    &&{\quad {}}+ (\cosh(\beta)-1) (c^\dagger_l c_k  c_l + c^\dagger_i  c^\dagger_l c_k c_l c_i + s_{jk}c^\dagger_j c^\dagger_l c_k  c_l c_j + s_{jk}c^\dagger_i c^\dagger_j c^\dagger_l c_k  c_l c_j c_i )\\
    c^\dagger_k c_k c_l &\rightarrow& c^\dagger_k c_k c_l - i^{-a} \sinh(\beta) (c^\dagger_k c_j c_i+s_{jl}c^\dagger_l c^\dagger_k c_l c_j c_i )\\*
    &&{\quad {}}+ (\cosh(\beta)-1)(c^\dagger_k c_k c_l  + c^\dagger_i c^\dagger_k c_k c_l  c_i + s_{jl}c^\dagger_j c^\dagger_kc_k  c_l  c_j + s_{jl}c^\dagger_i c^\dagger_j  c^\dagger_k c_k c_l c_j c_i)\\
    c^\dagger_l c_j c_i &\rightarrow& \cosh(\beta) c^\dagger_l {c_j c_i} - i^{a} \sinh(\beta) (c^\dagger_l c_k c_l + s_{jk}c^\dagger_i c^\dagger_j c_k c_j c_i  +  c^\dagger_i c^\dagger_lc_k c_lc_i + s_{jk}c^\dagger_jc^\dagger_lc_k  c_lc_j + 2 s_{jk} c^\dagger_ic^\dagger_jc^\dagger_lc_kc_lc_jc_i)\\
    c^\dagger_k c_j c_i &\rightarrow& \cosh(\beta) c^\dagger_k {c_j c_i} - i^{a} \sinh(\beta) (-s_{jl}c^\dagger_i c^\dagger_j c_l c_j c_i  + c^\dagger_k  c_k c_l + c^\dagger_i c^\dagger_k c_k c_l c_i +s_{jl}c^\dagger_jc^\dagger_k c_k c_l c_j + 2s_{jl} c^\dagger_ic^\dagger_jc^\dagger_kc_kc_lc_jc_i)\\
    c^\dagger_i c_k c_l &\rightarrow& \cosh(\beta) c^\dagger_i c_k c_l - i^{-a} \sinh(\beta) (s_{jl}s_{jk}c^\dagger_l c^\dagger_k c_k c_l c_j  + c^\dagger_i c_j c_i\\*
    &&{\quad {}}- s_{jl}c^\dagger_i c^\dagger_l c_l c_j c_i - s_{jk}c^\dagger_i c^\dagger_k c_k c_j  c_i +2s_{jk}s_{jl}c^\dagger_ic^\dagger_lc^\dagger_kc_kc_lc_jc_i)\\
    c^\dagger_j c_k c_l &\rightarrow& \cosh(\beta) c^\dagger_j c_k c_l - i^{-a} \sinh(\beta) (-c^\dagger_l c^\dagger_k c_k c_l c_i  + c^\dagger_j c_j c_i  - c^\dagger_j c^\dagger_l c_l c_j c_i - c^\dagger_j c^\dagger_k c_k c_j  c_i + 2 c^\dagger_jc^\dagger_lc^\dagger_kc_kc_lc_jc_i)  
\end{eqnarray*}
and their hermitian conjugates.
There are also the separable cases 
\begin{eqnarray*}
    c^\dagger_i c_k c_i &\rightarrow& c^\dagger_ic_kc_i + i^{-a} \sinh(\beta) s_{jk} c^\dagger_l c^\dagger_k c_k c_j c_i - (\cosh(\beta)-1) (s_{jk}c^\dagger_i c^\dagger_j c_k c_j c_i + s_{jk} c^\dagger_i c^\dagger_j c^\dagger_l c_k c_l c_j c_i  )\\
    c^\dagger_k c_k c_i &\rightarrow& c^\dagger_kc_kc_i - i^{a} \sinh(\beta) c^\dagger_i c^\dagger_j c_k c_l c_i + (\cosh(\beta)-1) ( c^\dagger_l c^\dagger_k c_k  c_l c_i - c^\dagger_j c^\dagger_l c^\dagger_k c_k  c_l  c_j c_i )\\
    c^\dagger_i c_l c_i &\rightarrow& c^\dagger_ic_lc_i + i^{-a} \sinh(\beta) {s_{jl}} c^\dagger_l c^\dagger_k c_l c_j c_i - (\cosh(\beta)-1)( s_{jl}c^\dagger_ic^\dagger_j c_l c_jc_i - s_{jl} c^\dagger_ic^\dagger_jc^\dagger_k c_kc_l c_jc_i )\\
    c^\dagger_l c_l c_i &\rightarrow& c^\dagger_lc_lc_i - i^{a} \sinh(\beta) c^\dagger_i c^\dagger_j c_k c_l c_i + (\cosh(\beta)-1)( c^\dagger_lc^\dagger_k c_k c_lc_i-c^\dagger_jc^\dagger_l c^\dagger_kc_kc_lc_jc_i )
\end{eqnarray*}
\begin{eqnarray*}
    c^\dagger_j c_k c_j &\rightarrow& c^\dagger_jc_kc_j + i^{-a} \sinh(\beta) c^\dagger_l c^\dagger_k c_k c_j c_i - (\cosh(\beta)-1)( c^\dagger_i c^\dagger_j c_k  c_j  c_i + c^\dagger_i c^\dagger_j c^\dagger_l c_k  c_l c_j  c_i  )\\
    c^\dagger_k c_k c_j &\rightarrow& c^\dagger_kc_kc_j - i^{a} \sinh(\beta) s_{jl}c^\dagger_i c^\dagger_j c_k c_l c_j + (\cosh(\beta)-1) s_{jl} (c^\dagger_l c^\dagger_k c_k c_l c_j + c^\dagger_i c^\dagger_l c^\dagger_k   c_k  c_l c_j c_i) \\
    c^\dagger_j c_l c_j &\rightarrow& c^\dagger_jc_lc_j + i^{-a} \sinh(\beta) c^\dagger_l c^\dagger_k c_l c_j c_i    - (\cosh(\beta)-1)(c^\dagger_i  c^\dagger_j c_l  c_j c_i - c^\dagger_i c^\dagger_j c^\dagger_k  c_k c_l c_j c_i)  \\
    c^\dagger_l c_l c_j &\rightarrow& c^\dagger_lc_lc_j - i^{a} \sinh(\beta) s_{jk} c^\dagger_i c^\dagger_j c_k c_l c_j + (\cosh(\beta)-1)s_{jk}( c^\dagger_l c^\dagger_k c_k c_l c_j  + c^\dagger_i c^\dagger_l c^\dagger_k    c_k c_l  c_j c_i )
\end{eqnarray*}
and their hermitian conjugates.

\subsubsection{Four-body terms (28)}
It is
\begin{eqnarray*}
    c^\dagger_ic^\dagger_jc_jc_i &\rightarrow& c^\dagger_ic^\dagger_jc_jc_i + (\cosh(\beta)^2-1)(c^\dagger_ic^\dagger_jc_jc_i-c^\dagger_ic^\dagger_jc^\dagger_kc_kc_jc_i-c^\dagger_ic^\dagger_jc^\dagger_lc_lc_jc_i+c^\dagger_ic^\dagger_jc^\dagger_lc^\dagger_kc_kc_lc_jc_i)\\*
    && + \sinh(\beta)^2 (c^\dagger_lc^\dagger_kc_kc_l-c^\dagger_ic^\dagger_lc^\dagger_kc_kc_lc_i-c^\dagger_jc^\dagger_lc^\dagger_kc_kc_lc_j+c^\dagger_ic^\dagger_jc^\dagger_lc^\dagger_kc_kc_lc_jc_i)\\*
    &&{\quad {}}-i^{a}\sinh(\beta)\cosh(\beta)(c^\dagger_ic^\dagger_jc_kc_l+(-1)^a c^\dagger_l c^\dagger_k c_j c_i)\\
    c^\dagger_lc^\dagger_kc_k c_l &\rightarrow& c^\dagger_lc^\dagger_kc_k c_l+(\cosh(\beta)^2-1)(c^\dagger_lc^\dagger_kc_kc_l-c^\dagger_ic^\dagger_lc^\dagger_kc_kc_lc_i-c^\dagger_jc^\dagger_lc^\dagger_kc_kc_lc_j+c^\dagger_ic^\dagger_jc^\dagger_lc^\dagger_kc_kc_lc_jc_i) \\*
    && + \sinh(\beta)^2  (c^\dagger_ic^\dagger_jc_jc_i-c^\dagger_ic^\dagger_jc^\dagger_kc_kc_jc_i-c^\dagger_ic^\dagger_jc^\dagger_lc_lc_jc_i+c^\dagger_ic^\dagger_jc^\dagger_lc^\dagger_kc_kc_lc_jc_i)\\*
    &&{\quad {}}-i^{a}\sinh(\beta)\cosh(\beta)(c^\dagger_ic^\dagger_jc_kc_l+(-1)^a c^\dagger_l c^\dagger_k c_j c_i)
\end{eqnarray*}
and 
\begin{eqnarray*}
    &&c^\dagger_ic^\dagger_jc_kc_l \rightarrow \cosh(\beta)^2 c^\dagger_ic^\dagger_j c_k c_l + (-1)^a \sinh(\beta)^2 c^\dagger_lc^\dagger_k c_j c_i \\*
    && - i^{-a}\sinh(\beta)\cosh(\beta) (c^\dagger_lc^\dagger_kc_kc_l+c^\dagger_ic^\dagger_jc_jc_i-c^\dagger_ic^\dagger_lc^\dagger_kc_kc_lc_i-c^\dagger_jc^\dagger_lc^\dagger_kc_kc_lc_j\\*
    &&{\quad {}}-c^\dagger_ic^\dagger_jc^\dagger_kc_kc_jc_i-c^\dagger_ic^\dagger_jc^\dagger_lc_lc_jc_i+2c^\dagger_ic^\dagger_jc^\dagger_lc^\dagger_kc_kc_lc_jc_i)
\end{eqnarray*}  
and its hermitian conjugate.
Then there are the separable cases 
\begin{eqnarray*}
    c^\dagger_i c^\dagger_j c_k c_i &\rightarrow & c^\dagger_ic^\dagger_jc_k c_i - i^{-a} \sinh(\beta) (c^\dagger_l c^\dagger_k c_k c_i + s_{jl}c^\dagger_j c^\dagger_l c^\dagger_k c_k c_j c_i ) + (\cosh(\beta)-1)  (c^\dagger_i c^\dagger_j c_k c_i + s_{jl}c^\dagger_i c^\dagger_j c^\dagger_l c_k c_l c_i)\\
    c^\dagger_l c^\dagger_k c_k c_i &\rightarrow & c^\dagger_lc^\dagger_kc_k c_i - i^{a} \sinh(\beta) (c^\dagger_i c^\dagger_j c_k c_i + s_{jl}c^\dagger_i c^\dagger_j c^\dagger_l c_k c_l c_i) + (\cosh(\beta)-1)  (c^\dagger_l c^\dagger_k c_k c_i + s_{jl}c^\dagger_j c^\dagger_l c^\dagger_k c_k c_j c_i )\\
    c^\dagger_i c^\dagger_j c_l c_i &\rightarrow & c^\dagger_ic^\dagger_jc_l c_i - i^{-a} \sinh(\beta) (c^\dagger_l c^\dagger_k c_l c_i + s_{jk}c^\dagger_j c^\dagger_l c^\dagger_k c_l c_j c_i ) + (\cosh(\beta)-1) (c^\dagger_i c^\dagger_j c_l c_i - s_{jk}c^\dagger_i c^\dagger_j c^\dagger_k c_k c_l c_i )\\
    c^\dagger_l c^\dagger_k c_l c_i &\rightarrow & c^\dagger_lc^\dagger_kc_l c_i - i^{a} \sinh(\beta) (c^\dagger_i c^\dagger_j c_l c_i - s_{jk}c^\dagger_i c^\dagger_j c^\dagger_k c_k c_l c_i) + (\cosh(\beta)-1)  (c^\dagger_l c^\dagger_k c_l c_i + s_{jk}c^\dagger_j c^\dagger_l c^\dagger_k c_l c_j c_i)\\
    c^\dagger_i c^\dagger_j c_k c_j &\rightarrow & c^\dagger_ic^\dagger_jc_k c_j - i^{-a} \sinh(\beta) (c^\dagger_l c^\dagger_k c_k c_j - c^\dagger_i c^\dagger_l c^\dagger_k c_k c_j c_i) + (\cosh(\beta)-1) (c^\dagger_i c^\dagger_j c_k c_j + c^\dagger_i  c^\dagger_j c^\dagger_l c_k c_l c_j)\\
    c^\dagger_l c^\dagger_k c_k c_j &\rightarrow & c^\dagger_lc^\dagger_kc_k c_j - i^{a} \sinh(\beta) (c^\dagger_i c^\dagger_j c_k  c_j + c^\dagger_i c^\dagger_j c^\dagger_l c_k c_l c_j)  + (\cosh(\beta)-1)  (c^\dagger_l  c^\dagger_k c_k c_j - c^\dagger_i c^\dagger_l c^\dagger_k   c_k c_j c_i)\\
    c^\dagger_i c^\dagger_j c_l c_j &\rightarrow & c^\dagger_ic^\dagger_jc_l c_j - i^{-a} \sinh(\beta) (c^\dagger_l c^\dagger_k c_l  c_j - c^\dagger_i c^\dagger_l c^\dagger_k c_l c_j c_i)  + (\cosh(\beta)-1)  (c^\dagger_i c^\dagger_j  c_l c_j - c^\dagger_i  c^\dagger_j c^\dagger_k c_k c_lc_j )\\
    c^\dagger_l c^\dagger_k c_l c_j &\rightarrow & c^\dagger_lc^\dagger_kc_l c_j - i^{a} \sinh(\beta) (c^\dagger_i c^\dagger_j c_l c_j  - c^\dagger_i c^\dagger_j c^\dagger_k c_k c_l c_j)  + (\cosh(\beta)-1) (c^\dagger_l c^\dagger_k c_l c_j   - c^\dagger_i c^\dagger_l c^\dagger_k c_l c_j c_i) 
\end{eqnarray*}
and their hermitian conjugates.
There is another group of separable cases
\begin{eqnarray*}
    c^\dagger_k c_k c_j c_i &\rightarrow & c^\dagger_kc_k c_j c_i - i^{a} \sinh(\beta) s_{jl}c^\dagger_i c^\dagger_j c_k c_l c_j c_i + (\cosh(\beta)-1) s_{jl}c^\dagger_l c^\dagger_k c_k c_l c_j c_i \\
    c^\dagger_l c_l c_j c_i &\rightarrow & c^\dagger_lc_l c_j c_i - i^{a} \sinh(\beta) s_{jk}c^\dagger_i c^\dagger_j c_k c_l c_j c_i + (\cosh(\beta)-1) s_{jk}c^\dagger_l c^\dagger_k c_k c_l c_j c_i \\
    c^\dagger_i c_k c_l c_i &\rightarrow & c^\dagger_ic_k c_l c_i - i^{-a} \sinh(\beta) s_{jk}s_{jl}c^\dagger_l c^\dagger_k c_k c_l c_j c_i  + (\cosh(\beta)-1) s_{jk}s_{jl}c^\dagger_i c^\dagger_j c_k c_l c_j c_i\\
    c^\dagger_j c_k c_l c_j &\rightarrow & c^\dagger_jc_k c_l c_j - i^{-a} \sinh(\beta)  c^\dagger_l c^\dagger_k c_k c_l c_j c_i  + (\cosh(\beta)-1) c^\dagger_i c^\dagger_j  c_k c_l c_j  c_i
\end{eqnarray*}
and their hermitian conjugates.
\subsubsection{Five-body terms (16)}
There are only separable five-body terms. They are 
\begin{eqnarray*}
    c^\dagger_i c^\dagger_j c_k c_j c_i &\rightarrow & c^\dagger_ic^\dagger_jc_k c_j c_i - i^{-a} \sinh(\beta) c^\dagger_l c^\dagger_k c_k c_j c_i   + (\cosh(\beta)-1) (c^\dagger_i c^\dagger_j c_k  c_j  c_i + c^\dagger_i c^\dagger_j  c^\dagger_l c_k  c_l  c_j  c_i)\\
    c^\dagger_l c^\dagger_k c_k c_j c_i &\rightarrow & c^\dagger_lc^\dagger_kc_k c_j c_i - i^{a} \sinh(\beta) (c^\dagger_ic^\dagger_jc_kc_jc_i + c^\dagger_ic^\dagger_jc^\dagger_lc_kc_lc_jc_i) + (\cosh(\beta)-1) c^\dagger_lc^\dagger_kc_kc_jc_i\\
    c^\dagger_i c^\dagger_j c_l c_j c_i &\rightarrow & c^\dagger_ic^\dagger_jc_l c_j c_i - i^{-a} \sinh(\beta) c^\dagger_l c^\dagger_k c_l c_j c_i  + (\cosh(\beta)-1) (c^\dagger_ic^\dagger_jc_lc_jc_i-c^\dagger_ic^\dagger_jc^\dagger_kc_kc_lc_jc_i) \\
    c^\dagger_l c^\dagger_k c_l c_j c_i &\rightarrow & c^\dagger_lc^\dagger_kc_l c_j c_i - i^{a} \sinh(\beta)  (c^\dagger_ic^\dagger_jc_lc_j c_i-c^\dagger_ic^\dagger_jc^\dagger_kc_kc_lc_j c_i)  + (\cosh(\beta)-1) c^\dagger_l c^\dagger_k  c_l c_j c_i\\
    c^\dagger_i c^\dagger_j c_k c_l c_i &\rightarrow &c^\dagger_ic^\dagger_jc_k c_l c_i - i^{-a} \sinh(\beta)  (c^\dagger_lc^\dagger_kc_k c_lc_i - c^\dagger_jc^\dagger_lc^\dagger_kc_k c_lc_jc_i ) + (\cosh(\beta)-1)c^\dagger_i  c^\dagger_j c_k c_l c_i\\
    c^\dagger_l c^\dagger_k c_k c_l c_i &\rightarrow &c^\dagger_lc^\dagger_kc_k c_l c_i - i^{a} \sinh(\beta)  {c^\dagger_i c^\dagger_j} c_k c_lc_i + (\cosh(\beta)-1)  (c^\dagger_lc^\dagger_kc_k c_l{c_i}-c^\dagger_jc^\dagger_lc^\dagger_kc_k c_lc_jc_i)  \\
    c^\dagger_i c^\dagger_j c_k c_l c_j &\rightarrow &c^\dagger_ic^\dagger_jc_k c_l c_j - i^{-a} \sinh(\beta) (c^\dagger_lc^\dagger_kc_k c_lc_j+c^\dagger_ic^\dagger_lc^\dagger_kc_k c_lc_jc_i)  + (\cosh(\beta)-1) c^\dagger_i c^\dagger_j c_k c_l c_j\\
    c^\dagger_l c^\dagger_k c_k c_l c_j &\rightarrow &c^\dagger_lc^\dagger_kc_k c_l c_j - i^{a} \sinh(\beta) c^\dagger_i c^\dagger_j c_k c_l c_j + (\cosh(\beta)-1)   (c^\dagger_lc^\dagger_kc_k c_lc_j+c^\dagger_ic^\dagger_lc^\dagger_kc_k c_lc_jc_i)
\end{eqnarray*}
and their hermitian conjugates. 

\subsubsection{Six-body terms (4)}
There are only separable six-body terms. They are 
\begin{eqnarray*}
    c^\dagger_i c^\dagger_j c_k c_l c_j c_i &\rightarrow & \cosh(\beta) c^\dagger_ic^\dagger_jc_k c_l c_j c_i - i^{-a} \sinh(\beta)  c^\dagger_l c^\dagger_k c_k c_l c_j c_i \\
    c^\dagger_l c^\dagger_k c_k c_l c_j c_i &\rightarrow & \cosh(\beta) c^\dagger_lc^\dagger_kc_k c_l c_j c_i - i^{a} \sinh(\beta)  c^\dagger_i c^\dagger_j c_k c_l c_j c_i 
\end{eqnarray*}
and their hermitian conjugates.
We translate these 105 transformations into the ORQA formalism following the same procedure as outlined in the previous section.

\section{Thermal Expectation and Correlation Functions}\label{app:correlation}
Within different simulations of quantum many-body dynamics it is essential to have access to various expectation values. 
In order to calculate thermal expectation values we can write 
\begin{equation}
    \langle O(t) \rangle_\beta = \mathcal{Z}^{-1}\mathrm{Tr}[e^{-\frac{\beta}{2} H}e^{\frac{i}{\hbar} H t}O(0)e^{-\frac{i}{\hbar} H t}e^{-\frac{\beta}{2} H}]
\end{equation}
with the partition function $\mathcal{Z}=\mathrm{Tr}[\exp\{-\beta H\}]$.
We can further construct correlation functions such as
\begin{equation}
    \langle B(t) A(0)\rangle_\beta = \mathcal{Z}^{-1}\mathrm{Tr}[e^{-\frac{\beta}{2} H}e^{\frac{i}{\hbar} H t}Be^{-\frac{i}{\hbar} H t}Ae^{-\frac{\beta}{2} H}]
\end{equation}
for arbitrary operators $A$ and $B$. 
For such expressions, it is generally necessary to apply single operators on arbitrary Fermi strings, which follows the structure
\begin{align}
    c_j^\dagger C_{KL} &= (1-K_j)(-1)^{K_n^j}C_{K\veebar2^j\,\,L}\\
    C_{KL} c_j &= (1-L_j)(-1)^{L_n^j}C_{K\,\,L \veebar2^j }.
\end{align}
Similarly it is 
\begin{align}
    C_{KL} c_j^\dagger &= (1-K_j) (-1)^{{L^{\prime n}}+{K^{\prime j}}}C_{K\veebar 2^j\,\, L} + L_j C_{K\,\,L \veebar 2^j} (-1)^{{L_n^j}} \\
    c_j C_{KL} &= (1-L_j) (-1)^{{K^{\prime n}}+{L^{\prime j}}}C_{K\,\, L\veebar 2^j} + K_j C_{K \veebar 2^j\,\,L} (-1)^{{K_n^j}}.
\end{align}
By alternating between segments of real- and imaginary-time evolution, and applying products of operators, it is possible to construct various many-point and thermal correlation functions.
Similarly, it is straight-forward to calculate out-of-time-order correlation functions.

\end{document}